\documentclass[sigconf,screen]{acmart}

\AtBeginDocument{%
  }

\setcopyright{cc}
\setcctype{by}
\copyrightyear{2027}
\acmYear{2027}
\acmConference[CHI '27]{CHI Conference on Human Factors in Computing Systems}{May 10--14, 2027}{Pittsburgh, PA, USA}
\acmBooktitle{Proceedings of the 2027 CHI Conference on Human Factors in Computing Systems (CHI '27), May 10--14, 2027, Pittsburgh, PA, USA}
\acmDOI{}
\acmISBN{}

\usepackage{multirow}
\usepackage{array}
\usepackage{nicefrac}
\usepackage{subcaption}
\usepackage{xcolor}

\makeatletter
\def\@mkauthors@iii{%
  \author@bx@wd=\textwidth\relax
  \advance\author@bx@wd by -\author@bx@sep\relax
  \ifnum\@ACM@authorsperrow>0\relax
    \divide\author@bx@wd by \@ACM@authorsperrow\relax
  \else
    \ifcase\num@authorgroups
    \relax 
    \or  
    \or  
       \divide\author@bx@wd by \num@authorgroups\relax
    \or  
       \divide\author@bx@wd by \num@authorgroups\relax
    \or  
       \divide\author@bx@wd by 2\relax
    \else 
       \divide\author@bx@wd by 3\relax
    \fi
  \fi
  \advance\author@bx@wd by -\author@bx@sep\relax
  \gdef\@currentauthors{}%
  \gdef\@currentaffiliation{}%
  \def\@author##1{\ifx\@currentauthors\@empty
    \gdef\@currentauthors{\par##1}%
  \else
    \g@addto@macro\@currentauthors{\unskip, \mbox{##1}}%
  \fi
  \gdef\and{}}%
  \def\email##1##2{\ifx\@currentaffiliation\@empty
    \gdef\@currentaffiliation{\bgroup
      \mathchardef\UrlBreakPenalty=10000\href{mailto:##2}{##2}\egroup}%
  \else
    \g@addto@macro\@currentaffiliation{\par\bgroup
      \mathchardef\UrlBreakPenalty=10000\href{mailto:##2}{##2}\egroup}%
  \fi}%
  \def\affiliation##1##2{\ifx\@currentaffiliation\@empty
    \gdef\@currentaffiliation{%
      \setkeys{@ACM@affiliation@}{obeypunctuation=false}%
      \setkeys{@ACM@affiliation@}{##1}\@ACM@resetaffil
      ##2\@ACM@checkaffil}%
  \else
    \g@addto@macro\@currentaffiliation{\par
      \setkeys{@ACM@affiliation@}{obeypunctuation=false}%
      \setkeys{@ACM@affiliation@}{##1}\@ACM@resetaffil
      ##2\@ACM@checkaffil}%
  \fi
  \global\let\and\@typeset@author@bx
}%
  \hsize=\textwidth
  \global\setbox\mktitle@bx=\vbox{\noindent
    \unvbox\mktitle@bx\par\medskip\leavevmode
    \lineskip=1pc\relax\centering\hspace*{-1em}%
    \addresses\let\and\@typeset@author@bx\and\par\bigskip}}
\makeatother
\begin{document}

\title[GazeField]{GazeField: Fast In-Session Eye-Tracking Realignment for AI Glasses via Natural Head Motion and a Personalized Gaze Template}

\author{Yuhong Zhang}
\author{Anthony Lei Hu}
\author{Yuchen Xu}
\author{Zhaoyi Liu}
\author{Jane Li}
\author{Haoyu Luo}
\author{Lalith Kumar Sree Datta Sasubilli}
\author{Ying Wu}
\author{Gert Cauwenberghs}
\author{Tzyy-Ping Jung}
  \affiliation{%
    \institution{University of California San Diego}
    \city{La Jolla}
    \state{California}
    \country{USA}}

\renewcommand{\shortauthors}{Zhang et al.}

\begin{abstract}
Eye tracking on AI glasses requires personalized calibration, yet accuracy can
degrade whenever the glass frame shifts relative to the face. We present GazeField, a calibration method
for AI glasses that adapts single-target, head-moving calibration to a phone:
the phone's face tracking, rather than a scene camera, supplies the head-pose
labels that turn simple head motion into dense, user-specific calibration data.
While fixating on a single target
displayed on a phone, the user slowly turns and tilts the head. The resulting
synchronized pupil and head-pose trajectories construct a personalized mapping
from pupil position to gaze direction. When the frame later shifts, a brief
nod-and-shake motion estimates a translation of this mapping, restoring
alignment without repeating multi-target calibration. In a study with 20
participants, GazeField achieved $2.83^\circ$ mean fixation error, phone-guided
personalization reached $2.26^\circ$, and realignment reduced
disturbance-induced error while maintaining approximately 95\% valid samples.
These findings establish a practical foundation for rapid, in-session
personalization and maintenance of wearable gaze tracking.
\end{abstract}



\begin{teaserfigure}
  \vspace{-\bigskipamount}
  \centering
  \includegraphics[width=1\textwidth]{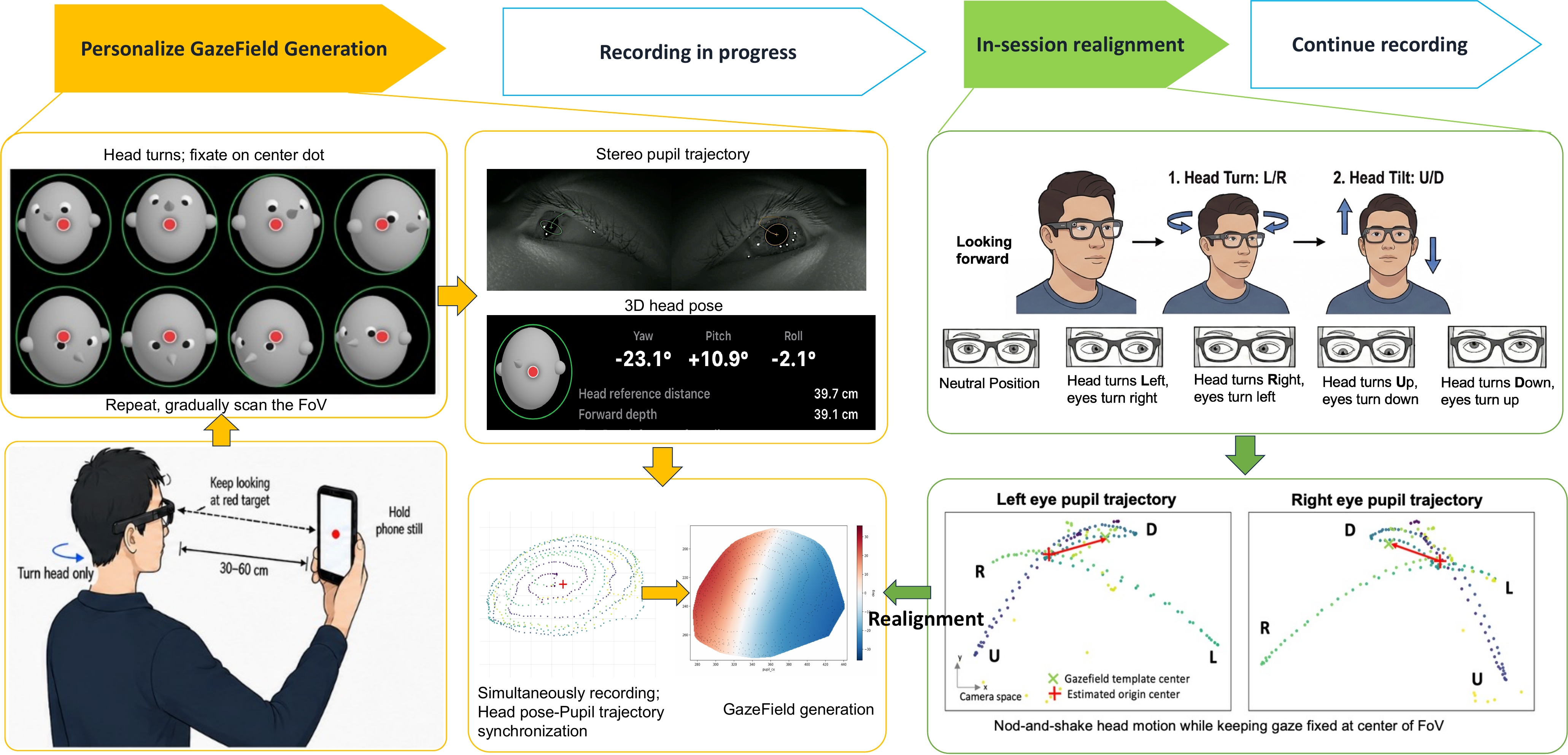}
  \caption{End-to-end GazeField deployment workflow. The paper first validates
  the dense mapping under a controlled screen setting, then evaluates the
  phone-based generation interaction and in-session realignment as separate
  hypotheses.
  \textbf{(a) Personalization (orange).} The user holds the phone still at
  30--60\,cm and turns \emph{only} the head while keeping fixation on the red
  target at the screen center, repeating the motion to gradually scan the FoV.
  The glasses record the stereo pupil trajectory, while the phone estimates
head pose (yaw, pitch, and roll) and face-to-phone distance; the synchronized
  head-pose--pupil-trajectory pairs are then used to fit a personalized
  GazeField.
  \textbf{(b) In-session realignment (green).} If the glasses shift during
  recording, the user performs a brief nod-and-shake motion---turning the head
  left/right and then up/down---while holding gaze at the center of the FoV.
  The resulting left- and right-eye pupil trajectories are used to estimate the current trajectory center (red cross), which is aligned with the GazeField template center (green
  cross), after which recording continues without a full recalibration.}
  \Description{A four-stage pipeline diagram read left to right. Stage one,
  Personalize GazeField: a user wearing smart glasses holds a phone 30 to 60
  centimeters away and turns their head while fixating on a red dot on the
  screen; a grid of eight rendered head poses shows the head rotating in
  different directions with the gaze held on the center dot. Stage two,
  Recording in progress: an infrared stereo image of both eyes with detected
  pupils, and a head pose readout showing yaw negative 23.1 degrees, pitch plus
  10.9 degrees, roll negative 2.1 degrees, head reference distance 39.7
  centimeters, and forward depth 39.1 centimeters. Below, a scatter plot of the
  recorded pupil trajectory maps to a filled region colored by a red to
  blue gradient, the generated GazeField. Stage three, In-session realignment:
  an illustrated user first turns the head left and right, then tilts it up and
  down, with insets showing the eyes counter-rotating relative to the head; two
  scatter plots below show arc-shaped left and right eye pupil trajectories
  labeled up, down, left, and right, each with a green cross marking the
  GazeField template center and a red cross marking the estimated origin center,
  joined by a red realignment arrow. Stage four, Continue recording.}
  \label{fig:gazefield-overview}
\end{teaserfigure}

\maketitle
\hypersetup{pdfkeywords={wearable eye tracking, gaze estimation, smart glasses, calibration, pupil segmentation}}

\section{Introduction}

Wearable eye-tracking glasses enable gaze measurement in natural environments
and support applications in human--computer interaction, healthcare, education,
and augmented reality
\cite{cheng2024appearance,fu2024implementing,jongerius2021eye,
kredel2023eye,szekely2023usability,gidlof2017looking,majaranta2014eye}.
As AI-powered smart glasses emerge as a human-centric computing platform,
accurate, efficient, and easy-to-deploy gaze estimation becomes increasingly
important for enabling gaze-aware interaction in everyday settings. However,
deploying eye tracking on lightweight glasses remains challenging because gaze
estimation depends not only on accurate eye sensing, but also on a stable
geometric relationship between the user's eyes and the cameras mounted on the
glasses.

Existing gaze-estimation methods broadly fall into geometric model-based and
appearance-based learning approaches
\cite{liu2022eye,cheng2024appearance}. Geometric methods
estimate gaze from features such as pupil centers, corneal reflections, and
eyelid contours using explicit 2D or 3D eye models
\cite{hansen2009eye,guestrin2006general}. These methods are typically
lightweight and interpretable, but their accuracy depends on reliable
eye-feature detection, which can degrade under illumination changes,
occlusion, motion blur, and anatomical variation
\cite{kumar2009novel,san2010evaluation,keil2010real,sari2016study}.
Many wearable eye trackers therefore rely on active near-infrared (NIR)
illumination and infrared-sensitive cameras to obtain high-contrast pupil
images \cite{mayberry2015cider,li2018batteryfree,han2026ambienteye}.
Although effective in controlled conditions, active IR illumination introduces
additional sensing and power requirements, while strong and uncontrolled
ambient IR---particularly direct sunlight---can reduce pupil contrast and
degrade pupil detection \cite{mayberry2015cider,han2026ambienteye}.

Appearance-based approaches instead learn gaze directly from eye images and can
reduce dependence on explicitly engineered eye features. However, the learned
mapping remains coupled to the imaging configuration, including camera
placement, orientation, and the geometry between the eyes and cameras
\cite{cheng2024appearance,baumann2026neon}. 

This dependency creates a persistent practical problem for wearable eye
tracking: \emph{calibration drift during use}. Conventional wearable systems
typically require users to fixate on a sequence of predefined targets to
estimate a personalized mapping between measured eye features and gaze
direction \cite{santini2017calibme}. Such procedures interrupt ongoing
interaction and may need to be repeated whenever the glasses shift relative to
the face. Adjusting the frame, removing and re-donning the glasses, or motion
during everyday activity can change the eye--camera geometry, causing a
previously calibrated mapping to become inaccurate. For glasses intended to be
worn throughout the day, calibration can therefore become a recurring
interaction cost rather than a one-time setup step. 

At the same time, smartphones offer a compelling but comparatively
underexplored companion interface for eye-tracking glasses. Prior work has
studied gaze estimation and calibration \emph{on smartphones}, using their
front-facing cameras, depth sensors, or displays as the primary sensing and
interaction platform \cite{lei2021mobilecalibration,nagai2022handygaze}.
However, substantially less work has explored using a smartphone as a
\emph{companion calibration interface} for glasses-mounted eye tracking---for
example, using the phone to simultaneously provide a fixation reference and
geometric supervision while the glasses record the eyes. 

These observations motivate a different approach to calibration for wearable
eye tracking. Rather than repeatedly fitting a sparse mapping from multiple
explicit screen targets, we ask whether a user can keep gaze fixed on a single
target while natural head motion systematically moves the pupil through its
observable range. If the corresponding head pose provides the gaze-direction
label for each eye image, this interaction can densely sample the relationship
between pupil position and gaze direction. We further ask whether the resulting
personalized representation can be efficiently realigned when the glasses shift
on the face, without requiring the user to repeat the full acquisition
procedure.

We present \textbf{GazeField}, a personalized eye-tracking approach that uses a
phone-guided calibration scan to construct a dense mapping from pupil position
to gaze direction and a brief nod-and-shake head motion for in-session
realignment. During initial acquisition, the user fixates on a single dot shown
at the center of the phone screen while slowly turning and tilting the head across the
available yaw--pitch range. The glasses record the pupil trajectory while the
phone estimates head pose, producing synchronized pupil--head-pose pairs from
which a dense personalized GazeField is constructed. When the glasses later
shift relative to the face, the user performs a brief left--right and up--down
head motion while maintaining central fixation, from which the shift of the pupil coordinates is estimated
without full recalibration.

We evaluate GazeField through three hypotheses:

\begin{itemize}
\item \textbf{H1 (Controlled-laboratory validity).}
Under controlled laboratory settings, a dense personalized GazeField achieves
eye-tracking accuracy comparable to or better than that of polynomial regression and
supports continuous gaze tracking.

\item \textbf{H2 (Phone-based GazeField generation).}
When the laboratory acquisition apparatus is replaced by a phone, a
phone-generated GazeField maintains laboratory-level eye-tracking accuracy on
matched held-out targets while improving over a generic uncalibrated baseline.

\item \textbf{H3 (In-session realignment).}
After a disturbance displaces the glasses relative to the face, head-motion
realignment reduces angular error toward the pre-disturbance session baseline
without requiring full GazeField reacquisition, which is an important capability for everyday eye tracking on AI glasses.
\end{itemize}

We make three contributions in this work: (1) a dense personalized GazeField that maps pupil position to gaze direction and supports lightweight in-session realignment; (2) a 20-participant evaluation across controlled, phone-guided, and disturbance--recovery conditions; and (3) a phone-guided acquisition procedure that adapts single-target, head-moving calibration~\cite{santini2017calibme} to AI glasses, using the phone's face tracking instead of a scene camera as the label source, and reuses head motion for in-session realignment. As a supporting contribution, we introduce GazeSAM, a learned pupil segmenter that runs GazeField in real time. GazeSAM is derived from the Segment Anything Model (SAM), a foundation model for image segmentation trained on 11 million images and more than one billion masks~\cite{kirillov2023segment}: FastSAM~\cite{zhao2023fast} is fine-tuned on pupil masks produced by SAM2~\cite{ravi2024sam2segmentimages} and selectively quantized, so that pupil centers come from a learned model rather than from a deterministic geometry-based detector. To our knowledge, it is the first SAM-based pupil segmenter used for real-time gaze estimation on eye-tracking glasses. Its training and component-level benchmarks are reported in Appendix~\ref{app:gazesam-details}. Our code, including the iPhone acquisition app, is available at \url{https://github.com/YuhongZhang0083/GazeField-and-GazeSAM}. 

\section{Related Work}
\label{sec:related}

\subsection{Gaze Estimation and Head-Mounted Devices}
\label{sec:related-gaze}

Model-based methods estimate gaze by explicitly modeling the geometric
relationship between the eye and imaging system. Features such as pupil centers
and corneal reflections are mapped to gaze through 3D eyeball reconstruction or
2D fitting \cite{fuhl2016else, fuhl2015excuse, kassner2014pupil,
javadi2015set, li2005starburst, swirski2012robust, dierkes2018novel}.
For example, Starburst combines feature detection with ellipse fitting for pupil
localization \cite{li2005starburst}, while later methods improve robustness to
off-axis pupils and challenging eye images
\cite{swirski2012robust, fuhl2015excuse, fuhl2016else}. These methods are
lightweight and interpretable but depend on reliable geometric feature
detection. Appearance-based approaches instead learn gaze directly from eye
images and can better capture person- and image-specific variation
\cite{cheng2024appearance, fu2024implementing}. Their learned mappings, however,
remain influenced by camera placement, eye--camera geometry, and the training
distribution.

Representative wearable systems include Pupil Labs Neon and Core, Tobii Pro
Glasses 3, and Project Aria \cite{baumann2026neon, tobii_pro_glasses_3,
engel2023project}. These platforms span geometric, learned, and hybrid
personalization strategies: Tobii uses a short one-point calibration, Neon
provides learned gaze estimation with optional offset correction, and Project
Aria supports both generalized and personalized gaze outputs. VR headsets face a
related personalization problem \cite{wei2023preliminary, vive_pro_eye_specs},
although strapped headsets constrain device motion more strongly than
glasses-form-factor wearables. 

\subsection{Calibration and Personalization for Wearable Eye Tracking}
\label{sec:related-calib}

Calibration conventionally requires users to fixate on known targets so that a
subject-specific gaze mapping can be estimated. Prior work reduces this burden
in several ways. Pursuit-based calibration replaces discrete fixations with a
moving target trajectory \cite{pfeuffer2013pursuit}, while CalibMe and related
geometry-based approaches derive calibration correspondences from environmental
markers or known scene structure \cite{santini2017calibme,
bernet2013autocalibration}. Implicit approaches instead use naturally occurring
signals such as visual saliency \cite{sugano2015self, yang2022continuous} or
clicks and UI selections \cite{huang2016building, online_eye_2025} as weak gaze
labels, allowing the model to adapt during ongoing interaction.

Calibration validity can deteriorate when a head-worn tracker moves relative to
the face. Niehorster et al. examined several slippage-inducing conditions,
including facial movement and manual displacement followed by repositioning,
and found system-dependent degradation in gaze data quality
\cite{niehorster2020slippage}. Prior work has reduced the burden of
post-slippage recalibration through geometry-based updates. Xia et al.
re-estimate the transformation between the eyeball and scene-camera coordinate
systems and use a single calibration point to update the gaze model, reporting
an average recalibration time of approximately $32$\,s
\cite{xia2022recalibration}. In our implementation, GazeField instead estimates
a translation of the personalized pupil-coordinate field from a brief
$5$--$10$\,s head-motion trajectory, avoiding full 3D eye-model re-estimation.

Head motion provides another source of calibration information. During fixation
on a stationary target, the vestibulo-ocular reflex (VOR) counter-rotates the eyes as
the head moves \cite{leigh2015neurology}, creating a systematic relationship
between head pose and eye-in-head orientation that depends on viewing geometry
\cite{viirre1986reexamination}. Prior eye-tracking work has exploited this
coupling for gaze-depth estimation
\cite{mardanbegi2019monocular, mardanbegi2019resolving} and as an additional
input signal \cite{mardanbegi2012eyebased}. The
Project Aria companion app on a mobile phone also offers a personalized eye-gaze
calibration~\cite{engel2023project}. In GazeField, the phone's face tracking
measures head pose, which supplies the gaze label for every pupil sample.

\subsection{SAM-Based Pupil Segmentation}
\label{sec:related-sam}

Pupil localization has progressed from geometric feature detectors to learned
segmentation models. Traditional approaches use intensity, edges, and ellipse
fitting \cite{li2005starburst, swirski2012robust, fuhl2015excuse}. DeepVOG uses
a fully convolutional network to segment the pupil and recover its center and
elliptical contour \cite{yiu2019deepvog}, while RITnet performs real-time
semantic segmentation of the pupil, iris, and surrounding eye regions
\cite{chaudhary2019ritnet}. EllSeg instead learns complete elliptical pupil and
iris structures, improving robustness when visible contours are partially
occluded \cite{kothari2021ellseg}. These learned approaches improve robustness
but typically require supervised pupil or eye-region masks.

Foundation segmentation models offer a way to reduce annotation effort.
SAM provides promptable cross-domain segmentation \cite{kirillov2023segment},
and recent work has explored SAM-based pupil segmentation
\cite{beckmann2023sam, maquiling2025zero}. SAM2 extends this capability to video
but remains computationally expensive for wearable inference
\cite{ravi2024sam2segmentimages}. FastSAM improves efficiency through a compact
YOLO-based design \cite{zhao2023fast}, while quantization further reduces model
size and latency \cite{farronato2025qsam2accuratequantizationsegment}. GazeSAM builds on these directions: it transfers the segmentation ability of these foundation models to pupil localization by fine-tuning FastSAM on SAM2-generated pupil masks and quantizing its backbone for real-time use (Appendix~\ref{app:gazesam-details}). 

\section{Method}
\label{sec:method}

GazeField consists of a subject-specific dense mapping from pupil position to gaze direction and an in-session translation correction that restores alignment when the glasses shift relative to the face. This section describes the GazeField representation, dense field construction, and realignment model. For the end-to-end prototype, pupil centers are supplied by GazeSAM, our SAM-based learned pupil segmenter (\S\ref{sec:related-sam}), described and benchmarked separately in Appendix~\ref{app:gazesam-details}.

\begin{figure*}[t]
\centering
    \includegraphics[width=\linewidth]{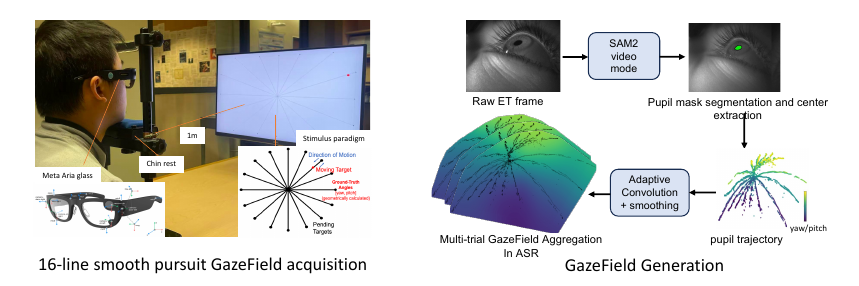}
    \caption{GazeField template generation. Dense smooth-pursuit samples are
    collected as the participant tracks a moving dot at a fixed viewing
    distance. SAM2 segments the pupils, and the extracted pupil centers are
    paired with yaw--pitch gaze labels to construct a personalized GazeField.}
    \label{fig:gazefield-generation}
    \Description{Two-part figure. Left, a photograph of the laboratory setup: a participant
wearing Meta Aria glasses rests the head on a chin rest about 1 m from a large
monitor and follows a target that moves along 16 radial lines, shown in an inset
stimulus diagram. Right, a flow diagram of GazeField generation: a raw infrared
eye frame is processed by SAM2 in video mode to segment the pupil and extract
its center; the resulting pupil trajectory, paired with yaw and pitch gaze
labels, is smoothed by adaptive convolution, and several trials are aggregated
with artifact subspace reconstruction (ASR) into a smooth three-dimensional
surface, the personalized GazeField.}
\end{figure*}

\subsection{Preliminaries and GazeField Formulation}
\label{sec:formulation}

A standard eye-tracking pipeline first localizes the pupil center in the image
plane and then maps it to the point of gaze (PoG), typically using a calibrated
regression model \cite{cherif2002adaptive}. Let $\mathbf{p}=(x,y)$ denote the
detected pupil center and $\mathbf{g}=(\psi,\theta)$ the corresponding
yaw--pitch gaze direction. For a given subject and glasses configuration,
the subject's anatomy, lens distortion, camera placement, and local eye--camera
geometry remain approximately stable. Gaze estimation can therefore be modeled
as a subject-specific smooth mapping
$\mathbf{g}=f_s(\mathbf{p})$ \cite{1467364}.

Rather than fitting a global parametric function from sparse fixation points,
GazeField estimates this mapping from dense samples
$\{(\mathbf{p}_i,\mathbf{g}_i)\}_{i=1}^{N}$ spanning the reachable FoV:
\begin{equation}
\label{eq:kernel-reg}
\hat{f}_s(\mathbf{p}) =
\frac{\sum_i K_i(\mathbf{p})\,\mathbf{g}_i}
{\sum_i K_i(\mathbf{p})+\epsilon},
\end{equation}
where $K_i(\mathbf{p})$ is an adaptive Gaussian kernel. The formulation requires
dense FoV coverage paired with reliable gaze-direction labels but does not
depend on how those samples are acquired. We therefore first validate the
representation using controlled screen geometry in H1 and then replace the
laboratory label source with phone-derived head pose in H2.

If the glasses shift during a session, the resulting change in pupil
coordinates is approximated by a translation,
$\mathbf{p}' \approx \mathbf{p}+\mathbf{t}$. Gaze can then be recovered using
\begin{equation}
\mathbf{g} \approx f_s(\mathbf{p}'-\mathbf{t}),
\end{equation}
where $\mathbf{t}$ represents the displacement between the current pupil
coordinate system and the original GazeField. This translation model forms the
basis of the in-session realignment evaluated in H3. Additional theoretical
details are provided in Appendix~\ref{app:theory_gazefield}.

\subsection{GazeField Generation}
\label{sec:field-gen}

Figure~\ref{fig:gazefield-generation} illustrates the construction of a
personalized GazeField. Given samples
$\{(x_i,y_i,\psi_i,\theta_i)\}$ pairing pupil centers with gaze yaw and pitch,
we construct a continuous field over pupil-coordinate space using the locally
weighted estimator in Eq.~\eqref{eq:kernel-reg}. At each grid location
$\mathbf{p}$, nearby observations $\mathbf{p}_i=(x_i,y_i)$ are weighted by
\begin{equation}
\label{eq:kernel}
K_i(\mathbf{p}) =
\exp\!\left(
-\frac{\|\mathbf{p}-\mathbf{p}_i\|^2}
{2(\sigma_i^2+\epsilon)}
\right).
\end{equation}

The kernel width $\sigma_i$ adapts to the angular eccentricity
$a_i=\sqrt{\psi_i^2+\theta_i^2}$ of each sample. Densely sampled central regions
use smaller kernels to preserve local structure, whereas sparser peripheral
regions use larger kernels to improve coverage. Yaw and pitch are estimated as
separate fields using Eq.~\eqref{eq:kernel-reg} and are subsequently
Gaussian-smoothed to improve spatial continuity.

The denominator of Eq.~\eqref{eq:kernel-reg},
\begin{equation}
S(\mathbf{p})=\sum_i K_i(\mathbf{p}),
\end{equation}
defines a support map that measures how strongly each grid location is supported
by observed samples. Locations satisfying
$S(\mathbf{p}) \geq c_{\text{floor}}$ define the \emph{supported GazeField
region}, while locations below this confidence threshold are masked rather than
extrapolated. The support map is also used as a confidence measure during
binocular fusion. Its support-weighted centroid over the high-support region
defines the template center used for in-session realignment.

To obtain a robust subject-specific template, multiple acquisition trials are
aligned before fusion. For each trial $t$, we remove pupil outliers and estimate
a robust trajectory center $(c_x^{(t)}, c_y^{(t)})$. A canonical center
$(\bar{c}_x, \bar{c}_y)$ is defined as the median across trials, and each trial
is translated to this common center to compensate for trial-to-trial drift.
The aligned trial-specific fields are then robustly fused to suppress local
distortions and form the final personalized GazeField template. Full details of
field generation and the ASR-inspired multi-trial fusion procedure~\cite{8768041} are provided
in Appendices~\ref{GazeField_Generation} and~\ref{app:asr_fusion}.

\begin{figure*}[t]
\centering
    \includegraphics[width=\linewidth]{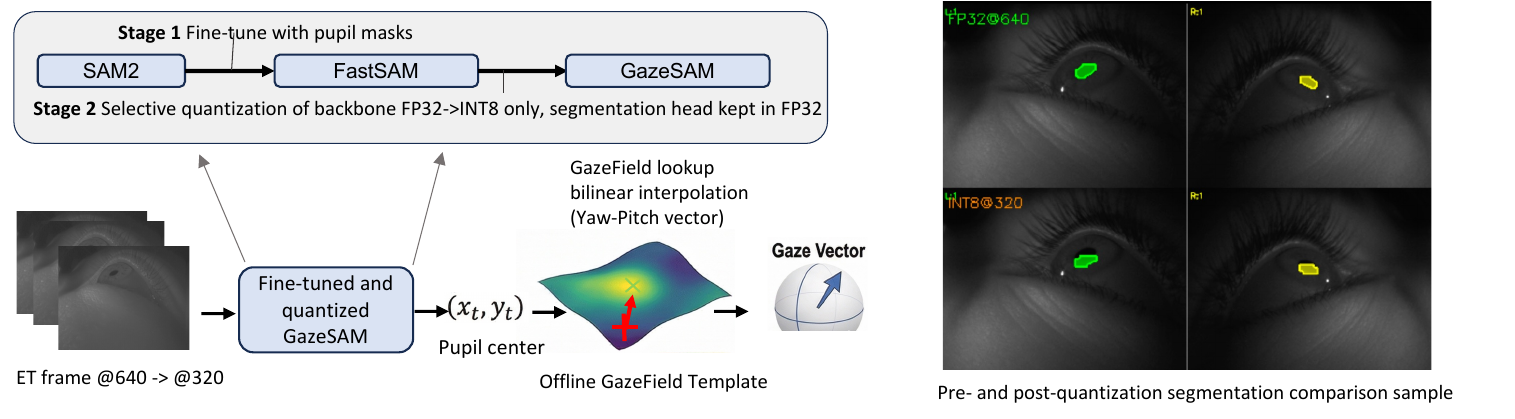}
    \caption{\textbf{Real-time gaze-prediction pipeline.} GazeSAM extracts a
    pupil centroid from each eye crop. After in-session alignment, each centroid
    indexes the precomputed GazeField through bilinear interpolation to produce
    a yaw--pitch gaze estimate. The right panels compare representative
    FP32@640 and INT8@320 pupil masks.}
    \label{fig:gazesam-pipeline}
    \Description{Pipeline diagram with example images. Top left, a two-stage training box: stage
1 fine-tunes FastSAM on pupil masks produced by SAM2 to obtain GazeSAM; stage 2
quantizes only the backbone from 32-bit floating point to 8-bit integers and
keeps the segmentation head in floating point. Bottom left, the runtime path:
eye-camera frames downsampled from 640 to 320 pixels enter the fine-tuned,
quantized GazeSAM, which outputs a pupil center (x, y); the center is looked up
in the offline GazeField template by bilinear interpolation to give a yaw-pitch
gaze vector, drawn as an arrow on a sphere. Right, four infrared eye crops of
the left and right eye compare pupil masks from the full-precision model at 640
pixels and the quantized model at 320 pixels; the masks are nearly identical.}
\end{figure*}

\subsection{Controlled-Laboratory GazeField Acquisition}
\label{sec:acq}

To evaluate the GazeField representation independently of the phone-based
interaction, H1 uses a fixed display with known viewing geometry to provide
controlled gaze labels. As illustrated in
Fig.~\ref{fig:gazefield-generation}, each participant follows a $40$\,px target
through 16 radial smooth-pursuit trajectories spanning the display, with each
trial lasting approximately one minute. The corresponding pupil centers and
gaze directions $(x_i,y_i,\psi_i,\theta_i)$ form the dense samples used to
construct the field.

Pupil centers are extracted by applying SAM2 in video mode to the eye-camera
sequence and computing the centroid of each detected pupil mask. We constrain
the masks to pupil areas between $300$ and $5000$\,px, a maximum pupil
brightness of $100$, and a minimum distance of $80$\,px between the two pupil
centers to reject masks corresponding to the iris, sclera, or other eye
regions. Apparatus details are provided in
\S\ref{sec:apparatus}.

\subsection{In-Session Realignment and Real-Time Gaze Prediction}
\label{sec:realign}
\label{sec:gazesam-method}

When the glasses shift during a session, the user performs a brief
left--right followed by up--down head motion while maintaining fixation near
the center of the FoV. As illustrated in
Fig.~\ref{fig:gazefield-overview}b, the compensatory eye motion produces
approximately cross-shaped pupil trajectories. Their estimated center is
compared with the personalized GazeField template center to recover the
translation offset $\mathbf{t}$ introduced in
\S\ref{sec:formulation}. Applying this offset restores correspondence between
the current pupil coordinates and the original GazeField without repeating the
full calibration procedure. The active realignment motion lasts approximately
$5$--$10$\,s at the configured $20$\,Hz eye-tracking rate.

Figure~\ref{fig:gazesam-pipeline} summarizes the subsequent real-time gaze
prediction pipeline. Each stereo eye-camera frame is divided into left- and
right-eye crops and processed by GazeSAM, a compact FastSAM-based pupil
segmenter trained using SAM2 teacher masks
\cite{zhao2023fast}. The selectively quantized model outputs one pupil centroid
for each eye. After applying the estimated translation offset, each centroid
queries the precomputed yaw and pitch fields using bilinear interpolation. Details of interpolation, binocular fusion, GazeSAM training,
quantization, and component-level benchmarks are provided in
Appendices~\ref{app:lookup_fusion} and \ref{app:gazesam-details}.

\section{Hypothesis 1 (H1): Controlled-Laboratory Validity}
\label{sec:h1}
\label{sec:study-design}

\begin{table*}[t]
\centering
\caption{Comparison methods used in the evaluation: how each was obtained and where it is used. MPS personalized gaze is calibrated for each participant; the Social Eye model is the calibration-free reference.}
\label{tab:calibration-baseline-map}
\Description{Table with seven rows, one per comparison method, and four columns: method, hardware, calibration and labels, and where the method is used. GazeField runs on Meta Aria Gen 1; in H1 it is built from 16 radial smooth-pursuit trajectories on a screen with the head on a chin rest, and in H2 and H3 from a phone-guided spiral scan with labels from the phone's head pose; it is used in H1 to H3 and the depth test. Polynomial regression, on Aria, is a second-order polynomial fitted to the same H1 smooth-pursuit samples; H1 only. Pupil Labs Core, a separate headset recorded in a separate session, uses five-point calibration and a 3D eye model; H1 and H2 setup time. MPS personalized gaze is computed offline by Meta's cloud service from Aria recordings with a per-participant calibration; H1, the H2 reference and the depth test. The Social Eye model runs on Aria eye images without any calibration; H2 generic reference and the depth test. CalibMe-style calibration uses an ArUco marker on a phone screen detected by the Aria scene camera while the head moves, with a second-order polynomial to scene-image coordinates; depth test only. Single-point and nine-point calibration on Aria, calibrated on one and nine targets; depth test only.}
\small
\setlength{\tabcolsep}{4pt}
\renewcommand{\arraystretch}{1.08}
\begin{tabular}{>{\raggedright\arraybackslash\leavevmode}p{0.17\linewidth}>{\raggedright\arraybackslash\leavevmode}p{0.2\linewidth}>{\raggedright\arraybackslash\leavevmode}p{0.38\linewidth}>{\raggedright\arraybackslash\leavevmode}p{0.17\linewidth}}
\toprule
\textbf{Method} & \textbf{Hardware} & \textbf{Calibration and labels} & \textbf{Used in} \\
\midrule
GazeField & Meta Aria Gen~1 & H1: 16 radial smooth-pursuit trajectories on a screen, head on a chin rest. H2, H3: phone-guided spiral scan, labels from the phone's head pose (Eq.~\ref{eq:target-ray}) & H1--H3; \S\ref{sec:depth-test} \\
Polynomial regression & Meta Aria Gen~1 & Second-order polynomial (Eq.~\ref{eq:poly}, $n=2$)~{\cite{cherif2002adaptive}} fitted to the on-screen target coordinates of the same H1 smooth-pursuit samples & H1 \\
Pupil Labs Core & Pupil Labs Core headset, separate session & Five-point calibration; 3D eye model~{\cite{kassner2014pupil}} & H1; H2 setup time \\
MPS personalized gaze & Aria recordings, processed offline by Meta's cloud service & Per-participant calibration~{\cite{projectaria_mps}} & H1; H2 reference; \S\ref{sec:depth-test} \\
Social Eye model & Aria eye images & None: Meta's open-source pre-trained model, run without calibration~{\cite{projectaria_eyetracking}} & H2 generic reference; \S\ref{sec:depth-test} \\
CalibMe-style & Meta Aria Gen~1 and phone & ArUco marker on a phone screen, detected by the Aria scene camera while the head moves; second-order polynomial to scene-image coordinates~{\cite{santini2017calibme}} & \S\ref{sec:depth-test}; App.~\ref{app:depth-test} \\
Single-point, nine-point & Meta Aria Gen~1 & Calibrated on one and nine targets & \S\ref{sec:depth-test}; App.~\ref{app:depth-test} \\
\bottomrule
\end{tabular}
\end{table*}

\subsection{Apparatus and Data Acquisition Setup}
\label{sec:apparatus}

We recruited 20 participants (10 men and 10 women) aged 21--57 years
($\mathrm{median}=24$); three reported normally wearing corrective lenses.
Participants who normally wore corrective lenses were still able to see the
visual targets clearly during the study after removing them in all sessions.
The study was approved by the Institutional Review Board of the University of California San Diego, and all participants provided written informed consent.

As shown in Fig.~\ref{fig:gazefield-generation}, participants wore Meta Aria
Gen~1 glasses while seated in front of a 32-inch $1920\times1080$ monitor
positioned approximately 1\,m away. A chin rest was used to stabilize head
position so that gaze changes were produced primarily by eye movement. The
glasses streamed a $1280\times480$ grayscale infrared stereo eye frame and a
$1408\times1408$ RGB scene frame at approximately 20\,Hz; each stereo eye frame
was split into left- and right-eye crops of $640\times480$\,px. The monitor
provided an FoV of approximately $39.0^\circ\times22.5^\circ$ and presented
stimuli at 60\,Hz. Four AprilTag fiducials placed at the display corners
registered scene-camera coordinates to the display surface.
During GazeField acquisition, participants followed a 40-pixel red target moving
continuously along 16 radial trajectories spanning the screen. Each trial lasted
approximately one minute, and participants tracked the target using smooth
pursuit while keeping the head fixed by the chin rest. For each frame, we
recorded the pupil center in eye-camera coordinates together with the
corresponding gaze yaw and pitch,
$(x_i, y_i, \psi_i, \theta_i)$, which were used to construct the personalized
GazeField.

\subsection{Measures and Sample Validity}
\label{sec:measures}
\label{sec:results}

We report \emph{angular error} (AE), defined as the angular difference between
predicted and reference gaze directions. Frame-level estimates are first
aggregated within each participant, with the participant treated as the unit of
analysis. For smooth pursuit, we additionally report $r^2$ for the horizontal
and vertical trajectories as a measure of trajectory correspondence.

A GazeField is accepted only when its acquisition support satisfies the required
coverage criterion; otherwise, the participant repeats or extends the acquisition
motion. All H1 and H2 recordings included in the analysis met this criterion.
During evaluation, frames with invalid pupil detections or gaze queries outside
the supported GazeField region are excluded from AE calculation. Because
frame-level rejection counts were not retained for H1, we report accuracy for
valid outputs only. H1 accuracy is therefore conditional on a valid GazeField output and is not a common-frame comparison with the other methods; such a comparison is left to future work (\S\ref{sec:confirmatory}).

\subsection{H1 Evaluation Design and Baselines}
\label{sec:eval-accuracy}

H1 evaluates GazeField in a controlled laboratory setting before introducing
the phone-based acquisition interface. The same 20 participants completed both
fixation and smooth-pursuit tasks. This design evaluates the GazeField representation under controlled conditions before testing phone-based generation in H2. H1 and H2 were conducted on separate days; within each session, the order of conditions was randomized for each participant.

\textbf{Benchmarking methods.}
We compare GazeField with a polynomial-regression baseline, Pupil Labs Core, and the personalized (calibrated) eye-gaze output of Meta Aria Machine Perception Services (MPS). The polynomial baseline maps the pupil center
$(x_c,y_c)$ independently to the horizontal and vertical screen coordinates
using~\cite{cherif2002adaptive}
\begin{equation}
\label{eq:poly}
q_{\mathrm{PoG}}=a_0+\sum_{u=1}^{n}\sum_{v=0}^{u}
a_{u,v}x_c^{u-v}y_c^v,\qquad q\in\{x,y\}.
\end{equation}
We use $n=2$, fitted for each participant to the same smooth-pursuit samples used to build that participant's GazeField. Pupil Labs Core serves as a commercial monocular reference based on a 3D eye
model with a five-point calibration~\cite{kassner2014pupil}; it was recorded in a separate session in which participants wore the Pupil Labs Core headset. The Aria recordings were also processed with MPS, Meta's cloud post-processing service for Aria recordings. MPS returns a general gaze estimate for every recording and, when the recording includes a per-participant eye-gaze calibration, an additional personalized estimate; we report the personalized output~\cite{engel2023project,projectaria_mps}.

\subsection{Controlled Fixation and Commercial References}
\label{sec:h1-explicit}

\begin{figure*}[t]
\centering
    \includegraphics[width=\dimexpr\linewidth-2pt\relax]{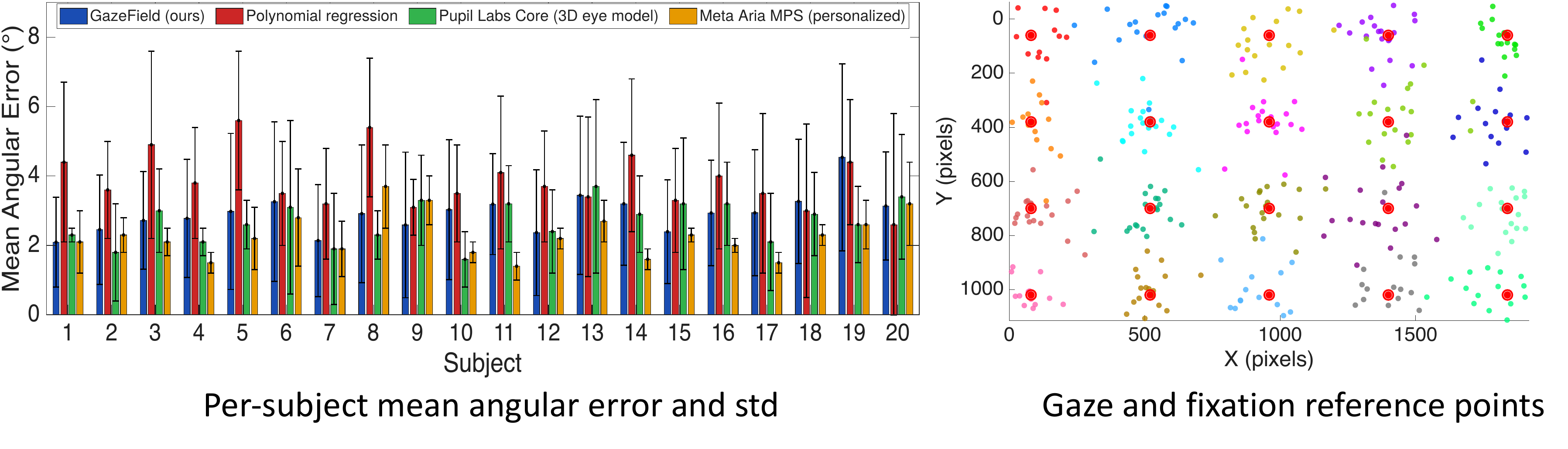}
\caption{Controlled fixation evaluation. Left: Per-participant mean angular error
(bars) and within-participant standard deviation (error bars)
across 20 participants for GazeField ($2.83^\circ\pm0.42^\circ$), polynomial
regression ($3.86^\circ\pm0.80^\circ$), Pupil Labs Core
($2.68^\circ\pm0.60^\circ$), and Meta Aria MPS personalized gaze
($2.28^\circ\pm0.63^\circ$). Right: estimated gaze points of one participant, colored by
target, around the $4\times5$ fixation targets (red circles) in screen pixel
coordinates.}
    \label{fig:task1_fixation}
    \Description{Two panels. Left, a grouped bar chart of mean angular error, with
standard-deviation error bars, for each of 20 participants and four methods:
GazeField, polynomial regression, Pupil Labs Core with a 3D eye model, and Meta
Aria MPS personalized gaze. Errors are mostly between 1.5 and 4 degrees;
polynomial regression has the highest error for most participants, and GazeField
ranges from about 2 to 4.5 degrees. Right, a scatter plot in screen pixel
coordinates of one participant's estimated gaze points, colored by target, clustered around a
4-by-5 grid of red fixation targets.}
\end{figure*}

\textbf{Task 1: Fixation points.}
Participants sat at a fixed distance with their head stabilized by a chin rest
and sequentially fixated on a $4\times5$ target layout shown in Figure~\ref{fig:task1_fixation} (right, with one participant's gaze estimates). Each target was displayed
for 5\,s; the first and last second were excluded to reduce transient saccadic
effects.

\begin{figure*}[t]
\centering
    \includegraphics[width=\dimexpr\linewidth-2pt\relax]{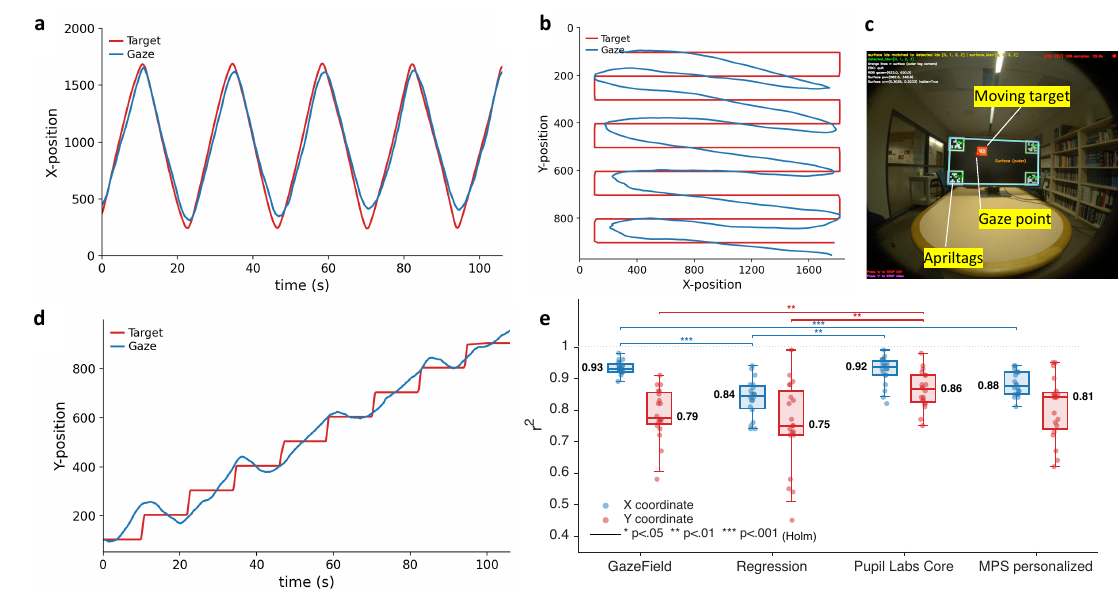}
\caption{Controlled smooth-pursuit evaluation. Horizontal and vertical target
trajectories and observed $r^2$ distributions for GazeField, regression, Pupil
Labs Core, and Meta Aria MPS personalized gaze. Panels (a), (b), and (d) show one participant.
(a)~Horizontal target and gaze position over time; (b)~two-dimensional target and gaze paths;
(c)~scene-camera view with the AprilTag-marked monitor, the moving target, and the gaze point;
(d)~vertical target and gaze position over time; (e)~participant-level $r^2$ for the horizontal (X)
and vertical (Y) coordinates across 20 participants, with Holm-corrected Wilcoxon comparisons.}
    \label{fig5}
    \Description{Five panels for the smooth-pursuit task, in two rows. Top row, left to right: (a) one
participant's horizontal target and gaze position over about 100 seconds: the gaze curve closely follows the
target's sinusoidal motion; (b) the same participant's two-dimensional path: the target follows a
rectangular zigzag and the gaze path traces it with rounded corners; (c) the scene-camera view of the
monitor, with AprilTag markers at its corners, the moving target, and the estimated gaze point. Bottom row:
(d) the participant's vertical position over time: the target moves down the screen in steps and the gaze
follows with small overshoots; (e) box plots of r-squared for the horizontal (X) and vertical (Y)
coordinates for GazeField, regression, Pupil Labs Core, and Meta Aria MPS
personalized gaze across 20 participants; mean horizontal values are 0.93, 0.84, 0.92, and 0.88, and
mean vertical values are 0.79, 0.75, 0.86, and 0.81, with significance brackets.}
\end{figure*}

Fig.~\ref{fig:task1_fixation} compares per-participant mean angular error (AE). GazeField achieved a mean AE of $2.83^\circ \pm 0.42^\circ$, compared with $3.86^\circ \pm 0.80^\circ$ for polynomial regression, $2.68^\circ \pm 0.60^\circ$ for Pupil Labs Core, and $2.28^\circ \pm 0.63^\circ$ for Meta Aria MPS personalized gaze. Relative to these references, GazeField's mean AE was $1.03^\circ$ lower than polynomial regression, $0.15^\circ$ higher than Pupil Labs Core, and $0.55^\circ$ higher than MPS. The corresponding across-participant standard deviations were $0.42^\circ$, $0.80^\circ$, $0.60^\circ$, and $0.63^\circ$, respectively.

These results place GazeField between the polynomial baseline and the two established wearable eye-tracking references in mean fixation accuracy. GazeField does not outperform Pupil Labs Core or Meta Aria MPS in mean AE, and we therefore do not interpret H1 as demonstrating superior raw fixation accuracy over these commercial pipelines, one of which (MPS) is itself calibrated to each participant. However, the absolute differences are modest, particularly relative to Pupil Labs Core, and GazeField shows lower across-participant variation than both references in the present dataset. We therefore view H1 as establishing that the personalized GazeField representation provides a competitive accuracy foundation while retaining the representation needed for the lightweight in-session realignment evaluated in H3. The primary objective of GazeField is not to establish a new raw-accuracy ceiling, but to maintain useful personalized gaze estimation while enabling rapid recovery from glasses-to-face displacement without requiring full recalibration.

\subsection{Continuous Gaze Estimation Under Smooth Pursuit}
\label{sec:h1-pursuit}

\textbf{Task 2: Smooth pursuit.}
Participants continuously followed a moving red box
(Fig.~\ref{fig5}). Unlike Task~1, no chin rest was used. Panels (a), (d), and (b)
compare the target trajectory with one participant's horizontal, vertical, and
two-dimensional gaze trajectories, while panel (e) summarizes
participant-level $r^2$ and panel (c) shows the scene-camera view of the setup. We interpret $r^2$ only as a measure of trajectory
correspondence alongside AE.

Across 20 participants, GazeField achieved a mean horizontal $r^2 = 0.93 \pm 0.02$,
compared with $.92\pm.04$ for Pupil Labs, $.88\pm.04$ for Meta Aria MPS personalized gaze, and
$.84\pm.06$ for regression. For the vertical trajectory, the corresponding
values were $.79\pm.08$, $.86\pm.06$, $.81\pm.09$, and $.75\pm.13$.
Holm-corrected Wilcoxon tests showed higher horizontal $r^2$ for GazeField
and Pupil Labs than for regression (both $p<.01$), and higher vertical $r^2$ for
Pupil Labs than for regression ($p = 0.0012$). Overall, trajectory correspondence was higher horizontally than vertically. The lower vertical $r^2$ was associated with modest overshoot but still indicated consistent tracking of the target trajectory.

Together, the fixation and smooth-pursuit results support H1 by showing that
GazeField achieves lower observed fixation error than polynomial regression and
can track continuous gaze trajectories under controlled conditions. The disturbance and realignment scenarios are evaluated separately in
H3.

\subsection[Accuracy Across Viewing Distances]{\texorpdfstring{Accuracy Across Viewing Distances}{Accuracy Across Viewing Distances}}
\label{sec:depth-test}

\begin{figure*}[t]
    \centering
    \includegraphics[width=\dimexpr\textwidth-2pt\relax]{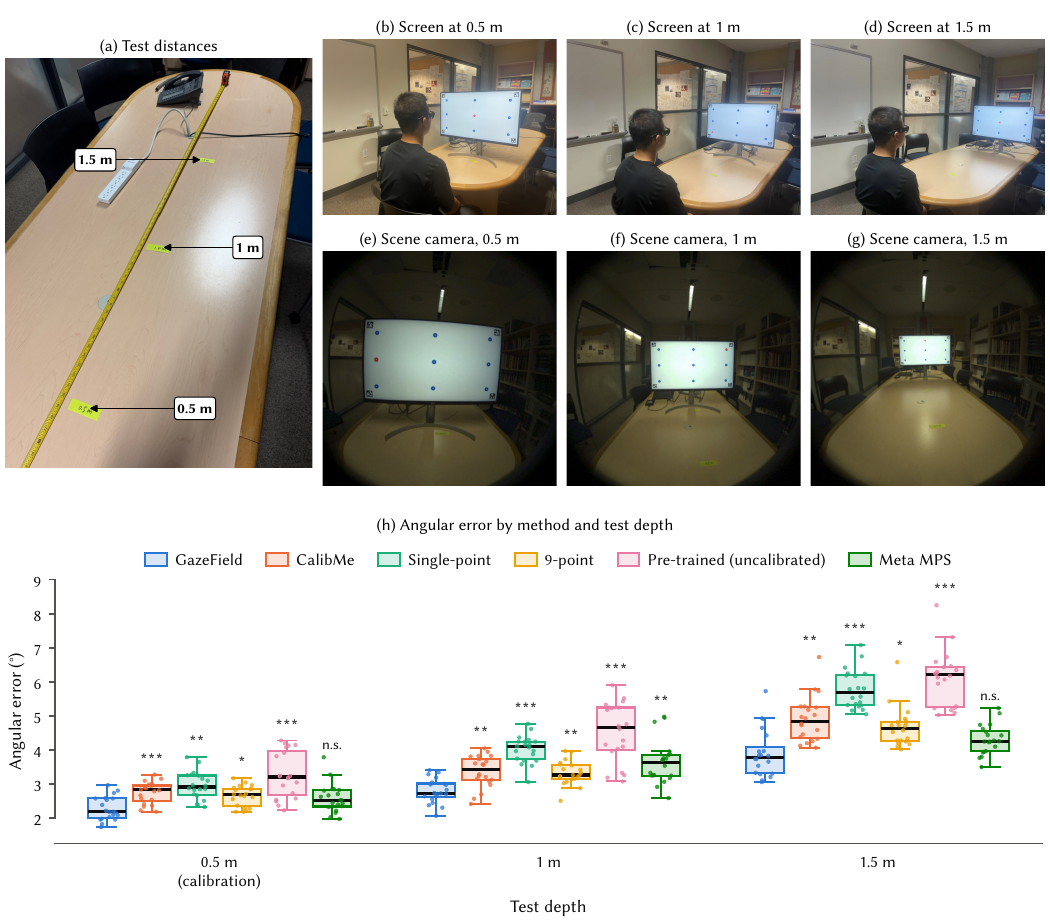}
    \caption{\textbf{Depth test: setup and angular error by method and test depth.} (a)~Test
    distances marked on the table with a tape measure. (b--d)~A participant wearing the Aria glasses with the
    screen at 0.5, 1, and 1.5\,m. (e--g)~Aria scene-camera view of the $3\times3$ fixed-dot test at each
    distance; the dot to fixate is red, and AprilTags mark the screen corners. (h)~Angular error ($N=20$; all
    methods calibrated at 0.5\,m). ``Pre-trained
    (uncalibrated)'' is the Social Eye Tracking model run without calibration;
    ``CalibMe'' is the CalibMe-style reimplementation;
    ``Meta MPS'' is MPS personalized gaze. Boxes show quartiles, the black line
    the median, and whiskers $1.5\times$IQR; dots are individual participants.
    Marks give Wilcoxon signed-rank tests against GazeField at the same depth,
    Holm-corrected over the 15 pairs at that depth: * $p<.05$, ** $p<.01$,
    *** $p<.001$.}
    \Description{Top: a photo of a table with a tape measure and notes at 0.5, 1 and 1.5 meters; three photos of a seated participant wearing the glasses, seen from behind, with a monitor showing a three-by-three grid of dots and corner markers at each of the three distances; and the corresponding three fisheye views from the glasses' scene camera, in which the monitor appears smaller as the distance grows. Bottom: box plot of angular error in degrees for six methods at three test distances, 0.5, 1 and 1.5 meters, with one dot per participant. Errors rise with distance for every method. GazeField has the lowest median at each distance: about 2.2 degrees at 0.5 meters, 2.7 at 1 meter and 3.8 at 1.5 meters. The CalibMe-style calibration has medians of about 2.8, 3.4 and 4.9 degrees; single-point about 2.9, 4.1 and 5.7; nine-point about 2.7, 3.3 and 4.6; the pre-trained uncalibrated model about 3.2, 4.7 and 6.2; and Meta MPS personalized gaze about 2.5, 3.6 and 4.3. Significance marks above the boxes show that GazeField is more accurate than every other method at every distance except Meta MPS at 0.5 and 1.5 meters.}
    \label{fig:depth-test}
\end{figure*}

To compare GazeField with other calibration methods on the same hardware
and beyond the calibration distance, the same 20 participants completed an
additional session. Six methods were calibrated at 0.5\,m and tested at 0.5, 1,
and 1.5\,m on a $3\times3$ grid (Fig.~\ref{fig:depth-test}a--g): GazeField, a
CalibMe-style reimplementation~\cite{santini2017calibme}, single-point and
nine-point calibration, the uncalibrated Social Eye Tracking
model~\cite{projectaria_eyetracking}, and MPS personalized gaze.
Appendix~\ref{app:depth-test} gives the procedure and the full statistics.
GazeField had the lowest median error at every depth ($2.19^\circ$,
$2.74^\circ$, and $3.79^\circ$; Fig.~\ref{fig:depth-test}h). It was
significantly more accurate than all other methods at every depth, except MPS
personalized gaze, from which it differed significantly only at 1\,m. Its
increase in error from 0.5 to 1.5\,m was the smallest ($+1.38^\circ$),
consistent with per-eye labels that handle parallax and vergence
(\S\ref{sec:h2-labels}). Unlike in H1, where MPS had lower error
(\S\ref{sec:h1-explicit}), GazeField ranked first here; the two tests differ in
viewing distance, target layout, head stabilization, and session.

\begin{figure*}[t]
    \centering
    \begin{minipage}{\dimexpr\textwidth-2pt\relax}\centering
    \begin{minipage}[b]{0.487\linewidth}\centering
        \includegraphics[width=\linewidth]{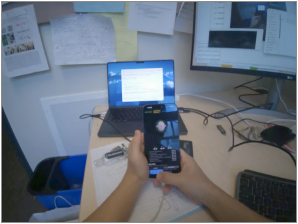}\\[2pt]
        {\small (a) Egocentric view}
    \end{minipage}\hfill
    \begin{minipage}[b]{0.508\linewidth}\centering
        \includegraphics[width=\linewidth]{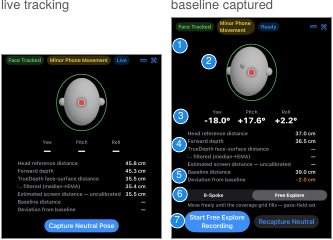}\\[2pt]
        {\small (b) Stage~1: capture neutral pose}
    \end{minipage}\\[8pt]
    \includegraphics[width=\linewidth]{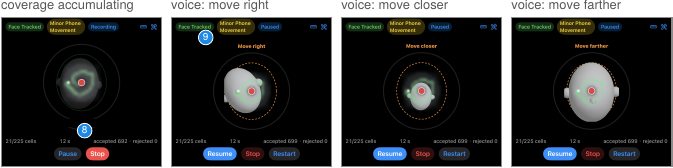}\\[2pt]
    {\small (c) Stage~2: free-explore recording with real-time guidance}
    \end{minipage}
    \caption{\textbf{Phone interaction for GazeField generation.}
    \textbf{(a)} Egocentric view of the phone-guided scan. \textbf{(b)} Stage~1
    captures a neutral pose, fixing the reference distance and zeroing the
    deviation display; left: live tracking, right: baseline captured. \textbf{(c)} During Stage~2, the user fixates the screen
    center and freely explores the head-motion range. Accepted samples fill the
    coverage grid; spoken and on-screen prompts request a direction or distance
    correction when a sample falls outside the accepted range; from left to
    right: coverage accumulating, and the voice prompts ``move right'', ``move closer'',
    and ``move farther''. Numbered markers: (1)~face tracking quality, phone
    stability (IMU), and session state; (2)~live 3D head-pose avatar with the screen-center gaze target;
    (3)~head pose from the TrueDepth camera in real time (yaw, pitch, roll); (4)~face-surface distance
    from TrueDepth, raw and EMA-filtered; (5)~fixed face-to-phone distance: the baseline captured in
    Stage~1 (39.0\,cm here) and the live deviation from it, which drives the prompts; (6)~recording mode:
    eight-spoke sweep or free explore; (7)~capture-neutral and start-recording controls; (8)~coverage
    grid fill (cells visited) with accepted/rejected sample counts; (9)~voice and on-screen correction
    prompt, with the orange target distance ring.}
    \Description{Three panels. (a) Photograph. A photograph taken from the wearer's viewpoint in an office; both hands hold an iPhone upright in front of the wearer, its screen showing the GazeField acquisition app, with a laptop, a monitor, a keyboard and papers on the wall behind it. (b) Two iPhone screenshots of Stage 1 of the GazeField acquisition app, on a black background. The left one, labeled live tracking, shows status chips Face Tracked, Minor Phone Movement and Live, a grey 3D head avatar with a red center dot inside a green ellipse, dashes for yaw, pitch and roll, a list of distances (head reference distance 45.8 cm, forward depth 45.3 cm, TrueDepth face-surface distance 36.5 cm, filtered 35.4 cm, estimated screen distance 35.5 cm, baseline distance and deviation empty) and a Capture Neutral Pose button. The right one, labeled baseline captured, shows the status Ready, yaw minus 18.0 degrees, pitch plus 17.6 degrees and roll plus 2.2 degrees, baseline distance 39.0 cm and deviation from baseline minus 2.0 cm in orange, an 8-Spoke or Free Explore toggle with Free Explore selected, and buttons Start Free Explore Recording and Recapture Neutral; blue numbered markers 1 to 7 point to the status chips, the avatar, the angle readout, the distance rows, the baseline rows, the mode toggle and the buttons. (c) Four iPhone screenshots of Stage 2 of the GazeField acquisition app, taken during recording, each with the head avatar inside a circular coverage area and a footer reading 21/225 cells, 12 s, and accepted 692 or 699, rejected 0. The first, labeled coverage accumulating, shows green coverage marks and Pause and Stop buttons, with marker 8 on the coverage area. The other three are paused, with an orange prompt reading Move right, Move closer or Move farther, an orange dashed target-distance ring, and Resume, Stop and Restart buttons; marker 9 is on the Move right screenshot.}
    \label{fig:phone-interface}
\end{figure*}

\section{Hypothesis 2 (H2): Phone-Based GazeField Generation}
\label{sec:h2}

\begin{figure*}[t]
\centering
    \includegraphics[width=\dimexpr\linewidth-2pt\relax]{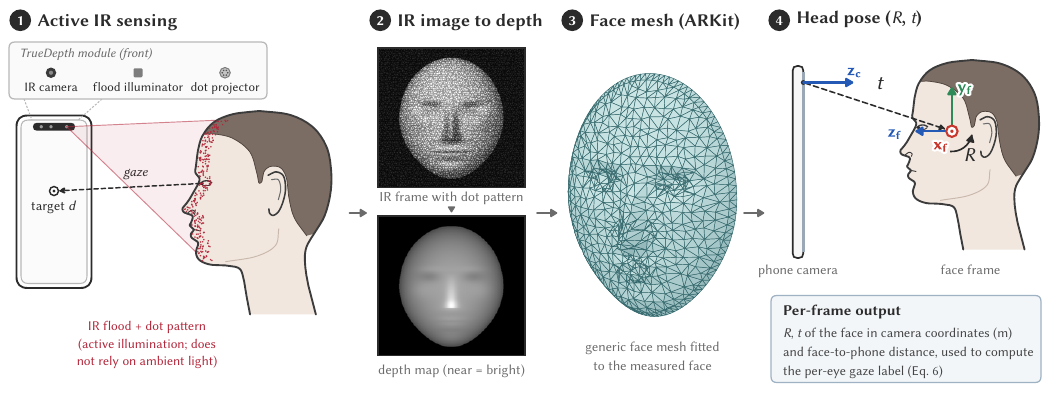}
    \caption{\textbf{How the phone measures head pose.} (1)~The TrueDepth module's flood illuminator
    and dot projector illuminate the face with near-infrared light, including a structured dot pattern,
    while the user fixates the on-screen target
    $\mathbf d$; because the illumination is active, sensing does not rely on ambient light. (2)~The IR
    camera captures the reflected pattern, from which per-pixel depth is recovered. (3)~ARKit conforms a
    generic face mesh to the measured
    face~\cite{apple_arkit_face_tracking}. (4)~The fitted mesh gives the rotation $\mathbf R$ and
    translation $\mathbf t$ of the face relative to the phone camera at every frame (side view; $\odot$ marks
    an axis pointing out of the page); with the on-screen target $\mathbf d$ and the eye center
    $\mathbf e$, these yield the per-eye gaze label (Eq.~\ref{eq:target-ray}). Not to scale; the IR frame,
    depth map and mesh are illustrative renderings.}
    \Description{Four-step diagram. A person in profile faces a phone, drawn from the front with its TrueDepth notch at the top; near-infrared light and red dots from the notch fall on the face, and a dashed line shows the gaze to a target on the phone screen. An inset shows the module's IR camera, flood illuminator and dot projector. The captured infrared frame with dots becomes a grey depth map, and a shaded triangle mesh is fitted to the face. In a side view, coordinate axes on the phone camera and on the head are linked by a translation arrow t and a rotation arrow R, the head pose used to compute gaze labels.}
    \label{fig:truedepth-headpose}
\end{figure*}

H1 validates the dense GazeField representation under controlled laboratory
geometry. H2 evaluates whether phone-based acquisition can achieve comparable
eye-tracking accuracy. The implementation uses the same Meta Aria Gen~1 eye
stream and GazeField construction as H1, while an iPhone TrueDepth camera
provides head pose and face-to-phone distance (Fig.~\ref{fig:truedepth-headpose}). The same 20 participants completed
a within-participant comparison of four phone-guided head-motion protocols, a
generic model, and a laboratory-calibration reference. 

\subsection{Phone Apparatus and Acquisition Interaction}
\label{sec:h2-interface}
The interaction follows a Face ID--like enrollment pattern. At the start of a
recording session, the user holds the phone approximately 30--60\,cm away (Fig.~\ref{fig:phone-interface}a) and
captures a neutral head pose, which establishes the reference distance and pose
(Fig.~\ref{fig:phone-interface}b). The user then fixates on a stationary dot at
the screen center while turning and tilting the head to explore the reachable
gaze field (Fig.~\ref{fig:phone-interface}c). Because fixation is maintained,
the compensatory eye-in-head angle varies with head pose, allowing the phone to
provide a gaze-direction label for each pupil sample. Acquisition ends when
sufficient field coverage is reached rather than after a fixed multi-target
sequence.

As shown in Fig.~\ref{fig:phone-interface}c, the interface partitions a range of
$\pm33^\circ$ yaw and $\pm28^\circ$ pitch into a $17\times17$ grid, with cell
size $3.88^\circ\times3.29^\circ$. An elliptical mask marks 225 of the 289
cells as required. A cell is considered covered after eight accepted samples,
and acquisition completes when at least 90\% of the required cells are covered.
The maximum half-cell diagonal is $2.55^\circ$, below the $3^\circ$ minimum
interpolation bandwidth used for GazeField construction.

Visited cells are displayed as a translucent green overlay
(Fig.~\ref{fig:phone-interface}c). Samples are accepted only when the face is
tracked, the phone is stable, head angular velocity is below $120^\circ$/s,
face displacement remains within the configured bounds, and face-to-phone
distance stays within 4\,cm of the neutral baseline. Otherwise, the sample is
rejected and the interface provides voice-based corrective feedback
(Fig.~\ref{fig:phone-interface}c). Appendix~\ref{app:demo-frames} shows the app during a recording, including frames rejected because the face was not tracked.

\subsection{Phone-Based Acquisition Protocols and Accuracy}
\label{sec:h2-accuracy}

Each participant completed four phone-guided GazeField generation trajectories:
8-spoke, spiral, Z-horizontal, and Z-vertical. The 8-spoke pattern sampled eight
radial directions from neutral; the spiral gradually expanded outward; and the
two Z patterns emphasized horizontal or vertical sweeps across the yaw--pitch
space. The spiral is a heuristic design adapted from Face ID enrollment on
the iPhone: the user keeps fixating the target while the head circles around it,
a familiar and continuous movement without the stops and reversals of the
8-spoke and Z patterns, and a single outward spiral passes through all
directions and eccentricities of the field.

We additionally evaluated the Project Aria Social Eye Tracking model, an open-source pre-trained gaze-estimation model for Aria eye-camera images released by Meta and run without calibration~\cite{projectaria_eyetracking}\footnote{\url{https://github.com/facebookresearch/projectaria_eyetracking}}, and Meta Aria MPS personalized eye gaze, which is calibrated for each participant~\cite{projectaria_mps}. The uncalibrated Social Eye Tracking model
serves as a generic reference, while MPS personalized gaze serves as the
laboratory reference. As in H1 (\S\ref{sec:eval-accuracy}), the order of the phone-guided protocols and reference conditions was randomized for each participant within the session. We used a Friedman omnibus test followed by Wilcoxon
signed-rank tests for all 15 paired comparisons, with Holm correction. For the
six-condition comparison, AE was aggregated within participant over the valid
evaluation targets available for each condition. The subsequent
phone--laboratory equivalence analysis used a separate matched evaluation set
restricted to identical held-out targets with valid estimates in both
conditions.

\begin{figure*}[t]
\centering
\includegraphics[width=\dimexpr\linewidth-2pt\relax]{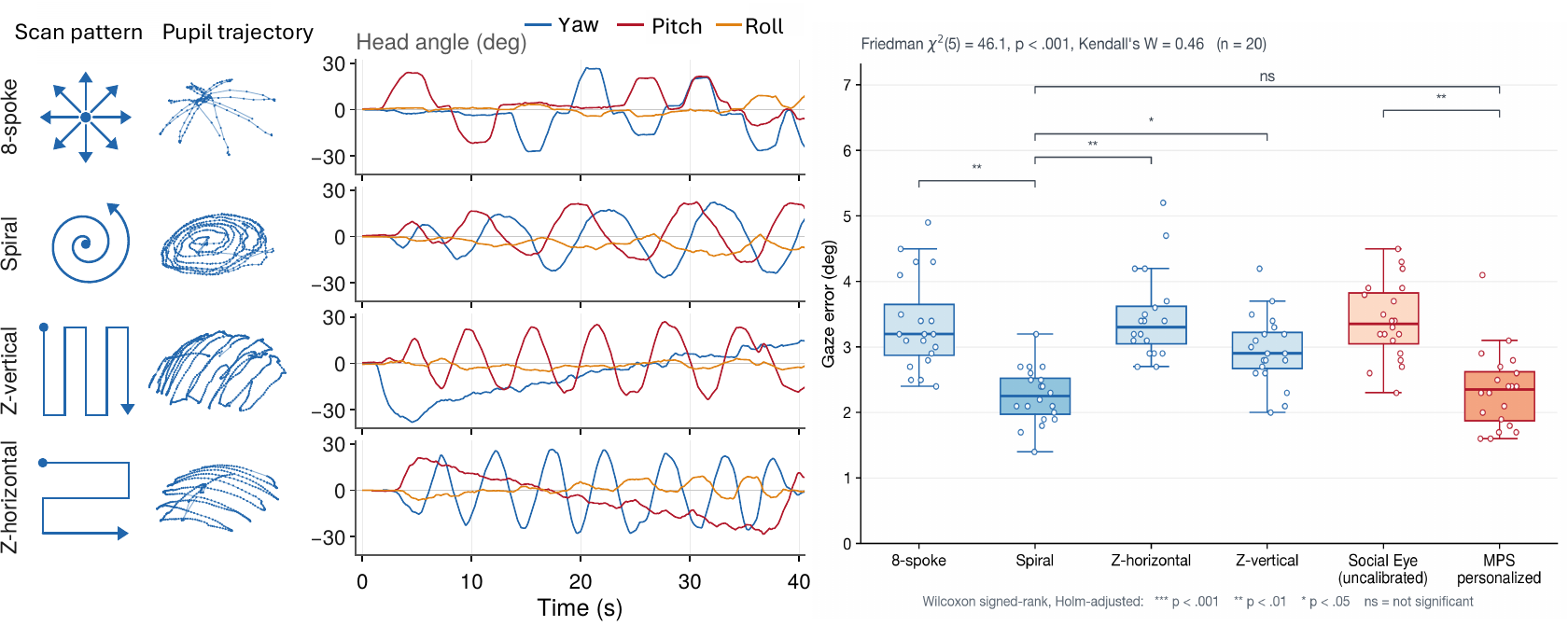}
\caption{\textbf{Phone-guided generation trajectories and accuracy.}
\textbf{Left:} intended scan pattern, recorded pupil trajectories, and yaw,
pitch, and roll traces for the 8-spoke, spiral, Z-vertical, and Z-horizontal
protocols. \textbf{Right:} within-participant angular error for the four
phone-guided protocols and two Meta reference conditions (the uncalibrated Social Eye Tracking model and MPS personalized gaze) ($N=20$). Boxes show
medians and interquartile ranges; points are participants. The Friedman omnibus
test was significant ($\chi^2(5)=46.09$, $p=8.72\times10^{-9}$, Kendall's
$W=.46$); brackets show Wilcoxon signed-rank comparisons with Holm correction
across all 15 contrasts.}
\Description{Two parts. Left, for four head-motion protocols (8-spoke, spiral, Z-vertical,
Z-horizontal), an icon of the intended scan pattern, the recorded pupil
trajectory, and 40 seconds of head yaw, pitch, and roll; the spiral fills the
pupil trajectory evenly, while the 8-spoke pattern concentrates samples along
radial lines. Right, box plots of gaze error for 20 participants under six
conditions: the four phone protocols, the uncalibrated Social Eye model, and MPS
personalized gaze. Spiral (median about 2.2 degrees) and MPS personalized gaze (about
2.3 degrees) have the lowest errors; 8-spoke, Z-horizontal, and the uncalibrated
Social Eye model are around 3.2 to 3.4 degrees. Brackets mark Holm-adjusted
Wilcoxon comparisons; spiral versus MPS personalized gaze is not significant.}
\label{fig:phone-scan-results}
\end{figure*}

Figure~\ref{fig:phone-scan-results} relates the motion elicited by each phone
protocol to its resulting accuracy. The left panels show the distinct
pupil-space and head-pose trajectories, while the right panel compares the
resulting GazeFields. Among the phone-guided protocols, the spiral achieved the
lowest mean AE ($2.26^\circ \pm 0.42^\circ$), compared with 8-spoke
($3.35^\circ \pm 0.72^\circ$), Z-horizontal
($3.46^\circ \pm 0.66^\circ$), and Z-vertical
($2.96^\circ \pm 0.53^\circ$). The spiral also outperformed the generic
Social Eye Tracking model ($3.40^\circ \pm 0.59^\circ$; Holm-adjusted
$p = 0.0017$, matched-pairs rank-biserial $r = -0.98$). Its observed error
was similar to the laboratory explicit-calibration reference (MPS personalized gaze)
($2.35^\circ \pm 0.61^\circ$), with no significant paired difference
(raw $p = 0.823$, Holm-adjusted $p = 1.0$, $r = -0.06$). These results
identify the spiral as the strongest tested phone-guided protocol and motivate
a direct equivalence analysis.

The descriptive values in Figure~\ref{fig:phone-scan-results} and the
equivalence analysis are based on different evaluation sets and therefore
should not be interpreted as duplicate estimates of the same quantity.
Figure~\ref{fig:phone-scan-results} summarizes each acquisition condition over
the valid evaluation targets available for that condition. In contrast, the
equivalence analysis is restricted to the common held-out targets for which
both the phone-generated GazeField and the laboratory reference (MPS personalized gaze) produced valid
estimates for the same participant and target. This matched-target restriction
is necessary for the paired comparison and changes both the participant-level
means and their across-participant dispersion. Consequently, the phone value
changes from $2.26^\circ \pm 0.42^\circ$ in the broader spiral-condition
comparison to $2.333^\circ \pm 0.180^\circ$ in the matched analysis, while
the laboratory value changes from $2.35^\circ \pm 0.61^\circ$ to
$2.354^\circ \pm 0.156^\circ$. The matched set was defined by common target
availability rather than by observed gaze-error magnitude.

To assess whether the remaining phone--laboratory difference was small enough
to be practically negligible, we used an equivalence margin of
$\pm 0.25^\circ$. This tolerance corresponds to approximately 10.6\% of the
$2.35^\circ$ laboratory reference error in the broader comparison. We use
this value as a conservative application-level criterion requiring the
phone-generated GazeField to remain within roughly one tenth of the laboratory
reference error, rather than interpreting a non-significant difference alone
as evidence of equivalence. The chosen margin is an empirical,
study-specific heuristic rather than an independently derived benchmark.

On the matched held-out target set, the laboratory reference (MPS personalized gaze) produced a mean AE
of $2.354^\circ \pm 0.156^\circ$, and phone calibration produced
$2.333^\circ \pm 0.180^\circ$. The paired mean difference was
$-0.021^\circ$ (95\% CI [$-0.053$, $+0.011$]). Because a non-significant
difference does not establish equivalence, we performed two one-sided tests
(TOST) using the $\pm 0.25^\circ$ practical equivalence margin described
above. The 90\% CI [$-0.048$, $+0.005$] fell entirely within this margin
(TOST $p < 0.001$), supporting equivalence between the phone-generated GazeField and the laboratory reference (MPS personalized gaze) under this practical tolerance.
Appendix~\ref{app:h2-equivalence} presents the paired error and agreement plots.

\subsection{Label Correction for Parallax and Vergence}
\label{sec:h2-labels}

Negating head rotation does not provide an exact gaze label for a near target
because the eye is offset from the head's rotation center. Let $\mathbf R$ and
$\mathbf t$ denote the head pose in phone-camera coordinates, $\mathbf e$ the
eye center in the head frame, and $\mathbf d$ the fixation target in camera
coordinates. For each eye, we compute the target ray as
\begin{equation}
\label{eq:target-ray}
\mathbf v_h=\mathbf R^{\top}\!\left[\mathbf d-(\mathbf R\mathbf e+\mathbf t)\right],
\quad
(\psi,\theta)=\left(\operatorname{atan2}(v_x,v_z),
\operatorname{atan2}(v_y,v_z)\right).
\end{equation}

At a 35\,cm target distance, the naive negated-head-yaw label differs from this
geometric label by $2.05^\circ$, $4.00^\circ$, and $5.75^\circ$ at head yaws of
$10^\circ$, $20^\circ$, and $30^\circ$, respectively. Computing the ray
separately for each eye also captures distance-dependent vergence: the per-eye
term changes from approximately $\pm7.6^\circ$ at 30\,cm to $\pm3.4^\circ$ at
60\,cm. These calculations show that both parallax and vergence corrections are
large enough to affect gaze labeling. Appendix~\ref{app:phone} provides the full derivation.

Appendix~\ref{app:phone-engineering} further summarizes the phone--eyewear
synchronization check and a single-session phone--screen comparison. These
engineering checks support sub-frame label matching and approximate agreement
in field direction and scale, while the paired H2 equivalence analysis above
evaluates the resulting acquisition accuracy.

\subsection[Setup Time]{\texorpdfstring{Setup Time}{Setup Time}}
\label{sec:ux-feedback}

We recorded end-to-end setup time for each calibration condition.
Setup time was measured from the start of the calibration procedure, including
initialization and participant instructions, until the system completed
calibration and was ready for gaze estimation. The same timing boundaries were
applied to the GazeField phone-guided procedure and the Pupil Labs Core
five-point calibration. Mean end-to-end setup time was 90\,s for GazeField and
72\,s for the Pupil Labs Core five-point procedure. We report these timing
values descriptively as an interaction-efficiency measure rather than as a
separate inferential comparison. The 90\,s setup is a one-time
personalization cost; after a glasses shift, GazeField restores alignment from about
5--10\,s of head motion (\S\ref{sec:realign}) rather than a full
recalibration. The two durations are not measured in the same way: the 90\,s is end to end, including instructions, whereas 5--10\,s is the duration of the head motion itself (\S\ref{sec:confirmatory}).

\section{Hypothesis 3 (H3): In-Session Realignment}
\label{sec:h3}

After establishing the dense GazeField representation and selecting the spiral
acquisition protocol, we evaluate H3 under controlled glasses-to-face
displacement. The same 20 participants described in
\S\ref{sec:apparatus} completed disturbance--recovery trials using the H2
phone-based apparatus.

\subsection{Alignment Tolerance Under Controlled Perturbation}
\label{sec:h3-tolerance}

\begin{table*}[t]
\centering
\caption{Ablation study on artificially shifted template centers.
These data are separate from the H1 fixation dataset in
Fig.~\ref{fig:task1_fixation}. Yaw and pitch AE are in degrees; values are
mean $\pm$ SD across participants. Negative $r^2$ values indicate predictions
worse than the mean target position.}
\label{tab:center_shift_combined}
\Description{Table of gaze error when the GazeField template center is shifted artificially by 0, 5, 10, 15 and 20 pixels, separately for rightward and downward shifts. For each shift it lists yaw and pitch angular error in degrees and the r-squared of the horizontal and vertical trajectories, as mean plus or minus standard deviation. At 0 pixels the errors are 2.71 degrees yaw and 2.89 degrees pitch with r-squared 0.971 and 0.819. A 5-pixel shift changes the errors only slightly, whereas from 10 pixels onward errors rise to between about 4 and 11 degrees and r-squared drops sharply, in some cases below zero.}
\resizebox{\textwidth}{!}{
\begin{tabular}{lcccccccc}
\toprule
\multirow{2}{*}{\textbf{Center Shift}}
& \multicolumn{4}{c}{\textbf{Rightward Shift}}
& \multicolumn{4}{c}{\textbf{Downward Shift}} \\
\cmidrule(lr){2-5} \cmidrule(lr){6-9}
& \textbf{Yaw AE} & \textbf{Pitch AE} & \textbf{\(r^2_x\)} & \textbf{\(r^2_y\)}
& \textbf{Yaw AE} & \textbf{Pitch AE} & \textbf{\(r^2_x\)} & \textbf{\(r^2_y\)} \\
\midrule
0 px  & 2.71 $\pm$ 0.43 & 2.89 $\pm$ 0.37 & 0.971 $\pm$ 0.03 & 0.819 $\pm$ 0.08
      & 2.71 $\pm$ 0.43 & 2.89 $\pm$ 0.37 & 0.971 $\pm$ 0.03 & 0.819 $\pm$ 0.08 \\
5 px  & 2.81 $\pm$ 0.53 & 2.31 $\pm$ 0.45 & 0.920 $\pm$ 0.05 & 0.820 $\pm$ 0.13
      & 2.37 $\pm$ 0.45 & 3.29 $\pm$ 0.56 & 0.890 $\pm$ 0.04 & 0.630 $\pm$ 0.21 \\
10 px & 5.16 $\pm$ 1.25 & 8.63 $\pm$ 2.21 & 0.750 $\pm$ 0.18 & -0.720 $\pm$ 0.25
      & 4.08 $\pm$ 1.03 & 3.77 $\pm$ 1.06 & 0.780 $\pm$ 0.03 & 0.640 $\pm$ 0.58 \\
15 px & 9.36 $\pm$ 1.78 & 5.03 $\pm$ 1.23 & 0.446 $\pm$ 0.25 & 0.359 $\pm$ 0.33
      & 9.42 $\pm$ 2.06 & 8.80 $\pm$ 1.54 & 0.597 $\pm$ 0.25 & -0.857 $\pm$ 0.32 \\
20 px & 11.29 $\pm$ 2.86 & 8.55 $\pm$ 1.26 & 0.030 $\pm$ 0.41 & -0.679 $\pm$ 0.25
      & 8.50 $\pm$ 3.88 & 10.54 $\pm$ 2.67 & 0.870 $\pm$ 0.03 & -1.750 $\pm$ 0.89 \\
\bottomrule
\end{tabular}}
\end{table*}

\begin{figure*}[t]
\centering
    \includegraphics[width=\dimexpr\linewidth-2pt\relax]{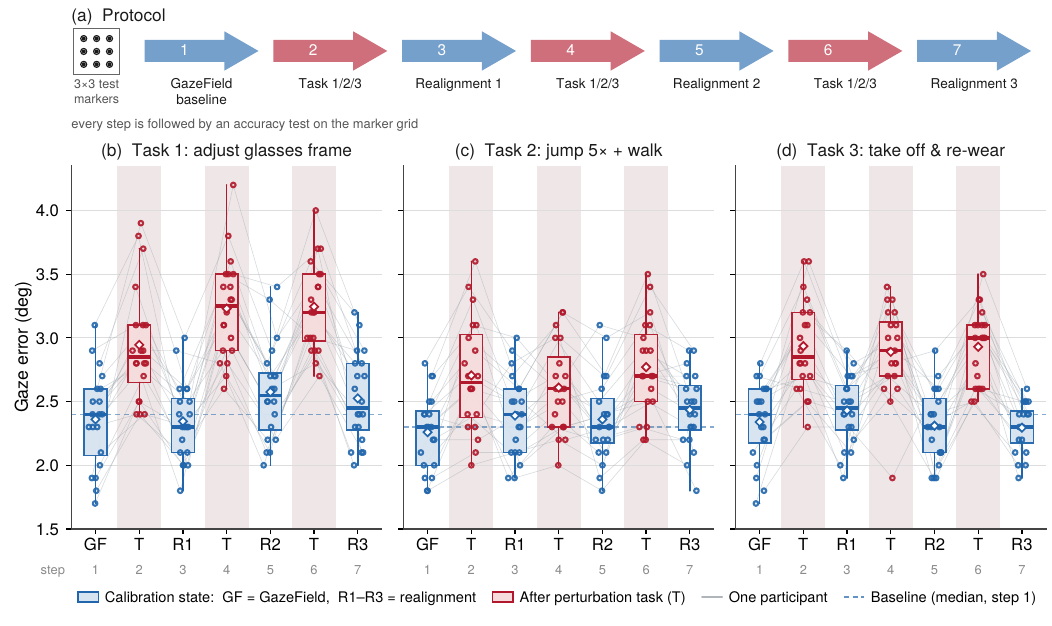}
    \caption{\textbf{Study protocol and gaze error across three
    disturbance tasks.} \textbf{(a)} Each disturbance task followed the same seven-step
    sequence: a baseline accuracy test of the participant's GazeField (step~1),
    which was generated once before the first task and reused for all three
    tasks, followed by three
    repetitions of a disturbance task (steps~2, 4, and 6; red), each followed
    by realignment (steps~3, 5, and 7; blue). Gaze accuracy was measured on a
    $3\times3$ marker grid at a viewing distance of 0.7\,m after every step. \textbf{(b--d)} Gaze error across
    the seven steps for (b) frame adjustment, (c) jumping five times followed
    by walking, and (d) removing and re-donning the glasses. Shaded bands mark
    measurements taken immediately after disturbance. Boxes show the median and
    interquartile range, diamonds mark
    the mean, open circles indicate individual participants ($N=20$), and gray
    lines connect repeated measurements from the same participant. The dashed
    line marks the median initial GazeField error. Averaged across the three
    repetitions, disturbance increased mean AE by $0.78^\circ$, $0.44^\circ$,
    and $0.58^\circ$ for Tasks~1--3, respectively. After realignment, mean
    residuals relative to the pre-disturbance baseline were $+0.13^\circ$,
    $+0.14^\circ$, and $+0.02^\circ$.}
    \Description{A protocol schematic above three box-plot panels. The schematic shows a 3-by-3
grid of test markers and seven numbered steps: GazeField baseline, task,
realignment 1, task, realignment 2, task, realignment 3; task steps are red and
realignment steps blue, and accuracy is tested on the marker grid, 0.7 m from
the eyes, after every step. Below, one panel per disturbance (adjust the glasses frame; jump five
times and walk; take off and re-wear the glasses) plots gaze error for 20
participants across the seven steps. In every panel, error rises from about 2.3
degrees to between about 2.6 and 3.3 degrees after each disturbance and falls
back near the dashed baseline after each realignment; gray lines connect each
participant's measurements.}
    \label{fig:realign-protocol}
\end{figure*}

Table~\ref{tab:center_shift_combined} uses a separate controlled
template-shift dataset from the H1 fixation data in
Fig.~\ref{fig:task1_fixation}; its 0-pixel values are ablation-specific baselines,
not the $2.83^\circ$ H1 mean. To evaluate alignment sensitivity, we shifted the
template center by 5, 10, 15, and 20 pixels before rightward and downward gaze
lookup. A 5-pixel shift causes modest degradation, with rightward shifts
preserving stronger trajectory correspondence than downward shifts, which
increase pitch error. At 10 pixels and beyond, AE generally increases and
\(r^2\) decreases sharply; negative values indicate performance below mean-target
prediction. Non-monotonic changes likely reflect sampling variability.

\subsection{Accuracy Recovery Across Disturbance Tasks}
\label{sec:h3-recovery}

Twenty participants completed the seven-step protocol for each of three
disturbance types (Fig.~\ref{fig:realign-protocol}a). A GazeField was generated
once per participant at the beginning of the H3 session using the spiral scan
(Fig.~\ref{fig:phone-scan-results}) and was retained across all three disturbance tasks without being rebuilt.
Each participant therefore used a single field through nine
disturbance--realignment cycles, including three removals and re-donnings of
the glasses.
Participants then completed three repetitions of the same disturbance, each
followed by head-motion realignment. Gaze accuracy was evaluated on a
$3\times3$ marker grid displayed at a viewing distance of 0.7\,m after every step. Angular error is defined in Appendix~\ref{app:h3-analyses}. The three disturbances represented
common ways in which the glasses may shift during use: adjusting the frame on the face
(Task~1), jumping five times followed by walking (Task~2), and removing and
re-donning the glasses (Task~3). 

Across all three tasks, disturbance increased mean AE relative to the
pre-disturbance baseline, while realignment reduced the error toward baseline
(Fig.~\ref{fig:realign-protocol}b--d). Averaged across the three disturbance
steps, mean AE increased by $0.78^\circ$ for frame adjustment,
$0.44^\circ$ for jumping and walking, and $0.58^\circ$ for removal and
re-donning. After realignment, the corresponding mean residuals relative to
baseline were $+0.13^\circ$, $+0.14^\circ$, and $+0.02^\circ$.

\begin{figure*}[t]
\centering
\includegraphics[width=\linewidth]{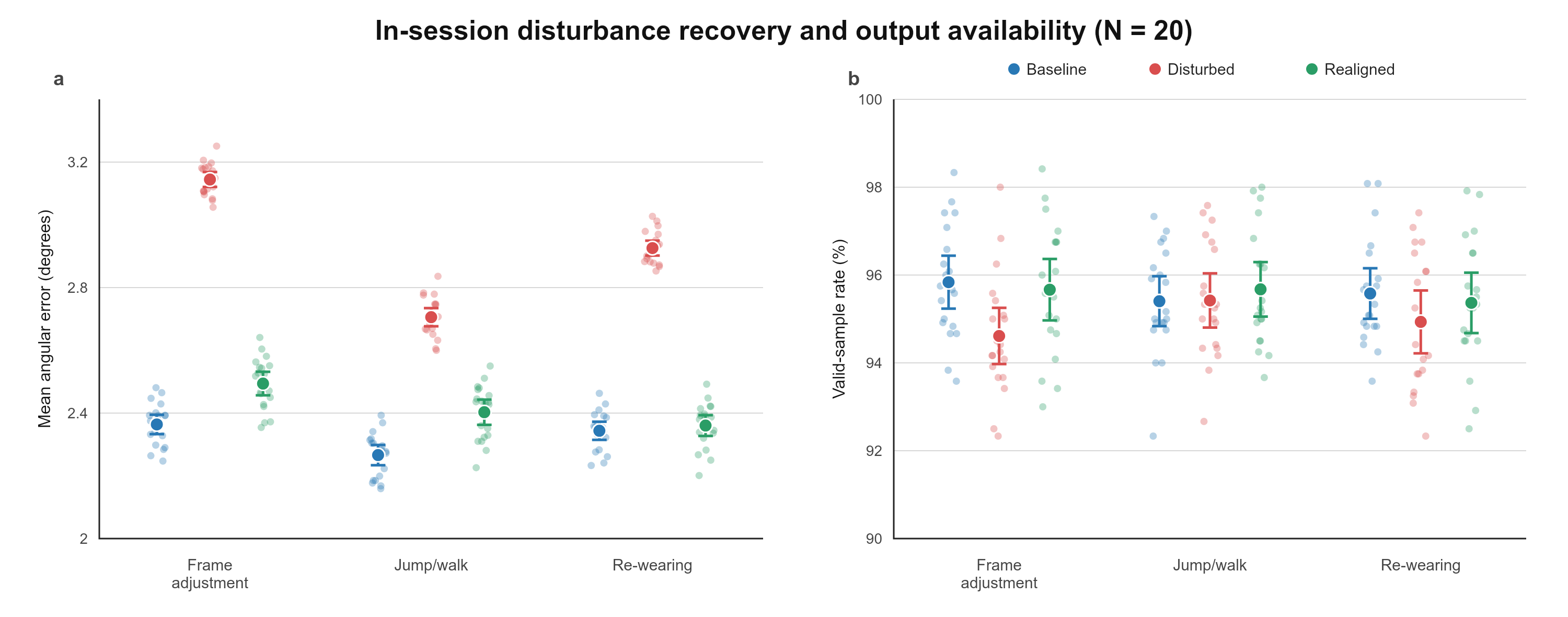}
\caption{\textbf{H3 disturbance recovery and valid-sample rate.}
\textbf{(a)} Participant-level mean angular error at baseline, after
disturbance, and after head-motion realignment for frame adjustment, jumping
and walking, and removal and re-donning. \textbf{(b)} Corresponding
valid-sample rates, defined as valid frames divided by eligible frames (eligible: all eye-camera frames recorded while a test target was shown; valid: GazeSAM detected a pupil center that lies inside the supported region of the GazeField). Small
points indicate participants; large points show group means with 95\%
confidence intervals ($N=20$). Realignment reduced error in all three tasks,
while mean valid-sample rates remained between 94.61\% and 95.84\%.}
\Description{Two panels for 20 participants and three disturbances: frame adjustment, jumping
and walking, and re-wearing. (a) Mean angular error at baseline, after
disturbance, and after realignment, with participant dots and group means with
95 percent confidence intervals. For frame adjustment, error rises from about
2.36 to 3.14 degrees and returns to 2.49; for jumping and walking, from 2.27 to
2.71 and back to 2.40; for re-wearing, from 2.34 to 2.93 and back to 2.36. (b)
Valid-sample rates for the same conditions, with group means between about 94.6
and 95.8 percent and no clear change after disturbance or realignment.}
\label{fig:h3-recovery-valid-rate}
\end{figure*}

Participant-level results confirm the recovery effect
(Fig.~\ref{fig:h3-recovery-valid-rate}a). Every participant showed
lower AE after realignment than after disturbance in all three tasks.
One-sided Wilcoxon signed-rank tests yielded a raw
$p$-value of $9.54 \times 10^{-7}$ for each task; after Holm correction
across the three recovery contrasts, each adjusted $p$-value was
$2.86 \times 10^{-6}$.

Eligible frames are all eye-camera frames recorded while a test target was shown; a frame is valid when GazeSAM detects a pupil center and that center lies inside the supported region of the GazeField. Frames with closed eyes, as in Fig.~\ref{fig:demo-frame-rejected}, are therefore eligible but not valid. Valid-sample rates remained stable across conditions
(Fig.~\ref{fig:h3-recovery-valid-rate}b), with means between
94.61\% and 95.84\% in every condition. These results support H3 by
showing that head-motion realignment consistently reduces error after
glasses-to-face displacement and returns performance close to the
pre-disturbance baseline.

\paragraph{One-point offset baseline.} A one-point offset correction,
computed offline from the same recordings at the centre target after each
disturbance, did not significantly reduce the error. Head-motion realignment
had lower error than this correction in all three tasks (Holm-adjusted $p<.001$;
Appendix~\ref{app:h3-analyses}, Table~\ref{tab:h3-onepoint}).

\subsection{What the Current Data Establish}
\label{sec:h3-translation}

The controlled template-shift study shows that GazeField is sensitive to
translation error: performance degrades substantially between the tested
5- and 10-pixel offsets. The glasses-shift study further shows that estimating
and correcting a single translation can recover most of the observed
within-session error across the three tested conditions. However, these results
do not establish that glasses movement is fully explained by translation.
Demonstrating that would require comparing translation and affine models on the
same recordings using held-out frames. 

\paragraph{Where realignment falls short.} Across the 180 individual
disturbance--realignment pairs, the remaining error after realignment exceeded
$0.5^\circ$ in 13 (maximum $1.0^\circ$), and realignment did not lower the error
in 19, 14 of them after jumping and walking, where the disturbance itself was
small (Appendix~\ref{app:h3-analyses}). Such residuals may reflect rotation or a
change in eye-to-camera distance, which a translation cannot capture
(\S\ref{sec:confirmatory}).

We therefore treat translation as a
lightweight approximation rather than a complete model of glasses movement.
The active head-motion realignment takes approximately $5$--$10$\,s at $20$\,Hz
(\S\ref{sec:realign}). 

\section{Discussion}
\label{sec:discussion}

\subsection{From Controlled Validity to Deployable Interaction}

The three hypotheses evaluate GazeField along a progression from controlled validation to practical
use. H1 shows that the dense personalized field supports accurate fixation and
continuous gaze tracking, with lower observed fixation error than polynomial
regression. H2 shows that the field can be generated through a phone-guided
interaction: the spiral protocol performed best among the tested head-motion
patterns, and paired equivalence testing showed that phone-generated GazeFields
matched laboratory-level accuracy on held-out targets within the
$\pm0.25^\circ$ margin. H3 further shows that a brief head-motion realignment
reduces gaze error after the glasses shift relative to the face. Together, these
results support a workflow in which a personalized GazeField is generated once
and then maintained through lightweight in-session realignment. The chin
rest was confined to the controlled laboratory GazeField acquisition and H1
fixation task; no chin rest was used in the H1 smooth-pursuit task or any H2 or
H3 condition. Consequently,
absolute performance across hypotheses should not be read as a
head-stabilization-controlled comparison of calibration protocols.

\subsection{Personalization, Head Motion, and Realignment}
\label{sec:disc-cost}

A central design principle of GazeField is to separate initial personalization
from later realignment. The phone-guided scan constructs the personalized
pupil-to-gaze mapping, while subsequent glasses shifts are handled by estimating
a small alignment offset rather than rebuilding the field. In H3, a single
GazeField per participant was reused without rebuilding through nine
disturbance--realignment cycles, including three removals and re-donnings of the
glasses. Each re-donning begins a new wearing of the glasses, so the field was
reused across repeated wearings rather than within one uninterrupted wearing.
All of these wearings took place on the same day; reuse across days, where pupil
size, lighting, and headset fit may change further, was not tested and is key
future work.

Head--eye coordination provides the calibration signal underlying both stages.
While the user fixates on a stationary phone target, head movement induces
compensatory eye-in-head motion, producing dense pupil-to-gaze correspondences.
The H2 results show that the motion pattern matters: the spiral produced the
most accurate GazeField, consistent with its more even yaw--pitch sampling,
whereas the 8-spoke trajectory repeatedly crosses the neutral center and
oversamples the central region. 

\subsection{Phone AR and Coverage-Guided Interaction}
\label{sec:phone-ar-interaction}
Single-target, head-moving
calibration has been explored before~\cite{santini2017calibme}, and head--eye
coupling through the vestibulo-ocular reflex (VOR) has been used for gaze-depth
estimation and as a gaze input signal~\cite{mardanbegi2019monocular,
mardanbegi2019resolving, mardanbegi2012eyebased}. GazeField differs in its label
source: it uses the phone's AR-based face tracking to turn head movement into
calibration input, without a scene camera. The phone continuously
estimates head pose and face-to-phone distance while the user maintains fixation
on a single stationary target \cite{apple_arkit_face_tracking}. The resulting
interaction resembles a familiar Face ID-style enrollment scan, replacing the
more rigid procedure of sequentially fixating on predefined screen targets with
a guided head-motion interaction.

How users experience this interaction
compared with fixed-target calibration is not evaluated in this paper and is
left to a dedicated interaction study (\S\ref{sec:future-interaction}).

The GazeField support map closes the interaction loop by indicating which
yaw--pitch regions have been sufficiently sampled. The interface guides the user
toward undersampled regions until the required coverage is reached. Thus, head
pose determines where new calibration samples are collected, while field support
determines where the user should move next. The same support information can
also serve as a confidence signal for downstream gaze-based interactions.

In GazeField, frame validity is a prerequisite for constructing a
pupil-to-gaze correspondence, not a post hoc mechanism for selecting lower-error
predictions. Frames failing the tracking, motion, geometry, or support
requirements do not provide a usable observation from which the field can be
constructed and are therefore rejected online before gaze error is computed.
Specifically, a phone-scan frame populates the support map only if it provides a
reliable synchronized pupil--head-pose observation. Head speed at or above
($120^\circ/\mathrm{s}$), or failure of the face-tracking, phone-stability,
displacement, or distance checks, causes the frame to be rejected online;
collection continues until the required coverage is reached. Thus, moving too
quickly yields no usable observation rather than a low-quality sample that is
later removed to reduce error. This acquisition-quality gate is distinct from
H1's ``valid outputs'': H1 used head-stabilized recordings, where validity means
that a pupil was detected and the query lay within the supported GazeField
region. H1 is a proof-of-concept, output-conditional mapping evaluation rather
than a commercial availability claim.

\subsection{Alignment Tolerance as a Design Parameter}

The controlled template-shift analysis
(Table~\ref{tab:center_shift_combined}) quantifies how alignment quality affects
gaze estimation. Small pupil-coordinate offsets cause limited degradation,
whereas larger offsets substantially increase angular error and weaken
trajectory correspondence. This provides a practical tolerance for deciding
whether the current alignment is sufficient or whether the user should repeat
the brief realignment action. 

\subsection[Independence from Corneal Reflections]{\texorpdfstring{Independence from Corneal Reflections}{Independence from Corneal Reflections}}

GazeField
takes only the pupil center of each eye, obtained by direct pupil segmentation,
as input and is supervised by head-pose geometry. Unlike glint-based
(pupil-center--corneal-reflection) eye trackers, it neither detects nor models
corneal reflections, so it does not depend on the number or placement of
illuminators that such methods require. The eye images in this study were
nevertheless recorded with the Aria Gen~1 eye cameras under their built-in
infrared illumination, and the pupil segmenter was trained and tested only on
such images. Whether GazeField works with passive eye imaging, such as
visible-light cameras without active illumination, has not been tested.

\section{Limitations and Future Work}
\label{sec:limitations}
Each GazeField was reused across
repeated wearings of the glasses on the same day (three removals and re-donnings
in H3), but not across days; multi-day GazeField retention, including recovery
after brief realignment, was not tested and remains key future work. All participant-level experiments were conducted with Meta
Aria Gen~1 glasses, so cross-device and cross-generation generalization remain
open questions. The present study evaluates only a translation-based
realignment model and does not compare it with similarity, affine, or nonlinear
alternatives. In
practice, glasses-to-face displacement may introduce nonlinear changes;
modeling them remains future work.

Whether corrective lenses affect GazeField was not tested: the three lens wearers removed their lenses in all sessions, and three participants are too few for such a comparison. For H2, the
paired equivalence analysis directly supports agreement between the phone-generated GazeField and the laboratory reference (MPS personalized gaze) on matched held-out targets, while the individual
contributions of parallax and vergence correction have not yet been isolated
experimentally. The phone--screen synchronization and geometry checks were
engineering validations rather than participant-level experiments.

\subsection{Future Validation and Extensions}
\label{sec:confirmatory}

Future work can extend the current evaluation in three directions. First,
H1 can jointly characterize accuracy and output availability by retaining
eligible and valid frames for every participant and method. This would enable
common-frame comparisons and accuracy--availability curves in addition to the
angular-error results reported here.

Second, the H2 phone workflow can be further analyzed by comparing naive,
parallax-corrected, and per-eye vergence-corrected gaze labels, and by measuring
phone--eyewear synchronization with a shared observable event. 

Third, H3 deserves particular attention: the 90\,s spiral setup
(\S\ref{sec:ux-feedback}) is a one-time step, whereas the 5--10\,s head-motion
realignment (\S\ref{sec:realign}) is repeated whenever the glasses shift, and
future studies should time both with the same end-to-end boundaries. H3 can be extended with a counterbalanced comparison of no realignment,
head-motion realignment, screen-reference realignment, and full GazeField
reacquisition on matched glasses shifts and held-out targets. Such a study would
also allow translation, similarity, and affine realignment models to be compared
directly. An equivalence or non-inferiority analysis could then test
how closely realigned performance returns to the pre-shift baseline.

GazeSAM can similarly be evaluated on a participant- and session-disjoint test
set, together with end-to-end stereo latency, power, and memory measurements on
the intended wearable compute platform. Replication on newer AI glasses
hardware, including Meta Aria Gen~2, would further test how well the approach
transfers across camera geometry and device generations.

\subsection{Extending the Interaction Evaluation}
\label{sec:future-interaction}

This
paper does not report participant ratings or preferences for the interaction. A
dedicated interaction study with a larger sample, standardized instruments such
as NASA-TLX~\cite{hart1988nasatlx} and a standardized usability scale, and
procedures that limit demand characteristics, together with a qualitative
study such as semi-structured interviews, should evaluate how users
experience the phone-guided scan and the realignment motion, including over
repeated use across days. A
counterbalanced study could compare the two methods while participants are
seated, standing, and performing short everyday glasses-based tasks. Measures
could include completion time, retries, field coverage, valid-output rate,
task performance, workload, discomfort, usability, social acceptability, and
willingness to perform the interaction in public.

Such an evaluation would also help refine the Face ID-like head-motion
interaction itself, including the amount of movement required, the effectiveness
of visual and voice guidance, and appropriate fallbacks when users cannot
comfortably reach the desired coverage. The same study should also cover the realignment
interaction tested in H3: how often users realign in everyday wear and whether
the nod-and-shake motion is acceptable in public. 

\subsection{Ethical Considerations and Accessibility}
\label{sec:ethics}

\paragraph{Ethics.}
The Institutional Review Board of the University of California San Diego approved the study. Participants provided
written consent covering identifiable eye imagery and were compensated in
accordance with local requirements. Invalid frames were handled according to
the validity criteria described in \S\ref{sec:measures}.

\paragraph{Privacy.}
Raw eye imagery and personalized GazeFields contain sensitive biometric
information. Imagery and templates are therefore stored on access-controlled
infrastructure, are not shared outside the research team, and are deleted
according to the approved retention schedule. Participants may withdraw and
request deletion during that period. Future deployment should favor local
processing and data minimization, together with encrypted and revocable
personalized templates.

\paragraph{Accessibility.}
The current head-motion interaction assumes that a user can voluntarily turn
and tilt the head through a moderate range while maintaining fixation. Future
versions should provide alternatives for users with limited head mobility or
difficulty sustaining fixation, such as reduced-motion trajectories, manual
confirmation, or a one-time screen-reference calibration. 

\section{Conclusion}
\label{sec:conclusion}

GazeField combines three elements for wearable eye tracking: a dense personalized pupil-to-gaze representation, phone-guided
Face ID-like acquisition through head motion, and lightweight in-session
realignment following glasses-to-face displacement. In H1, GazeField achieved a mean AE of
$2.83^\circ\pm0.42^\circ$ under controlled fixation, compared with
$3.86^\circ\pm0.80^\circ$ for polynomial regression, while also supporting
continuous smooth-pursuit tracking. In H2, the phone-based spiral protocol achieved
$2.26^\circ\pm0.42^\circ$ mean AE, and a paired evaluation showed equivalence
with the laboratory reference (MPS personalized gaze) within a $\pm0.25^\circ$ margin
(TOST $p<.001$). In H3, a brief head-motion realignment consistently reduced
gaze error after three glasses-shift conditions while maintaining approximately
95\% valid-sample rates.

Beyond accuracy, GazeField contributes a phone AR-based calibration interaction
that uses head pose, coverage feedback, and a single fixation target to replace
rigid multi-point calibration, together with GazeSAM, a SAM-based learned pupil segmenter, for real-time pupil
localization. The results show that personalized gaze tracking can be generated
through an accessible phone interaction and maintained through lightweight
realignment rather than repeated full calibration. Together, these findings
provide a practical foundation for personalized eye tracking on future AI glasses that can be
maintained within a session.

\begin{acks}
We thank all participants of our studies, and Meta Reality Labs for providing the Project Aria Gen~1 and
Gen~2 glasses used in this work. Generative AI tools (Claude) were used to assist with
editing and restructuring the text of this paper; the study design, data collection, analyses and
claims are the authors' own.
\end{acks}

\bibliographystyle{ACM-Reference-Format}
\bibliography{refs}


\begin{thebibliography}{62}


\ifx \showCODEN    \undefined \def \showCODEN     #1{\unskip}     \fi
\ifx \showISBNx    \undefined \def \showISBNx     #1{\unskip}     \fi
\ifx \showISBNxiii \undefined \def \showISBNxiii  #1{\unskip}     \fi
\ifx \showISSN     \undefined \def \showISSN      #1{\unskip}     \fi
\ifx \showLCCN     \undefined \def \showLCCN      #1{\unskip}     \fi
\ifx \shownote     \undefined \def \shownote      #1{#1}          \fi
\ifx \showarticletitle \undefined \def \showarticletitle #1{#1}   \fi
\ifx \showURL      \undefined \def \showURL       {\relax}        \fi
\providecommand\bibfield[2]{#2}
\providecommand\bibinfo[2]{#2}
\providecommand\natexlab[1]{#1}
\providecommand\showeprint[2][]{arXiv:#2}

\bibitem[{Apple Inc.}({[n.\,d.]})]%
        {apple_arkit_face_tracking}
\bibfield{author}{\bibinfo{person}{{Apple Inc.}}}
  \bibinfo{year}{[n.\,d.]}\natexlab{}.
\newblock \bibinfo{title}{Tracking and Visualizing Faces with ARKit}.
\newblock
  \bibinfo{howpublished}{\url{https://developer.apple.com/documentation/arkit/tracking-and-visualizing-faces}}.
\newblock
\shownote{Apple Developer Documentation, accessed 2026}.
\newblock


\bibitem[Baumann and Dierkes(2026)]%
        {baumann2026neon}
\bibfield{author}{\bibinfo{person}{C. Baumann} {and} \bibinfo{person}{K.
  Dierkes}.} \bibinfo{year}{2026}\natexlab{}.
\newblock \bibinfo{title}{Neon Accuracy Test Report}.
\newblock
\href{https://doi.org/10.5281/zenodo.18504792}{doi:\nolinkurl{10.5281/zenodo.18504792}}


\bibitem[Beckmann et~al\mbox{.}(2023)]%
        {beckmann2023sam}
\bibfield{author}{\bibinfo{person}{Daniel Beckmann},
  \bibinfo{person}{Jacqueline Kockwelp}, \bibinfo{person}{Joerg Gromoll},
  \bibinfo{person}{Friedemann Kiefer}, {and} \bibinfo{person}{Benjamin Risse}.}
  \bibinfo{year}{2023}\natexlab{}.
\newblock \showarticletitle{Sam meets gaze: Passive eye tracking for
  prompt-based instance segmentation}. In \bibinfo{booktitle}{\emph{NeuRIPS
  2023 Workshop on Gaze Meets ML}}.
\newblock


\bibitem[Bernet et~al\mbox{.}(2013)]%
        {bernet2013autocalibration}
\bibfield{author}{\bibinfo{person}{Sacha Bernet}, \bibinfo{person}{Christophe
  Cudel}, \bibinfo{person}{Damien Lefloch}, {and} \bibinfo{person}{Michel
  Basset}.} \bibinfo{year}{2013}\natexlab{}.
\newblock \showarticletitle{Autocalibration-based partioning relationship and
  parallax relation for head-mounted eye trackers}.
\newblock \bibinfo{journal}{\emph{Machine vision and applications}}
  \bibinfo{volume}{24}, \bibinfo{number}{2} (\bibinfo{year}{2013}),
  \bibinfo{pages}{393--406}.
\newblock


\bibitem[Chang et~al\mbox{.}(2020)]%
        {8768041}
\bibfield{author}{\bibinfo{person}{Chi-Yuan Chang},
  \bibinfo{person}{Sheng-Hsiou Hsu}, \bibinfo{person}{Luca Pion-Tonachini},
  {and} \bibinfo{person}{Tzyy-Ping Jung}.} \bibinfo{year}{2020}\natexlab{}.
\newblock \showarticletitle{Evaluation of Artifact Subspace Reconstruction for
  Automatic Artifact Components Removal in Multi-Channel EEG Recordings}.
\newblock \bibinfo{journal}{\emph{IEEE Transactions on Biomedical Engineering}}
  \bibinfo{volume}{67}, \bibinfo{number}{4} (\bibinfo{year}{2020}),
  \bibinfo{pages}{1114--1121}.
\newblock
\href{https://doi.org/10.1109/TBME.2019.2930186}{doi:\nolinkurl{10.1109/TBME.2019.2930186}}


\bibitem[Chaudhary et~al\mbox{.}(2019)]%
        {chaudhary2019ritnet}
\bibfield{author}{\bibinfo{person}{Aayush~K Chaudhary},
  \bibinfo{person}{Rakshit Kothari}, \bibinfo{person}{Manoj Acharya},
  \bibinfo{person}{Shusil Dangi}, \bibinfo{person}{Nitinraj Nair},
  \bibinfo{person}{Reynold Bailey}, \bibinfo{person}{Christopher Kanan},
  \bibinfo{person}{Gabriel Diaz}, {and} \bibinfo{person}{Jeff~B Pelz}.}
  \bibinfo{year}{2019}\natexlab{}.
\newblock \showarticletitle{Ritnet: Real-time semantic segmentation of the eye
  for gaze tracking}. In \bibinfo{booktitle}{\emph{2019 IEEE/CVF International
  Conference on Computer Vision Workshop (ICCVW)}}. IEEE,
  \bibinfo{pages}{3698--3702}.
\newblock


\bibitem[Cheng et~al\mbox{.}(2024)]%
        {cheng2024appearance}
\bibfield{author}{\bibinfo{person}{Yihua Cheng}, \bibinfo{person}{Haofei Wang},
  \bibinfo{person}{Yiwei Bao}, {and} \bibinfo{person}{Feng Lu}.}
  \bibinfo{year}{2024}\natexlab{}.
\newblock \showarticletitle{Appearance-based gaze estimation with deep
  learning: A review and benchmark}.
\newblock \bibinfo{journal}{\emph{IEEE Transactions on Pattern Analysis and
  Machine Intelligence}} \bibinfo{volume}{46}, \bibinfo{number}{12}
  (\bibinfo{year}{2024}), \bibinfo{pages}{7509--7528}.
\newblock


\bibitem[Cherif et~al\mbox{.}(2002)]%
        {cherif2002adaptive}
\bibfield{author}{\bibinfo{person}{Z~Ramdane Cherif}, \bibinfo{person}{A
  Nait-Ali}, \bibinfo{person}{JF Motsch}, {and} \bibinfo{person}{MO Krebs}.}
  \bibinfo{year}{2002}\natexlab{}.
\newblock \showarticletitle{An adaptive calibration of an infrared light device
  used for gaze tracking}. In \bibinfo{booktitle}{\emph{IMTC/2002. Proceedings
  of the 19th IEEE instrumentation and measurement technology conference (IEEE
  Cat. No. 00CH37276)}}, Vol.~\bibinfo{volume}{2}. IEEE,
  \bibinfo{pages}{1029--1033}.
\newblock
\href{https://doi.org/10.1109/IMTC.2002.1007096}{doi:\nolinkurl{10.1109/IMTC.2002.1007096}}


\bibitem[Dierkes et~al\mbox{.}(2018)]%
        {dierkes2018novel}
\bibfield{author}{\bibinfo{person}{Kai Dierkes}, \bibinfo{person}{Moritz
  Kassner}, {and} \bibinfo{person}{Andreas Bulling}.}
  \bibinfo{year}{2018}\natexlab{}.
\newblock \showarticletitle{A novel approach to single camera, glint-free 3D
  eye model fitting including corneal refraction}. In
  \bibinfo{booktitle}{\emph{Proceedings of the 2018 acm symposium on eye
  tracking research \& applications}}. \bibinfo{pages}{1--9}.
\newblock


\bibitem[et~al.(2023)]%
        {engel2023project}
\bibfield{author}{\bibinfo{person}{Jakob~Engel et al.}}
  \bibinfo{year}{2023}\natexlab{}.
\newblock \bibinfo{title}{Project Aria: A New Tool for Egocentric Multi-Modal
  AI Research}.
\newblock
\showeprint[arxiv]{2308.13561}~[cs.HC]


\bibitem[Farronato et~al\mbox{.}(2025)]%
        {farronato2025qsam2accuratequantizationsegment}
\bibfield{author}{\bibinfo{person}{Nicola Farronato}, \bibinfo{person}{Florian
  Scheidegger}, \bibinfo{person}{Mattia Rigotti}, \bibinfo{person}{Cristiano
  Malossi}, \bibinfo{person}{Michele Magno}, {and} \bibinfo{person}{Haotong
  Qin}.} \bibinfo{year}{2025}\natexlab{}.
\newblock \bibinfo{title}{Q-SAM2: Accurate Quantization for Segment Anything
  Model 2}.
\newblock
\showeprint[arxiv]{2506.09782}~[cs.CV]
\urldef\tempurl%
\url{https://arxiv.org/abs/2506.09782}
\showURL{%
\tempurl}


\bibitem[Fu et~al\mbox{.}(2024)]%
        {fu2024implementing}
\bibfield{author}{\bibinfo{person}{Xiaoxue Fu}, \bibinfo{person}{John~M
  Franchak}, \bibinfo{person}{Leigha~A MacNeill}, \bibinfo{person}{Kelley~E
  Gunther}, \bibinfo{person}{Jeremy~I Borjon}, \bibinfo{person}{Julia
  Yurkovic-Harding}, \bibinfo{person}{Samuel Harding}, \bibinfo{person}{Jessica
  Bradshaw}, {and} \bibinfo{person}{Koraly~E P{\'e}rez-Edgar}.}
  \bibinfo{year}{2024}\natexlab{}.
\newblock \showarticletitle{Implementing mobile eye tracking in psychological
  research: A practical guide}.
\newblock \bibinfo{journal}{\emph{Behavior Research Methods}}
  \bibinfo{volume}{56}, \bibinfo{number}{8} (\bibinfo{year}{2024}),
  \bibinfo{pages}{8269--8288}.
\newblock


\bibitem[Fuhl et~al\mbox{.}(2015)]%
        {fuhl2015excuse}
\bibfield{author}{\bibinfo{person}{Wolfgang Fuhl}, \bibinfo{person}{Thomas
  K{\"u}bler}, \bibinfo{person}{Katrin Sippel}, \bibinfo{person}{Wolfgang
  Rosenstiel}, {and} \bibinfo{person}{Enkelejda Kasneci}.}
  \bibinfo{year}{2015}\natexlab{}.
\newblock \showarticletitle{Excuse: Robust pupil detection in real-world
  scenarios}. In \bibinfo{booktitle}{\emph{International conference on computer
  analysis of images and patterns}}. Springer, \bibinfo{pages}{39--51}.
\newblock


\bibitem[Fuhl et~al\mbox{.}(2016)]%
        {fuhl2016else}
\bibfield{author}{\bibinfo{person}{Wolfgang Fuhl}, \bibinfo{person}{Thiago~C
  Santini}, \bibinfo{person}{Thomas K{\"u}bler}, {and}
  \bibinfo{person}{Enkelejda Kasneci}.} \bibinfo{year}{2016}\natexlab{}.
\newblock \showarticletitle{Else: Ellipse selection for robust pupil detection
  in real-world environments}. In \bibinfo{booktitle}{\emph{Proceedings of the
  ninth biennial ACM symposium on eye tracking research \& applications}}.
  \bibinfo{pages}{123--130}.
\newblock


\bibitem[Gidl{\"o}f et~al\mbox{.}(2017)]%
        {gidlof2017looking}
\bibfield{author}{\bibinfo{person}{Kerstin Gidl{\"o}f}, \bibinfo{person}{Andrey
  Anikin}, \bibinfo{person}{Martin Lingonblad}, {and} \bibinfo{person}{Annika
  Wallin}.} \bibinfo{year}{2017}\natexlab{}.
\newblock \showarticletitle{Looking is buying. How visual attention and choice
  are affected by consumer preferences and properties of the supermarket
  shelf}.
\newblock \bibinfo{journal}{\emph{Appetite}}  \bibinfo{volume}{116}
  (\bibinfo{year}{2017}), \bibinfo{pages}{29--38}.
\newblock


\bibitem[Guestrin and Eizenman(2006)]%
        {guestrin2006general}
\bibfield{author}{\bibinfo{person}{Elias~Daniel Guestrin} {and}
  \bibinfo{person}{Moshe Eizenman}.} \bibinfo{year}{2006}\natexlab{}.
\newblock \showarticletitle{General theory of remote gaze estimation using the
  pupil center and corneal reflections}.
\newblock \bibinfo{journal}{\emph{IEEE Transactions on biomedical engineering}}
  \bibinfo{volume}{53}, \bibinfo{number}{6} (\bibinfo{year}{2006}),
  \bibinfo{pages}{1124--1133}.
\newblock


\bibitem[Han et~al\mbox{.}(2026)]%
        {han2026ambienteye}
\bibfield{author}{\bibinfo{person}{Mingyu Han}, \bibinfo{person}{Hyunyoung
  Han}, \bibinfo{person}{Nitheekulawatn Thommakoon}, \bibinfo{person}{Gangtae
  Park}, \bibinfo{person}{Jieun Han}, \bibinfo{person}{Xucong Zhang}, {and}
  \bibinfo{person}{Ian Oakley}.} \bibinfo{year}{2026}\natexlab{}.
\newblock \showarticletitle{{AmbientEye}: A Dataset for Pupil Segmentation
  under Natural Ambient Infrared Illumination}.
\newblock \bibinfo{journal}{\emph{arXiv preprint arXiv:2606.03774}}
  (\bibinfo{year}{2026}).
\newblock
\href{https://doi.org/10.48550/arXiv.2606.03774}{doi:\nolinkurl{10.48550/arXiv.2606.03774}}


\bibitem[Hansen and Ji(2009)]%
        {hansen2009eye}
\bibfield{author}{\bibinfo{person}{Dan~Witzner Hansen} {and}
  \bibinfo{person}{Qiang Ji}.} \bibinfo{year}{2009}\natexlab{}.
\newblock \showarticletitle{In the eye of the beholder: A survey of models for
  eyes and gaze}.
\newblock \bibinfo{journal}{\emph{IEEE transactions on pattern analysis and
  machine intelligence}} \bibinfo{volume}{32}, \bibinfo{number}{3}
  (\bibinfo{year}{2009}), \bibinfo{pages}{478--500}.
\newblock


\bibitem[Hart and Staveland(1988)]%
        {hart1988nasatlx}
\bibfield{author}{\bibinfo{person}{Sandra~G. Hart} {and}
  \bibinfo{person}{Lowell~E. Staveland}.} \bibinfo{year}{1988}\natexlab{}.
\newblock \showarticletitle{Development of {NASA-TLX} (Task Load Index):
  Results of Empirical and Theoretical Research}.
\newblock In \bibinfo{booktitle}{\emph{Human Mental Workload}},
  \bibfield{editor}{\bibinfo{person}{Peter~A. Hancock} {and}
  \bibinfo{person}{Najmedin Meshkati}} (Eds.). \bibinfo{series}{Advances in
  Psychology}, Vol.~\bibinfo{volume}{52}. \bibinfo{publisher}{North-Holland},
  \bibinfo{pages}{139--183}.
\newblock
\href{https://doi.org/10.1016/S0166-4115(08)62386-9}{doi:\nolinkurl{10.1016/S0166-4115(08)62386-9}}


\bibitem[Hou et~al\mbox{.}(2025)]%
        {online_eye_2025}
\bibfield{author}{\bibinfo{person}{Baosheng~James Hou}, \bibinfo{person}{Lucy
  Abramyan}, \bibinfo{person}{Prasanthi Gurumurthy}, \bibinfo{person}{Haley
  Adams}, \bibinfo{person}{Ivana Tosic~Rodgers}, \bibinfo{person}{Eric~J.
  Gonzalez}, \bibinfo{person}{Khushman Patel}, \bibinfo{person}{Andrea
  Cola{\c{c}}o}, \bibinfo{person}{Ken Pfeuffer}, \bibinfo{person}{Hans
  Gellersen}, \bibinfo{person}{Karan Ahuja}, {and} \bibinfo{person}{Mar
  Gonzalez-Franco}.} \bibinfo{year}{2025}\natexlab{}.
\newblock \showarticletitle{Online-EYE: Multimodal Implicit Eye Tracking
  Calibration for XR}. In \bibinfo{booktitle}{\emph{Proceedings of the 2025 CHI
  Conference on Human Factors in Computing Systems}}.
\newblock
\href{https://doi.org/10.1145/3706598.3713461}{doi:\nolinkurl{10.1145/3706598.3713461}}


\bibitem[{HTC VIVE}(2026)]%
        {vive_pro_eye_specs}
\bibfield{author}{\bibinfo{person}{{HTC VIVE}}.}
  \bibinfo{year}{2026}\natexlab{}.
\newblock \bibinfo{title}{VIVE Pro Eye Specs and User Guide - Developer
  Resources}.
\newblock
\shownote{Accessed: 2026-04-09. Includes eye tracking specs such as 120 Hz
  binocular output, 0.5--1.1 degrees accuracy, and 5-point calibration.}.
\newblock
\urldef\tempurl%
\url{https://developer.vive.com/resources/hardware-guides/vive-pro-eye-specs-user-guide/}
\showURL{%
\tempurl}


\bibitem[Huang et~al\mbox{.}(2016)]%
        {huang2016building}
\bibfield{author}{\bibinfo{person}{Michael~Xuelin Huang},
  \bibinfo{person}{Tiffany~CK Kwok}, \bibinfo{person}{Grace Ngai},
  \bibinfo{person}{Stephen~CF Chan}, {and} \bibinfo{person}{Hong~Va Leong}.}
  \bibinfo{year}{2016}\natexlab{}.
\newblock \showarticletitle{Building a personalized, auto-calibrating eye
  tracker from user interactions}. In \bibinfo{booktitle}{\emph{Proceedings of
  the 2016 CHI conference on human factors in computing systems}}.
  \bibinfo{pages}{5169--5179}.
\newblock


\bibitem[Javadi et~al\mbox{.}(2015)]%
        {javadi2015set}
\bibfield{author}{\bibinfo{person}{Amir-Homayoun Javadi},
  \bibinfo{person}{Zahra Hakimi}, \bibinfo{person}{Morteza Barati},
  \bibinfo{person}{Vincent Walsh}, {and} \bibinfo{person}{Lili Tcheang}.}
  \bibinfo{year}{2015}\natexlab{}.
\newblock \showarticletitle{SET: a pupil detection method using sinusoidal
  approximation}.
\newblock \bibinfo{journal}{\emph{Frontiers in neuroengineering}}
  \bibinfo{volume}{8} (\bibinfo{year}{2015}), \bibinfo{pages}{4}.
\newblock


\bibitem[Jongerius et~al\mbox{.}(2021)]%
        {jongerius2021eye}
\bibfield{author}{\bibinfo{person}{Chiara Jongerius}, \bibinfo{person}{Timothy
  Callemein}, \bibinfo{person}{Toon Goedem{\'e}}, \bibinfo{person}{Kristof
  Van~Beeck}, \bibinfo{person}{Johannes~A Romijn}, \bibinfo{person}{EMA Smets},
  {and} \bibinfo{person}{MA Hillen}.} \bibinfo{year}{2021}\natexlab{}.
\newblock \showarticletitle{Eye-tracking glasses in face-to-face interactions:
  Manual versus automated assessment of areas-of-interest}.
\newblock \bibinfo{journal}{\emph{Behavior Research Methods}}
  \bibinfo{volume}{53}, \bibinfo{number}{5} (\bibinfo{year}{2021}),
  \bibinfo{pages}{2037--2048}.
\newblock


\bibitem[Kassner et~al\mbox{.}(2014)]%
        {kassner2014pupil}
\bibfield{author}{\bibinfo{person}{Moritz Kassner}, \bibinfo{person}{William
  Patera}, {and} \bibinfo{person}{Andreas Bulling}.}
  \bibinfo{year}{2014}\natexlab{}.
\newblock \showarticletitle{Pupil: an open source platform for pervasive eye
  tracking and mobile gaze-based interaction}. In
  \bibinfo{booktitle}{\emph{Proceedings of the 2014 ACM international joint
  conference on pervasive and ubiquitous computing: Adjunct publication}}.
  \bibinfo{pages}{1151--1160}.
\newblock


\bibitem[Keil(2010)]%
        {keil2010real}
\bibfield{author}{\bibinfo{person}{Andrea Keil}.}
  \bibinfo{year}{2010}\natexlab{}.
\newblock \showarticletitle{Real-time gaze tracking with a consumer-grade video
  camera}.
\newblock  (\bibinfo{year}{2010}).
\newblock


\bibitem[Kirillov et~al\mbox{.}(2023)]%
        {kirillov2023segment}
\bibfield{author}{\bibinfo{person}{Alexander Kirillov}, \bibinfo{person}{Eric
  Mintun}, \bibinfo{person}{Nikhila Ravi}, \bibinfo{person}{Hanzi Mao},
  \bibinfo{person}{Chloe Rolland}, \bibinfo{person}{Laura Gustafson},
  \bibinfo{person}{Tete Xiao}, \bibinfo{person}{Spencer Whitehead},
  \bibinfo{person}{Alexander~C. Berg}, \bibinfo{person}{Wan-Yen Lo},
  \bibinfo{person}{Piotr Dollár}, {and} \bibinfo{person}{Ross Girshick}.}
  \bibinfo{year}{2023}\natexlab{}.
\newblock \bibinfo{title}{Segment Anything}.
\newblock
\showeprint[arxiv]{2304.02643}~[cs.CV]
\urldef\tempurl%
\url{https://arxiv.org/abs/2304.02643}
\showURL{%
\tempurl}


\bibitem[Kothari et~al\mbox{.}(2021)]%
        {kothari2021ellseg}
\bibfield{author}{\bibinfo{person}{Rakshit~S. Kothari},
  \bibinfo{person}{Aayush~K. Chaudhary}, \bibinfo{person}{Reynold~J. Bailey},
  \bibinfo{person}{Jeff~B. Pelz}, {and} \bibinfo{person}{Gabriel~J. Diaz}.}
  \bibinfo{year}{2021}\natexlab{}.
\newblock \showarticletitle{{EllSeg}: An Ellipse Segmentation Framework for
  Robust Gaze Tracking}.
\newblock \bibinfo{journal}{\emph{IEEE Transactions on Visualization and
  Computer Graphics}} \bibinfo{volume}{27}, \bibinfo{number}{5}
  (\bibinfo{year}{2021}), \bibinfo{pages}{2757--2767}.
\newblock
\href{https://doi.org/10.1109/TVCG.2021.3067765}{doi:\nolinkurl{10.1109/TVCG.2021.3067765}}


\bibitem[Kredel et~al\mbox{.}(2023)]%
        {kredel2023eye}
\bibfield{author}{\bibinfo{person}{Ralf Kredel}, \bibinfo{person}{Julia
  Hernandez}, \bibinfo{person}{Ernst-Joachim Hossner}, {and}
  \bibinfo{person}{Stephan Zahno}.} \bibinfo{year}{2023}\natexlab{}.
\newblock \showarticletitle{Eye-tracking technology and the dynamics of natural
  gaze behavior in sports: an update 2016--2022}.
\newblock \bibinfo{journal}{\emph{Frontiers in Psychology}}
  \bibinfo{volume}{14} (\bibinfo{year}{2023}), \bibinfo{pages}{1130051}.
\newblock


\bibitem[Kumar et~al\mbox{.}(2009)]%
        {kumar2009novel}
\bibfield{author}{\bibinfo{person}{Nishant Kumar}, \bibinfo{person}{Stefan
  Kohlbecher}, {and} \bibinfo{person}{Erich Schneider}.}
  \bibinfo{year}{2009}\natexlab{}.
\newblock \showarticletitle{A novel approach to video-based pupil tracking}. In
  \bibinfo{booktitle}{\emph{2009 IEEE International Conference on Systems, Man
  and Cybernetics}}. IEEE, \bibinfo{pages}{1255--1262}.
\newblock


\bibitem[Lei(2021)]%
        {lei2021mobilecalibration}
\bibfield{author}{\bibinfo{person}{Yaxiong Lei}.}
  \bibinfo{year}{2021}\natexlab{}.
\newblock \showarticletitle{Eye Tracking Calibration on Mobile Devices}. In
  \bibinfo{booktitle}{\emph{2021 Symposium on Eye Tracking Research and
  Applications}} \emph{(\bibinfo{series}{ETRA '21 Adjunct})}.
  \bibinfo{publisher}{Association for Computing Machinery},
  \bibinfo{pages}{1--4}.
\newblock
\href{https://doi.org/10.1145/3450341.3457989}{doi:\nolinkurl{10.1145/3450341.3457989}}


\bibitem[Leigh and Zee(2015)]%
        {leigh2015neurology}
\bibfield{author}{\bibinfo{person}{R.~John Leigh} {and}
  \bibinfo{person}{David~S. Zee}.} \bibinfo{year}{2015}\natexlab{}.
\newblock \bibinfo{booktitle}{\emph{The Neurology of Eye Movements}
  (\bibinfo{edition}{5} ed.)}.
\newblock \bibinfo{publisher}{Oxford University Press}, \bibinfo{address}{New
  York}.
\newblock


\bibitem[Li et~al\mbox{.}(2005)]%
        {li2005starburst}
\bibfield{author}{\bibinfo{person}{Dongheng Li}, \bibinfo{person}{David
  Winfield}, {and} \bibinfo{person}{Derrick~J Parkhurst}.}
  \bibinfo{year}{2005}\natexlab{}.
\newblock \showarticletitle{Starburst: A hybrid algorithm for video-based eye
  tracking combining feature-based and model-based approaches}. In
  \bibinfo{booktitle}{\emph{2005 IEEE Computer Society Conference on Computer
  Vision and Pattern Recognition (CVPR'05)-Workshops}}. IEEE,
  \bibinfo{pages}{79--79}.
\newblock


\bibitem[Li and Zhou(2018)]%
        {li2018batteryfree}
\bibfield{author}{\bibinfo{person}{Tianxing Li} {and} \bibinfo{person}{Xia
  Zhou}.} \bibinfo{year}{2018}\natexlab{}.
\newblock \showarticletitle{Battery-Free Eye Tracker on Glasses}. In
  \bibinfo{booktitle}{\emph{Proceedings of the 24th Annual International
  Conference on Mobile Computing and Networking}}
  \emph{(\bibinfo{series}{MobiCom '18})}. \bibinfo{publisher}{Association for
  Computing Machinery}, \bibinfo{pages}{67--82}.
\newblock
\href{https://doi.org/10.1145/3241539.3241578}{doi:\nolinkurl{10.1145/3241539.3241578}}


\bibitem[Liu et~al\mbox{.}(2022)]%
        {liu2022eye}
\bibfield{author}{\bibinfo{person}{Jiahui Liu}, \bibinfo{person}{Jiannan Chi},
  \bibinfo{person}{Huijie Yang}, {and} \bibinfo{person}{Xucheng Yin}.}
  \bibinfo{year}{2022}\natexlab{}.
\newblock \showarticletitle{In the eye of the beholder: A survey of gaze
  tracking techniques}.
\newblock \bibinfo{journal}{\emph{Pattern Recognition}}  \bibinfo{volume}{132}
  (\bibinfo{year}{2022}), \bibinfo{pages}{108944}.
\newblock
\showISSN{0031-3203}
\href{https://doi.org/10.1016/j.patcog.2022.108944}{doi:\nolinkurl{10.1016/j.patcog.2022.108944}}


\bibitem[Majaranta and Bulling(2014)]%
        {majaranta2014eye}
\bibfield{author}{\bibinfo{person}{P{\"a}ivi Majaranta} {and}
  \bibinfo{person}{Andreas Bulling}.} \bibinfo{year}{2014}\natexlab{}.
\newblock \showarticletitle{Eye tracking and eye-based human--computer
  interaction}.
\newblock In \bibinfo{booktitle}{\emph{Advances in physiological computing}}.
  \bibinfo{publisher}{Springer}, \bibinfo{pages}{39--65}.
\newblock


\bibitem[Maquiling et~al\mbox{.}(2025)]%
        {maquiling2025zero}
\bibfield{author}{\bibinfo{person}{Virmarie Maquiling},
  \bibinfo{person}{Sean~Anthony Byrne}, \bibinfo{person}{Diederick~C
  Niehorster}, \bibinfo{person}{Marco Carminati}, {and}
  \bibinfo{person}{Enkelejda Kasneci}.} \bibinfo{year}{2025}\natexlab{}.
\newblock \showarticletitle{Zero-shot pupil segmentation with SAM 2: A case
  study of over 14 million images}.
\newblock \bibinfo{journal}{\emph{Proceedings of the ACM on Computer Graphics
  and Interactive Techniques}} \bibinfo{volume}{8}, \bibinfo{number}{2}
  (\bibinfo{year}{2025}), \bibinfo{pages}{1--16}.
\newblock


\bibitem[Mardanbegi et~al\mbox{.}(2019a)]%
        {mardanbegi2019monocular}
\bibfield{author}{\bibinfo{person}{Diako Mardanbegi},
  \bibinfo{person}{Christopher Clarke}, {and} \bibinfo{person}{Hans
  Gellersen}.} \bibinfo{year}{2019}\natexlab{a}.
\newblock \showarticletitle{Monocular gaze depth estimation using the
  vestibulo-ocular reflex}. In \bibinfo{booktitle}{\emph{Proceedings of the
  11th ACM Symposium on Eye Tracking Research and Applications (ETRA '19)}}.
\newblock
\href{https://doi.org/10.1145/3314111.3319822}{doi:\nolinkurl{10.1145/3314111.3319822}}


\bibitem[Mardanbegi et~al\mbox{.}(2012)]%
        {mardanbegi2012eyebased}
\bibfield{author}{\bibinfo{person}{Diako Mardanbegi},
  \bibinfo{person}{Dan~Witzner Hansen}, {and} \bibinfo{person}{Thomas
  Pederson}.} \bibinfo{year}{2012}\natexlab{}.
\newblock \showarticletitle{Eye-based head gestures}. In
  \bibinfo{booktitle}{\emph{Proceedings of the Symposium on Eye Tracking
  Research and Applications (ETRA '12)}}. \bibinfo{pages}{139--146}.
\newblock


\bibitem[Mardanbegi et~al\mbox{.}(2019b)]%
        {mardanbegi2019resolving}
\bibfield{author}{\bibinfo{person}{Diako Mardanbegi}, \bibinfo{person}{Tobias
  Langlotz}, {and} \bibinfo{person}{Hans Gellersen}.}
  \bibinfo{year}{2019}\natexlab{b}.
\newblock \showarticletitle{Resolving Target Ambiguity in 3D Gaze Interaction
  through VOR Depth Estimation}. In \bibinfo{booktitle}{\emph{Proceedings of
  the 2019 CHI Conference on Human Factors in Computing Systems}}.
\newblock


\bibitem[Mayberry et~al\mbox{.}(2015)]%
        {mayberry2015cider}
\bibfield{author}{\bibinfo{person}{Addison Mayberry}, \bibinfo{person}{Pan Hu},
  \bibinfo{person}{Yamin Tun}, \bibinfo{person}{Duncan Smith-Freedman},
  \bibinfo{person}{Deepak Ganesan}, \bibinfo{person}{Christopher Salthouse},
  {and} \bibinfo{person}{Benjamin~M. Marlin}.} \bibinfo{year}{2015}\natexlab{}.
\newblock \showarticletitle{{CIDER}: Enabling Robustness-Power Tradeoffs on a
  Computational Eyeglass}. In \bibinfo{booktitle}{\emph{Proceedings of the 21st
  Annual International Conference on Mobile Computing and Networking}}
  \emph{(\bibinfo{series}{MobiCom '15})}. \bibinfo{publisher}{Association for
  Computing Machinery}, \bibinfo{pages}{400--412}.
\newblock
\href{https://doi.org/10.1145/2789168.2790096}{doi:\nolinkurl{10.1145/2789168.2790096}}


\bibitem[{Meta Reality Labs Research}(2024)]%
        {projectaria_eyetracking}
\bibfield{author}{\bibinfo{person}{{Meta Reality Labs Research}}.}
  \bibinfo{year}{2024}\natexlab{}.
\newblock \bibinfo{title}{Project Aria Eye Tracking: Social Eye Tracking
  Model}.
\newblock
  \bibinfo{howpublished}{\url{https://github.com/facebookresearch/projectaria_eyetracking}}.
\newblock
\shownote{Accessed 2026}.
\newblock


\bibitem[{Meta Reality Labs Research}(2026)]%
        {projectaria_mps}
\bibfield{author}{\bibinfo{person}{{Meta Reality Labs Research}}.}
  \bibinfo{year}{2026}\natexlab{}.
\newblock \bibinfo{title}{Project Aria Machine Perception Services ({MPS})}.
\newblock
  \bibinfo{howpublished}{\url{https://facebookresearch.github.io/projectaria_tools/docs/ARK/mps}}.
\newblock
\shownote{Accessed November 2026}.
\newblock


\bibitem[Nagai et~al\mbox{.}(2022)]%
        {nagai2022handygaze}
\bibfield{author}{\bibinfo{person}{Takahiro Nagai}, \bibinfo{person}{Kazuyuki
  Fujita}, \bibinfo{person}{Kazuki Takashima}, {and} \bibinfo{person}{Yoshifumi
  Kitamura}.} \bibinfo{year}{2022}\natexlab{}.
\newblock \showarticletitle{{HandyGaze}: A Gaze Tracking Technique for
  Room-Scale Environments Using a Single Smartphone}.
\newblock \bibinfo{journal}{\emph{Proceedings of the ACM on Human-Computer
  Interaction}} \bibinfo{volume}{6}, \bibinfo{number}{ISS}, Article
  \bibinfo{articleno}{562} (\bibinfo{year}{2022}),
  \bibinfo{numpages}{143--160}~pages.
\newblock
\href{https://doi.org/10.1145/3567715}{doi:\nolinkurl{10.1145/3567715}}


\bibitem[Niehorster et~al\mbox{.}(2020)]%
        {niehorster2020slippage}
\bibfield{author}{\bibinfo{person}{Diederick~C. Niehorster},
  \bibinfo{person}{Thiago Santini}, \bibinfo{person}{Roy~S. Hessels},
  \bibinfo{person}{Ignace T.~C. Hooge}, \bibinfo{person}{Enkelejda Kasneci},
  {and} \bibinfo{person}{Marcus Nystr{\"o}m}.} \bibinfo{year}{2020}\natexlab{}.
\newblock \showarticletitle{The Impact of Slippage on the Data Quality of
  Head-Worn Eye Trackers}.
\newblock \bibinfo{journal}{\emph{Behavior Research Methods}}
  \bibinfo{volume}{52}, \bibinfo{number}{3} (\bibinfo{year}{2020}),
  \bibinfo{pages}{1140--1160}.
\newblock
\href{https://doi.org/10.3758/s13428-019-01307-0}{doi:\nolinkurl{10.3758/s13428-019-01307-0}}


\bibitem[Pfeuffer et~al\mbox{.}(2013)]%
        {pfeuffer2013pursuit}
\bibfield{author}{\bibinfo{person}{Ken Pfeuffer}, \bibinfo{person}{Melodie
  Vidal}, \bibinfo{person}{Jayson Turner}, \bibinfo{person}{Andreas Bulling},
  {and} \bibinfo{person}{Hans Gellersen}.} \bibinfo{year}{2013}\natexlab{}.
\newblock \showarticletitle{Pursuit calibration: Making gaze calibration less
  tedious and more flexible}. In \bibinfo{booktitle}{\emph{Proceedings of the
  26th annual ACM symposium on User interface software and technology}}.
  \bibinfo{pages}{261--270}.
\newblock


\bibitem[{PyTorch}(2024)]%
        {pytorch_quantization_2024}
\bibfield{author}{\bibinfo{person}{{PyTorch}}.}
  \bibinfo{year}{2024}\natexlab{}.
\newblock \bibinfo{title}{Quantization documentation}.
\newblock
  \bibinfo{howpublished}{\url{https://pytorch.org/docs/stable/quantization.html}}.
\newblock
\shownote{Accessed: 2024}.
\newblock


\bibitem[Ravi et~al\mbox{.}(2024)]%
        {ravi2024sam2segmentimages}
\bibfield{author}{\bibinfo{person}{Nikhila Ravi}, \bibinfo{person}{Valentin
  Gabeur}, \bibinfo{person}{Yuan-Ting Hu}, \bibinfo{person}{Ronghang Hu},
  \bibinfo{person}{Chaitanya Ryali}, \bibinfo{person}{Tengyu Ma},
  \bibinfo{person}{Haitham Khedr}, \bibinfo{person}{Roman Rädle},
  \bibinfo{person}{Chloe Rolland}, \bibinfo{person}{Laura Gustafson},
  \bibinfo{person}{Eric Mintun}, \bibinfo{person}{Junting Pan},
  \bibinfo{person}{Kalyan~Vasudev Alwala}, \bibinfo{person}{Nicolas Carion},
  \bibinfo{person}{Chao-Yuan Wu}, \bibinfo{person}{Ross Girshick},
  \bibinfo{person}{Piotr Dollár}, {and} \bibinfo{person}{Christoph
  Feichtenhofer}.} \bibinfo{year}{2024}\natexlab{}.
\newblock \bibinfo{title}{SAM 2: Segment Anything in Images and Videos}.
\newblock
\showeprint[arxiv]{2408.00714}~[cs.CV]
\urldef\tempurl%
\url{https://arxiv.org/abs/2408.00714}
\showURL{%
\tempurl}


\bibitem[San~Agustin et~al\mbox{.}(2010)]%
        {san2010evaluation}
\bibfield{author}{\bibinfo{person}{Javier San~Agustin}, \bibinfo{person}{Henrik
  Skovsgaard}, \bibinfo{person}{Emilie Mollenbach}, \bibinfo{person}{Maria
  Barret}, \bibinfo{person}{Martin Tall}, \bibinfo{person}{Dan~Witzner Hansen},
  {and} \bibinfo{person}{John~Paulin Hansen}.} \bibinfo{year}{2010}\natexlab{}.
\newblock \showarticletitle{Evaluation of a low-cost open-source gaze tracker}.
  In \bibinfo{booktitle}{\emph{Proceedings of the 2010 symposium on
  eye-tracking research \& applications}}. \bibinfo{pages}{77--80}.
\newblock


\bibitem[Santini et~al\mbox{.}(2017)]%
        {santini2017calibme}
\bibfield{author}{\bibinfo{person}{Thiago Santini}, \bibinfo{person}{Wolfgang
  Fuhl}, {and} \bibinfo{person}{Enkelejda Kasneci}.}
  \bibinfo{year}{2017}\natexlab{}.
\newblock \showarticletitle{Calibme: Fast and unsupervised eye tracker
  calibration for gaze-based pervasive human-computer interaction}. In
  \bibinfo{booktitle}{\emph{Proceedings of the 2017 chi conference on human
  factors in computing systems}}. \bibinfo{pages}{2594--2605}.
\newblock


\bibitem[Sari et~al\mbox{.}(2016)]%
        {sari2016study}
\bibfield{author}{\bibinfo{person}{Juni~Nurma Sari}, \bibinfo{person}{Adi~N
  Hanung}, \bibinfo{person}{Edi~N Lukito}, \bibinfo{person}{P~Insap Santosa},
  {and} \bibinfo{person}{Ridi Ferdiana}.} \bibinfo{year}{2016}\natexlab{}.
\newblock \showarticletitle{A study on algorithms of pupil diameter
  measurement}. In \bibinfo{booktitle}{\emph{2016 2nd International Conference
  on Science and Technology-Computer (ICST)}}. IEEE, \bibinfo{pages}{188--193}.
\newblock


\bibitem[Sugano and Bulling(2015)]%
        {sugano2015self}
\bibfield{author}{\bibinfo{person}{Yusuke Sugano} {and}
  \bibinfo{person}{Andreas Bulling}.} \bibinfo{year}{2015}\natexlab{}.
\newblock \showarticletitle{Self-calibrating head-mounted eye trackers using
  egocentric visual saliency}. In \bibinfo{booktitle}{\emph{Proceedings of the
  28th Annual ACM Symposium on User Interface Software and Technology (UIST)}}.
  \bibinfo{pages}{363--372}.
\newblock


\bibitem[{\'S}wirski et~al\mbox{.}(2012)]%
        {swirski2012robust}
\bibfield{author}{\bibinfo{person}{Lech {\'S}wirski}, \bibinfo{person}{Andreas
  Bulling}, {and} \bibinfo{person}{Neil Dodgson}.}
  \bibinfo{year}{2012}\natexlab{}.
\newblock \showarticletitle{Robust real-time pupil tracking in highly off-axis
  images}. In \bibinfo{booktitle}{\emph{Proceedings of the symposium on eye
  tracking research and applications}}. \bibinfo{pages}{173--176}.
\newblock


\bibitem[Szekely et~al\mbox{.}(2023)]%
        {szekely2023usability}
\bibfield{author}{\bibinfo{person}{Diana Szekely}, \bibinfo{person}{Silviu
  Vert}, \bibinfo{person}{Oana Rotaru}, {and} \bibinfo{person}{Diana Andone}.}
  \bibinfo{year}{2023}\natexlab{}.
\newblock \showarticletitle{Usability evaluation with eye tracking: The case of
  a mobile augmented reality application with historical images for urban
  cultural heritage}.
\newblock \bibinfo{journal}{\emph{Heritage}} \bibinfo{volume}{6},
  \bibinfo{number}{3} (\bibinfo{year}{2023}), \bibinfo{pages}{3256--3270}.
\newblock


\bibitem[{Tobii}(2026)]%
        {tobii_pro_glasses_3}
\bibfield{author}{\bibinfo{person}{{Tobii}}.} \bibinfo{year}{2026}\natexlab{}.
\newblock \bibinfo{title}{Tobii Pro Glasses 3: Real-world behavior. Captured
  with precision.}
\newblock
  \bibinfo{howpublished}{\url{https://www.tobii.com/products/eye-trackers/wearables/tobii-pro-glasses-3}}.
\newblock
\shownote{Accessed: 2026-04-09}.
\newblock


\bibitem[Viirre et~al\mbox{.}(1986)]%
        {viirre1986reexamination}
\bibfield{author}{\bibinfo{person}{E. Viirre}, \bibinfo{person}{D. Tweed},
  \bibinfo{person}{K. Milner}, {and} \bibinfo{person}{T. Vilis}.}
  \bibinfo{year}{1986}\natexlab{}.
\newblock \showarticletitle{A reexamination of the gain of the vestibuloocular
  reflex}.
\newblock \bibinfo{journal}{\emph{Journal of Neurophysiology}}
  \bibinfo{volume}{56}, \bibinfo{number}{2} (\bibinfo{year}{1986}),
  \bibinfo{pages}{439--450}.
\newblock
\href{https://doi.org/10.1152/jn.1986.56.2.439}{doi:\nolinkurl{10.1152/jn.1986.56.2.439}}


\bibitem[Wei et~al\mbox{.}(2023)]%
        {wei2023preliminary}
\bibfield{author}{\bibinfo{person}{Shu Wei}, \bibinfo{person}{Desmond
  Bloemers}, {and} \bibinfo{person}{Aitor Rovira}.}
  \bibinfo{year}{2023}\natexlab{}.
\newblock \showarticletitle{A preliminary study of the eye tracker in the meta
  quest pro}. In \bibinfo{booktitle}{\emph{Proceedings of the 2023 ACM
  international conference on interactive media experiences}}.
  \bibinfo{pages}{216--221}.
\newblock


\bibitem[Xia et~al\mbox{.}(2022)]%
        {xia2022recalibration}
\bibfield{author}{\bibinfo{person}{Yang Xia}, \bibinfo{person}{Jiejunyi Liang},
  \bibinfo{person}{Quanlin Li}, \bibinfo{person}{Peiyang Xin}, {and}
  \bibinfo{person}{Ning Zhang}.} \bibinfo{year}{2022}\natexlab{}.
\newblock \showarticletitle{High-Accuracy 3D Gaze Estimation with Efficient
  Recalibration for Head-Mounted Gaze Tracking Systems}.
\newblock \bibinfo{journal}{\emph{Sensors}} \bibinfo{volume}{22},
  \bibinfo{number}{12} (\bibinfo{year}{2022}), \bibinfo{pages}{4357}.
\newblock
\href{https://doi.org/10.3390/s22124357}{doi:\nolinkurl{10.3390/s22124357}}


\bibitem[Yang et~al\mbox{.}(2022)]%
        {yang2022continuous}
\bibfield{author}{\bibinfo{person}{Songzhou Yang}, \bibinfo{person}{Yuan He},
  {and} \bibinfo{person}{Meng Jin}.} \bibinfo{year}{2022}\natexlab{}.
\newblock \showarticletitle{Continuous Gaze Tracking With Implicit
  Saliency-Aware Calibration on Mobile Devices}.
\newblock \bibinfo{journal}{\emph{IEEE Transactions on Mobile Computing}}
  (\bibinfo{year}{2022}).
\newblock
\href{https://doi.org/10.1109/TMC.2022.3185134}{doi:\nolinkurl{10.1109/TMC.2022.3185134}}


\bibitem[Yiu et~al\mbox{.}(2019)]%
        {yiu2019deepvog}
\bibfield{author}{\bibinfo{person}{Yuk-Hoi Yiu}, \bibinfo{person}{Moustafa
  Aboulatta}, \bibinfo{person}{Theresa Raiser}, \bibinfo{person}{Leoni Ophey},
  \bibinfo{person}{Virginia~L. Flanagin}, \bibinfo{person}{Peter zu Eulenburg},
  {and} \bibinfo{person}{Seyed-Ahmad Ahmadi}.} \bibinfo{year}{2019}\natexlab{}.
\newblock \showarticletitle{{DeepVOG}: Open-Source Pupil Segmentation and Gaze
  Estimation in Neuroscience Using Deep Learning}.
\newblock \bibinfo{journal}{\emph{Journal of Neuroscience Methods}}
  \bibinfo{volume}{324} (\bibinfo{year}{2019}), \bibinfo{pages}{108307}.
\newblock
\href{https://doi.org/10.1016/j.jneumeth.2019.05.016}{doi:\nolinkurl{10.1016/j.jneumeth.2019.05.016}}


\bibitem[Zhao et~al\mbox{.}(2023)]%
        {zhao2023fast}
\bibfield{author}{\bibinfo{person}{Xu Zhao}, \bibinfo{person}{Wenchao Ding},
  \bibinfo{person}{Yongqi An}, \bibinfo{person}{Yinglong Du},
  \bibinfo{person}{Tao Yu}, \bibinfo{person}{Min Li}, \bibinfo{person}{Ming
  Tang}, {and} \bibinfo{person}{Jinqiao Wang}.}
  \bibinfo{year}{2023}\natexlab{}.
\newblock \showarticletitle{Fast segment anything}.
\newblock \bibinfo{journal}{\emph{arXiv preprint arXiv:2306.12156}}
  (\bibinfo{year}{2023}).
\newblock


\bibitem[Zhu and Ji(2005)]%
        {1467364}
\bibfield{author}{\bibinfo{person}{Zhiwei Zhu} {and} \bibinfo{person}{Qiang
  Ji}.} \bibinfo{year}{2005}\natexlab{}.
\newblock \showarticletitle{Eye gaze tracking under natural head movements}. In
  \bibinfo{booktitle}{\emph{2005 IEEE Computer Society Conference on Computer
  Vision and Pattern Recognition (CVPR'05)}}, Vol.~\bibinfo{volume}{1}.
  \bibinfo{pages}{918--923 vol. 1}.
\newblock
\href{https://doi.org/10.1109/CVPR.2005.148}{doi:\nolinkurl{10.1109/CVPR.2005.148}}


\end{thebibliography}

\appendix
\setcounter{figure}{0}
\renewcommand{\thefigure}{A.\arabic{figure}}
\section{Appendix}

\subsection{GazeSAM Training, Quantization, and Component Benchmarks}
\label{app:gazesam-details}

\paragraph{Training and model.}
Unlike geometry-based detectors, which locate the pupil from intensity edges and ellipse fitting, GazeSAM is a learned segmenter from the Segment Anything family of foundation models~\cite{kirillov2023segment}, adapted to infrared eye images. GazeSAM is based on FastSAM-s~\cite{zhao2023fast}. SAM2 was used to initialize
pupil masks, which were then manually checked. The model was trained on 4,683
single-eye crops, with an 818-image held-out validation split. Training used
AdamW with $640\times640$ inputs and standard geometric and photometric
augmentation. Because the split is image-level rather than participant- or
session-disjoint, the reported metrics reflect within-corpus performance.

\paragraph{Selective quantization.}
For deployment, the input resolution was reduced from $640\times640$ to
$320\times320$, and the convolutional backbone was quantized to INT8 while the
segmentation head and postprocessing remained in FP32. Static ONNX Runtime
post-training quantization used per-channel weights and per-tensor activations
\cite{pytorch_quantization_2024}. Each stereo eye frame was split into left- and
right-eye crops and processed independently. Figure~\ref{fig:gazesam-pipeline}
summarizes the pipeline.

\paragraph{Component benchmark.}
Table~\ref{tab:gazesam-appendix-benchmark} reports raw single-crop latency on an
AMD Ryzen 5 7235HS CPU and an NVIDIA RTX 3050 GPU. Measurements exclude stereo
splitting, resizing, mask decoding, centroid extraction, and processing of the
second eye, so FPS should be interpreted as component throughput rather than
end-to-end stereo performance. Pupil-center error is measured relative to the
SAM2 mask center, and downstream accuracy retention is defined as
$R_m=AE_{\mathrm{FP32}}/AE_m$.

\begin{table*}[t]
\centering
\caption{GazeSAM raw single-crop host benchmark. Latency excludes preprocessing,
postprocessing, stereo composition, and second-eye processing. Speedup and size
reduction are relative to FastSAM FP32 PT @640 on the CPU (first row).}
\label{tab:gazesam-appendix-benchmark}
\Description{Benchmark table of pupil-segmentation model configurations with columns for latency in milliseconds, frames per second, mIoU, Dice, pupil-center error in pixels, downstream accuracy retention, speedup, model size in megabytes and size reduction. On the CPU, FastSAM FP32 PyTorch at 640 pixels takes 1187.4 ms (0.84 FPS, 142.1 MB); at 320 pixels 156.1 ms; FastSAM FP32 ONNX at 320 pixels 74.1 ms (47.2 MB); an edge-based computer-vision method 8.32 ms but with 10.28-pixel center error and retention 0.72; and GazeSAM INT8 ONNX at 320 pixels 23.4 ms (42.8 FPS), mIoU 0.606, Dice 0.737, center error 5.03 pixels, retention 0.98, 50.74 times faster and 12.3 MB, an 11.6-fold size reduction. On the GPU, FastSAM FP32 at 320 pixels takes 9.1 ms and GazeSAM INT8 9.0 ms.}
\resizebox{\textwidth}{!}{
\begin{tabular}{lccccccccc}
\toprule
\textbf{Model configuration} & \textbf{Latency (ms)} & \textbf{FPS} &
\textbf{mIoU} & \textbf{Dice} & \textbf{Center err. (px)} &
\textbf{$R_m$} & \textbf{Speedup} & \textbf{Size (MB)} &
\textbf{Reduction} \\
\midrule
FastSAM FP32 PT @640 (CPU)            & 1187.4 & 0.84  & 0.632 & 0.775 & 4.88  & 1.00 & 1.0$\times$    & 142.1 & 1.0$\times$ \\
FastSAM FP32 PT @320 (CPU)            & 156.1  & 6.4   & 0.603 & 0.752 & 4.95  & 0.97 & 7.61$\times$   & 142.1 & 1.0$\times$ \\
FastSAM FP32 ONNX @320 (CPU)          & 74.1   & 13.5  & 0.601 & 0.751 & 4.98  & 0.97 & 16.02$\times$  & 47.2  & 3.0$\times$ \\
Edge-based CV method (CPU)            & 8.32   & 120.2 & 0.522 & 0.618 & 10.28 & 0.72 & -- & $<1$ & -- \\
\textbf{GazeSAM INT8 ONNX @320 (CPU)} & \textbf{23.4} & \textbf{42.8} & \textbf{0.606} & \textbf{0.737} & \textbf{5.03} & \textbf{0.98} & \textbf{50.74$\times$} & \textbf{12.3} & \textbf{11.6$\times$} \\
\midrule
FastSAM FP32 PT @320 (GPU)            & 9.1    & 110.5 & 0.603 & 0.752 & 4.95  & 0.97 & 130.48$\times$ & 142.1 & 1.0$\times$ \\
GazeSAM INT8 ONNX @320 (GPU)          & 9.0    & 111.3 & 0.606 & 0.737 & 5.13  & 0.98 & 131.93$\times$ & 12.3  & 11.6$\times$ \\
\bottomrule
\end{tabular}}
\end{table*}

The selected INT8 configuration achieved an mIoU of 0.606, a Dice score of 0.737, a pupil-center error of 5.03\,px, and $R_m=0.98$, while reducing model size from 142.1\,MB to
12.3\,MB. On CPU, it reached 42.8 FPS, compared with 0.84 FPS for FP32 PyTorch
at 640 pixels. This $50.74\times$ speedup reflects the combined effects of
resolution reduction, ONNX export, and quantization. The edge-based method was
faster but produced a substantially larger pupil-center error (10.28\,px) and
lower downstream retention ($R_m=0.72$).

\begin{figure*}[t]
\centering
    \includegraphics[width=\linewidth]{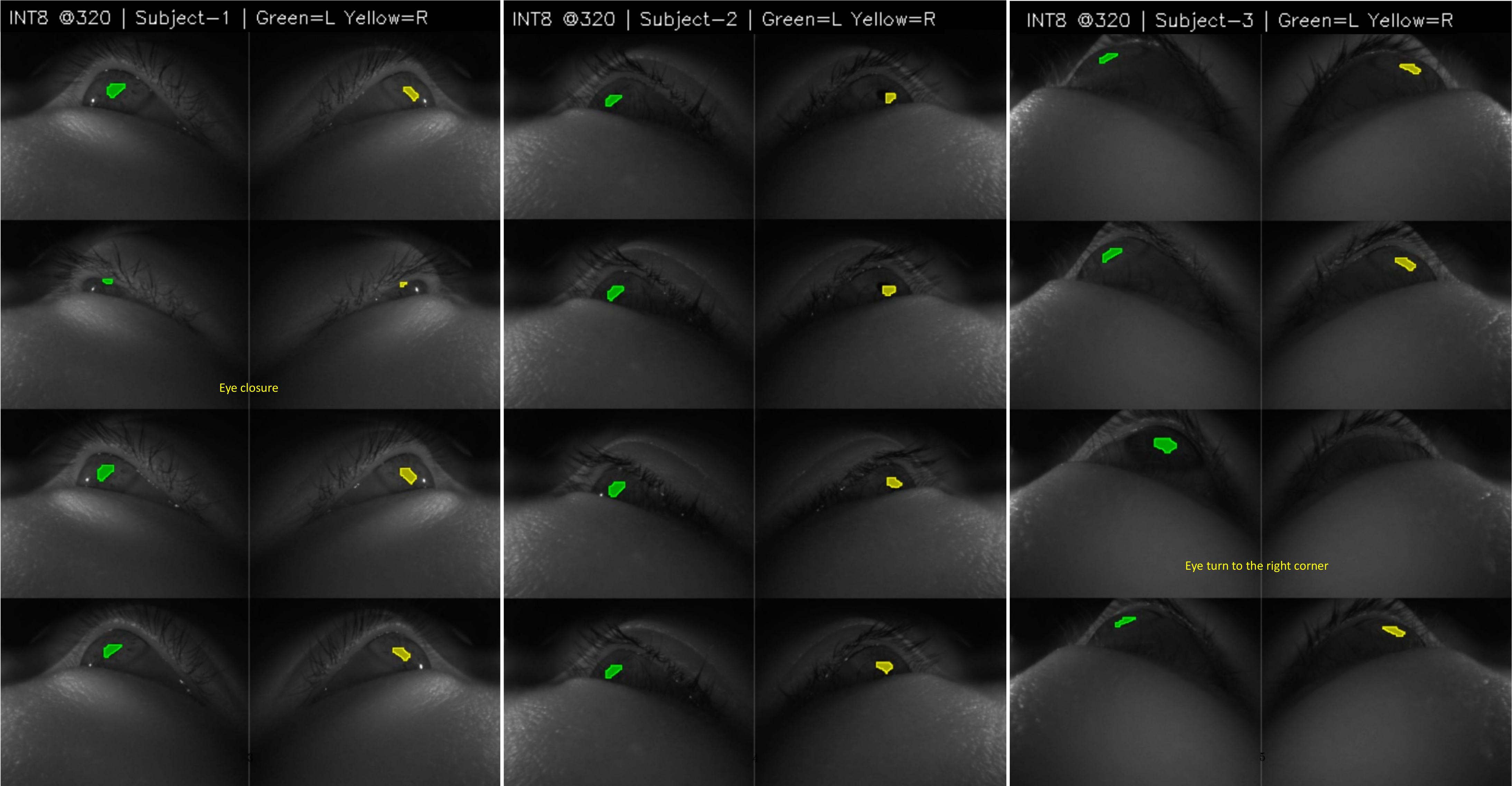}
    \caption{GazeSAM stereo pupil-detection examples from three participants,
    including blinks and extreme gaze directions.}
    \label{fig:gazesam_sample}
    \Description{Grid of stereo infrared eye images from three participants
    with green left-eye and yellow right-eye pupil masks, including eye closure
    and extreme gaze directions.}
\end{figure*}

\paragraph{Exploratory binocular and corrective-lens checks.}
\label{sec:ablation}
Wilcoxon tests found no significant differences between left- and right-eye
predictions ($p=.31$), between left-eye predictions and binocular fusion ($p=.12$), or between right-eye predictions and binocular fusion ($p=.18$). A Mann--Whitney test also found no significant
difference between participants who reported regular corrective-lens use
and the remaining participants ($p=.47$). The corrective-lens comparison is
exploratory because it includes only three self-reported lens wearers.

\subsection{Mathematical Derivation of the GazeField Alignment Model}
\label{app:theory_gazefield}
We model the subject-specific gaze mapping as $\mathbf{g}=f_s(\mathbf{p})$,
where $\mathbf{p}$ is the pupil center in eye-camera coordinates and
$\mathbf{g}$ is the yaw--pitch gaze direction. The GazeField is estimated by
kernel regression, $\hat{f}_s(\mathbf{p})=\frac{\sum_i
K_i(\mathbf{p})\,\mathbf{g}_i}{\sum_i K_i(\mathbf{p})+\epsilon}$. To model an
in-session placement change, we assume the observed pupil coordinate
satisfies $\mathbf{p}'=A\mathbf{p}+\mathbf{t}+\boldsymbol{\eta}$, where $A$
captures small affine effects, $\mathbf{t}$ is a translation, and
$\boldsymbol{\eta}$ is noise. In the current formulation, we assume the dominant
term is translation, resulting in $\mathbf{g}\approx
f_s(\mathbf{p}'-\mathbf{t})$. Let $\mathbf{c}_0$ denote the template center and
$\mathbf{c}_1$ the center of the in-session nod-and-shake trajectory. Under
zero-mean noise, $\mathbf{c}_1\approx\mathbf{c}_0+\mathbf{t}$, giving
$\hat{\mathbf{t}}=\mathbf{c}_1-\mathbf{c}_0$. Near forward gaze, the pupil
response can be locally linearized as $\mathbf{p}\approx
\mathbf{p}_0+B\mathbf{g}$, so the horizontal and vertical trajectories form an
approximately cross-shaped neighborhood around the current placement center.
Finally, first-order error propagation gives $\delta\mathbf{g}\approx
J_f(\mathbf{p})\,\delta\mathbf{t}$. The same alignment error can therefore
produce larger gaze error where the field gradient is steeper. An affine
transform could model secondary effects such as headset rotation or axial tilt,
but we use translation to preserve a low-cost runtime update.

\subsection{GazeField Generation}
\label{GazeField_Generation}
  \paragraph{Adaptive Kernel Convolution for Gaze Field Construction.}
  Given $N$ calibration samples $\{(x_i, y_i, \theta_i)\}_{i=1}^N$, where $(x_i, y_i)$ are pupil coordinates and $\theta_i$ is the corresponding gaze angle (yaw or pitch), we construct a continuous gaze field
  over a regular grid $(X, Y)$ using Nadaraya--Watson kernel regression with spatially adaptive bandwidths. For each sample $i$, we assign a kernel width based on its angular eccentricity:
  \begin{equation}
\begin{aligned}
      &\sigma_i = \sigma_{\min} + (\sigma_{\max} - \sigma_{\min}) \cdot \frac{\|\boldsymbol{\theta}_i\|}{\max_j \|\boldsymbol{\theta}_j\|}, \\ &\text{where }  \|\boldsymbol{\theta}_i\| =
  \sqrt{\theta_{\text{yaw},i}^2 + \theta_{\text{pitch},i}^2}.
\end{aligned}
\end{equation}
  Optionally, a density-dependent shrinkage is applied to sharpen the gaze field in densely sampled regions (e.g., near the center):
  \begin{equation}
\begin{aligned}
      &\tilde{\sigma}_i = \frac{\sigma_i}{1 + \lambda \cdot \hat{\rho}(x_i, y_i)},\\ & \hat{\rho}(x_i, y_i) = \frac{1}{\rho_{\max}} \sum_{j=1}^{N} \exp\!\left(-\frac{(x_i - x_j)^2 + (y_i -
  y_j)^2}{2\sigma_{\text{bw}}^2}\right),
\end{aligned}
\end{equation}
  where $\lambda \geq 0$ is the center density penalty and $\sigma_{\text{bw}} = \text{median}(\{\sigma_i\})$. The kernel-smoothed gaze field value at each grid point $(X_u, Y_v)$ is then computed as follows:
  \begin{equation}
\begin{aligned}
      &\hat{G}(X_u, Y_v) = \frac{\sum_{i=1}^{N} K_i(X_u, Y_v) \cdot \theta_i}{\sum_{i=1}^{N} K_i(X_u, Y_v)},\\ & K_i(X_u, Y_v) = \exp\!\left(-\frac{(X_u - x_i)^2 + (Y_v - y_i)^2}{2\tilde{\sigma}_i^2}\right).
\end{aligned}
\end{equation}
  This is computed independently for yaw and pitch, producing grids $G_{\text{yaw}}$ and $G_{\text{pitch}}$. The denominator $S(X_u, Y_v) = \sum_i K_i(X_u, Y_v)$ serves as the \emph{support grid}, quantifying how
  much calibration evidence underlies each grid location. A post-hoc separable Gaussian smoothing with bandwidth $\sigma_{\text{post}}$ is applied to all grids using NaN-aware normalized convolution:
  \begin{equation}
      \tilde{G}(X_u, Y_v) = \frac{(G \cdot \mathbf{1}_{\text{valid}}) * g_{\sigma_{\text{post}}}(X_u, Y_v)}{\mathbf{1}_{\text{valid}} * g_{\sigma_{\text{post}}}(X_u, Y_v)},
  \end{equation}
  where $g_{\sigma_{\text{post}}}$ is a 2D Gaussian kernel applied separably and $\mathbf{1}_{\text{valid}}$ is a binary mask of finite grid values.

  \paragraph{Support Region and Confidence Floor.}
  The support grid $S(X_u, Y_v)$ encodes the effective sample density at each grid location and is used to determine whether a query point falls within a reliable region of the gaze field. We define the
  \emph{confidence floor} $c_{\text{floor}}$ as a lower percentile of the positive support values:
  \begin{equation}
      c_{\text{floor}} = \text{Percentile}_{p_{\min}}\!\bigl(\{S(X_u, Y_v) \mid S(X_u, Y_v) > 0\}\bigr),
  \end{equation}
  where $p_{\min}$ is a configurable percentile threshold (e.g., the 10th percentile). A query at coordinate $(x_q, y_q)$ is considered valid only if its interpolated support exceeds this floor: $\hat{S}(x_q,
  y_q) \geq c_{\text{floor}}$. The \emph{confidence scale} used for fusion weighting is the median of positive support values:
  \begin{equation}
      c_{\text{scale}} = \text{median}\!\bigl(\{S(X_u, Y_v) \mid S(X_u, Y_v) > 0\}\bigr).
  \end{equation}
  Additionally, the \emph{template center}---used as the reference origin for runtime calibration matching---is computed as the support-weighted centroid over the high-support core region $\mathcal{C} = \{(u,v)
  \mid S(X_u, Y_v) \geq S_{p_{\text{core}}}\}$:
  \begin{equation}
\begin{aligned}
      &\mu_x^{\text{tmpl}} = \frac{\sum_{(u,v) \in \mathcal{C}} X_u \cdot S(X_u, Y_v)}{\sum_{(u,v) \in \mathcal{C}} S(X_u, Y_v)},\\ &
      \mu_y^{\text{tmpl}} = \frac{\sum_{(u,v) \in \mathcal{C}} Y_v \cdot S(X_u, Y_v)}{\sum_{(u,v) \in \mathcal{C}} S(X_u, Y_v)},
\end{aligned}
\end{equation}
  where $S_{p_{\text{core}}}$ is the $p_{\text{core}}$-th percentile of positive support. The template spread $(\sigma_x^{\text{tmpl}}, \sigma_y^{\text{tmpl}})$ is computed analogously as the support-weighted
  standard deviation, clamped to a minimum of 5\% of the grid span to ensure numerical stability.

\subsection{ASR-Inspired Multi-Trial GazeField Fusion}
\label{app:asr_fusion}

For each subject, multiple trial-specific GazeFields are aligned and fused into
a single robust template. We first remove outlier pupil samples using
percentile-based distance filtering around the median pupil center, followed by
$k$-nearest-neighbor density filtering to suppress isolated detections. For each
trial $t$, we estimate a robust trajectory center
$(c_x^{(t)}, c_y^{(t)})$ from the dense core of the pupil distribution. The
canonical subject center is defined as

\begin{equation}
\bar{c}_x = \operatorname{median}_t(c_x^{(t)}),
\qquad
\bar{c}_y = \operatorname{median}_t(c_y^{(t)}),
\end{equation}

and each trial is translated to this common center using

\begin{equation}
\Delta x_t = c_x^{(t)} - \bar{c}_x,
\qquad
\Delta y_t = c_y^{(t)} - \bar{c}_y.
\end{equation}

After alignment, the trial-specific fields are fused using an
Artifact Subspace Reconstruction (ASR)-inspired procedure. ASR was originally
introduced for artifact removal in EEG, where high-variance components that
deviate from a clean reference covariance are attenuated before signal
reconstruction \cite{8768041}. We adapt this principle from time-series
artifact suppression to local 2D GazeField fusion.

For each local patch $k$, the corresponding aligned patches from all $T$ trials
are vectorized into a trial-by-pixel matrix

\begin{equation}
\mathbf{X}^{(v)}_k \in \mathbb{R}^{T \times P},
\end{equation}

where $P$ is the number of valid grid points in the patch and
$v \in \{\psi,\theta\}$ denotes the yaw or pitch field. After subtracting the
trial-wise mean $\boldsymbol{\mu}_k$, we compute the local trial covariance

\begin{equation}
\mathbf{C}_k =
\frac{1}{P_k-1}
\left(\mathbf{X}_k-\boldsymbol{\mu}_k\right)
\left(\mathbf{X}_k-\boldsymbol{\mu}_k\right)^{\top}.
\end{equation}

A clean reference covariance $\hat{\mathbf{C}}_{\mathrm{ref}}$ is estimated
from low-dispersion patches across the aligned trials. We then whiten the local
covariance relative to this reference:

\begin{equation}
\mathbf{S}_k =
\hat{\mathbf{C}}_{\mathrm{ref}}^{-1/2}
\mathbf{C}_k
\hat{\mathbf{C}}_{\mathrm{ref}}^{-1/2}
=
\mathbf{U}_k
\boldsymbol{\Lambda}_k
\mathbf{U}_k^{\top}.
\end{equation}

Eigen-directions whose whitened eigenvalues are substantially larger than the
reference level are treated as local distortions. Rather than removing these
directions completely, we attenuate them using

\begin{equation}
\gamma_{k,i}
=
\min\left(
1,
\sqrt{
\frac{\tau}
{\lambda_{k,i}+\epsilon}
}
\right),
\end{equation}

where $\lambda_{k,i}$ is the $i$th eigenvalue, $\tau$ controls the maximum
allowed deviation from the reference covariance, and $\epsilon$ prevents
numerical instability. The corresponding reconstruction operator is

\begin{equation}
\mathbf{R}_k =
\hat{\mathbf{C}}_{\mathrm{ref}}^{1/2}
\mathbf{U}_k
\operatorname{diag}(\gamma_{k,i})
\mathbf{U}_k^{\top}
\hat{\mathbf{C}}_{\mathrm{ref}}^{-1/2},
\end{equation}

and the cleaned patch is

\begin{equation}
\hat{\mathbf{X}}^{(v)}_k =
\mathbf{R}_k \mathbf{X}^{(v)}_k.
\end{equation}

The reconstructed yaw and pitch patches are combined across overlapping regions
to produce the final subject-specific GazeField. This procedure preserves
structure that is consistent across acquisition trials while reducing the
influence of trial-specific local distortions. We use this fusion step only
during offline template construction; no ASR-based processing is required
during real-time gaze prediction or in-session realignment.

\subsection{Phone-Based Label Derivation and Synchronization}
\label{app:phone}

\paragraph{Per-eye target ray.}
The phone's TrueDepth face pose provides head rotation $\mathbf R$ and
translation $\mathbf t$ in phone-camera coordinates. Let $\mathbf e_L$ and
$\mathbf e_R$ be the left and right eye centers in the head frame, and let
$\mathbf d$ be the stationary fixation target in the camera frame at the
measured neutral distance. For eye $e\in\{L,R\}$, the target vector expressed
in head coordinates is
\begin{equation}
\mathbf v_h^{(e)}=\mathbf R^\top
\left[\mathbf d-(\mathbf R\mathbf e_e+\mathbf t)\right].
\end{equation}
The labels paired with that eye's pupil center are
\begin{equation}
\psi_e=\operatorname{atan2}(v_{h,x}^{(e)},v_{h,z}^{(e)}),\qquad
\theta_e=\operatorname{atan2}(v_{h,y}^{(e)},v_{h,z}^{(e)}).
\end{equation}
Negated head rotation is the special case obtained by placing the eye at the
rotation center and ignoring target distance. With a 35\,cm target, that
approximation underestimates the magnitude of the required eye yaw by
$2.05^\circ$, $4.00^\circ$, and $5.75^\circ$ at $10^\circ$, $20^\circ$, and
$30^\circ$ of head yaw. Because $\mathbf e_L\ne\mathbf e_R$, the same expression
also represents vergence: the per-eye horizontal term changes from roughly
$\pm7.6^\circ$ at 30\,cm to $\pm3.4^\circ$ at 60\,cm. The implementation does
not estimate participant-specific VOR gain; deviations from the geometrically
required target ray remain a source of label noise.

\paragraph{Recording and clocks.}
The phone controls the session, while a Mac host performs eyewear capture
because the eyewear client SDK is desktop-only. Commands are transmitted over USB via
usbmux. Phone samples, eyewear-capture timestamps, and host-arrival timestamps are recorded using three different clocks. We
map phone time to host time using
\begin{equation}
t_h=t_p+\Delta_{\mathrm{USB}},
\end{equation}
where $\Delta_{\mathrm{USB}}$ is updated by a cable ping--pong exchange every
10\,s. We map eyewear hardware capture time to the host clock by
\begin{equation}
t_h=10^{-9}t_c+\Delta_{\mathrm{device}},\qquad
\Delta_{\mathrm{device}}=\operatorname{median}_i
\left(t_{\mathrm{arrival},i}-10^{-9}t_{c,i}\right).
\end{equation}
Using the median reduces the influence of host-scheduling jitter. For each valid pupil measurement, we
select the nearest phone label within 30\,ms on the host clock and discard
unmatched frames. Appendix~\ref{app:phone-engineering} summarizes the timing
check used to verify sub-frame label matching.

\paragraph{Coverage and termination.}
Neutral-relative head pose is binned into 17 columns over $\pm33^\circ$ yaw and
17 rows over $\pm28^\circ$ pitch. A normalized elliptical mask marks 225 cells
as required; cells outside it remain optional but their samples are retained.
A required cell is covered after eight accepted samples. Automatic completion
requires 90\% coverage of the required cells, followed by a return to the neutral pose. A 90\,s period
without a newly completed required cell produces a plateau warning only; it does
not force completion. This makes achieved coverage a recorded property rather
than an assumption about compliance with a motion script.

\subsection{Phone Synchronization Engineering Check}
\label{app:phone-engineering}

The engineering check used a single 1,091-frame phone-guided recording. The measured
USB round-trip time was 1.5\,ms, corresponding to approximately $\pm0.8$\,ms of phone--host clock uncertainty. After clock mapping, nearest-label residuals
had a median of 0.7\,ms and a 95th percentile of 2.0\,ms, well below the
50\,ms eye-frame period. This supports sub-frame label matching, but not
absolute exposure-time alignment because host-arrival anchoring can absorb an
unknown, approximately constant eyewear transport delay. A shared visible event
is needed to measure that delay directly.

As a single-session sanity check, we also compared one phone-acquired field
with an independent chin-rest field for the same participant. The left- and right-eye yaw and pitch gradients had the same signs. Relative gradient magnitudes were
104\% and 115\% of the reference for left-eye yaw and pitch, and 158\% and
135\% for the right eye. The right eye had fewer usable frames (683 versus
1,091) and visible nasal occlusion. This check verifies approximate direction
and scale for the unoccluded eye; it is not a participant-level equivalence
test.

\subsection{Online GazeField Lookup and Binocular Fusion}
\label{app:lookup_fusion}
\paragraph{Bilinear Interpolation for Gaze Field Lookup.}
  Given a pre-calibrated gaze field stored on a regular grid with axes $\{x_0, x_1,\allowbreak \ldots, x_M\}$ and $\{y_0, y_1,\allowbreak \ldots, y_N\}$, we query the predicted gaze angle at an arbitrary pupil coordinate $(x_q,
  y_q)$ via bilinear interpolation. We first locate the enclosing cell indices $(i, j)$ such that $x_i \leq x_q \leq x_{i+1}$ and $y_j \leq y_q \leq y_{j+1}$, then compute the normalized fractional offsets:
  \begin{equation}
      t_x = \frac{x_q - x_i}{x_{i+1} - x_i}, \quad t_y = \frac{y_q - y_j}{y_{j+1} - y_j}, \quad t_x, t_y \in [0, 1].
  \end{equation}
  The interpolated value $\hat{f}(x_q, y_q)$ is obtained as the weighted sum of the four corner values $z_{00}, z_{10}, z_{01}, z_{11}$:
  \begin{equation}
\begin{aligned}
      &\hat{f}(x_q, y_q) = (1 - t_x)(1 - t_y)\, z_{00} + t_x(1 - t_y)\, z_{10} \\ &\quad + (1 - t_x)\, t_y\, z_{01} + t_x\, t_y\, z_{11}.
\end{aligned}
\end{equation}
  This interpolation is applied independently to the yaw grid $G_{\text{yaw}}$, pitch grid $G_{\text{pitch}}$, and support (confidence) grid $G_{\text{conf}}$, producing per-eye estimates
  $(\hat{\theta}_{\text{yaw}}^{(e)},\, \hat{\theta}_{\text{pitch}}^{(e)},\, c^{(e)})$ for each eye $e \in \{\text{L}, \text{R}\}$.

  \paragraph{Confidence-Weighted Binocular Fusion.}
  To combine gaze predictions from the left and right eyes, we assign each eye a fusion weight proportional to its interpolated confidence:
  \begin{equation}
      w^{(e)} = \text{clip}\!\left(\frac{c^{(e)}}{c_{\text{scale}}},\; 0.05,\; 8.0\right),
  \end{equation}
  where $c_{\text{scale}}$ is a normalization constant derived from the calibration grid statistics. When the two eyes agree---i.e., $|\hat{\theta}_{\text{yaw}}^{(\text{L})} -
  \hat{\theta}_{\text{yaw}}^{(\text{R})}| \leq \tau_{\text{yaw}}$ and $|\hat{\theta}_{\text{pitch}}^{(\text{L})} - \hat{\theta}_{\text{pitch}}^{(\text{R})}| \leq \tau_{\text{pitch}}$---the fused gaze is
  computed as the confidence-weighted average:
  \begin{equation}
\begin{aligned}
      &\hat{\theta}_{\text{yaw}} = \frac{w^{(\text{L})}\, \hat{\theta}_{\text{yaw}}^{(\text{L})} + w^{(\text{R})}\, \hat{\theta}_{\text{yaw}}^{(\text{R})}}{w^{(\text{L})} + w^{(\text{R})}},\\ &
      \hat{\theta}_{\text{pitch}} = \frac{w^{(\text{L})}\, \hat{\theta}_{\text{pitch}}^{(\text{L})} + w^{(\text{R})}\, \hat{\theta}_{\text{pitch}}^{(\text{R})}}{w^{(\text{L})} + w^{(\text{R})}}.
\end{aligned}
\end{equation}
  When the eyes disagree---that is, when the yaw difference exceeds $\tau_{\text{yaw}}$ or the pitch difference exceeds $\tau_{\text{pitch}}$---the system selects a single eye using a temporal consistency criterion: the eye whose current prediction has the smallest Euclidean distance from the previous fused output $(\hat{\theta}_{\text{yaw}}^{(t-1)}, \hat{\theta}_{\text{pitch}}^{(t-1)})$ is chosen, i.e.,
  \begin{equation}
      e^* = \arg\min_{e \in \{\text{L}, \text{R}\}} \left\| \bigl(\hat{\theta}_{\text{yaw}}^{(e)},\, \hat{\theta}_{\text{pitch}}^{(e)}\bigr) - \bigl(\hat{\theta}_{\text{yaw}}^{(t-1)},\,
  \hat{\theta}_{\text{pitch}}^{(t-1)}\bigr) \right\|_2^2,
  \end{equation}
  with a fallback to the higher-confidence eye when no prior estimate is available. This avoids averaging divergent predictions that would place the fused estimate between two incorrect locations.

\subsection{H2 Paired Phone--Laboratory Equivalence}
\label{app:h2-equivalence}

\begin{figure*}[t]
\centering
\includegraphics[width=0.82\linewidth]{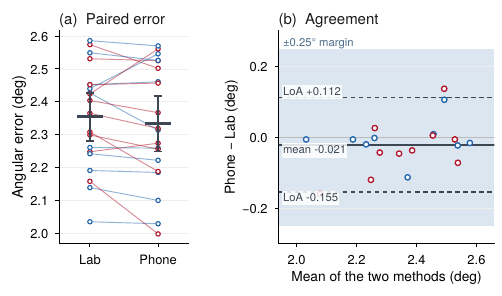}
\caption{\textbf{Paired H2 phone--laboratory equivalence.}
\textbf{(a)} Participant-level angular error for the laboratory reference (MPS personalized gaze) and phone-based
calibration evaluated on identical held-out targets.
\textbf{(b)} Bland--Altman plot of the paired phone-minus-laboratory
differences. The shaded region indicates the
$\pm0.25^\circ$ equivalence margin; the paired 90\% confidence interval lies
entirely within this region.}
\Description{Two panels. (a) Paired angular error for 20 participants on the matched held-out
targets: the laboratory reference (MPS personalized gaze) on the left and the
phone-generated GazeField on the right, with one line per participant; the group
means are about 2.35 and 2.33 degrees. (b) A Bland-Altman plot of the
phone-minus-laboratory difference against the mean of the two methods: the mean
difference is -0.021 degrees, the limits of agreement are +0.112 and -0.155
degrees, and all points lie within the shaded plus-or-minus 0.25-degree
equivalence margin.}
\label{fig:h2-equivalence}
\end{figure*}

The paired equivalence analysis uses a matched evaluation set that is distinct
from the broader six-condition comparison reported in
Figure~\ref{fig:phone-scan-results}. Specifically, only held-out targets for
which both the phone-generated GazeField and the laboratory reference (MPS personalized gaze) produced
valid estimates for the same participant and target are included in this
analysis. Figure~\ref{fig:phone-scan-results}, in contrast, summarizes each
condition over the valid evaluation targets available for that condition.
This difference in evaluation set accounts for the slightly different means
and smaller across-participant dispersion reported in the paired analysis.
The matched set was defined by common target availability rather than by
observed gaze-error magnitude.

As described in \S\ref{sec:h2-accuracy}, we evaluate practical equivalence using a
$\pm 0.25^\circ$ margin. This tolerance corresponds to approximately 10.6\%
of the $2.35^\circ$ laboratory reference error in the broader H2 comparison
and is used as an application-level criterion requiring the phone-generated
GazeField to remain within roughly one tenth of the laboratory reference error.
The chosen margin is an empirical, study-specific heuristic rather than
an independently derived benchmark.

On the matched held-out target set, mean AE was
$2.354^\circ \pm 0.156^\circ$ for the laboratory reference (MPS personalized gaze) and
$2.333^\circ \pm 0.180^\circ$ for phone calibration, with a paired mean
difference of $-0.021^\circ$. The 95\% CI of the difference was
[$-0.053$, $+0.011$]. For the TOST equivalence analysis, the corresponding
90\% CI was [$-0.048$, $+0.005$], which fell entirely within the
$\pm 0.25^\circ$ practical equivalence margin (TOST $p < 0.001$).
The Bland--Altman analysis likewise showed participant-level differences
centered near zero. These results support equivalence between the phone-generated GazeField and the laboratory reference (MPS personalized gaze) on the matched held-out targets under the
practical tolerance defined in \S\ref{sec:h2-accuracy}.

\subsection[The GazeField App During Generation]{\texorpdfstring{The GazeField App During Generation}{The GazeField App During Generation}}
\label{app:demo-frames}

\begin{figure*}[t]
\centering
\includegraphics[width=\dimexpr\linewidth-2pt\relax]{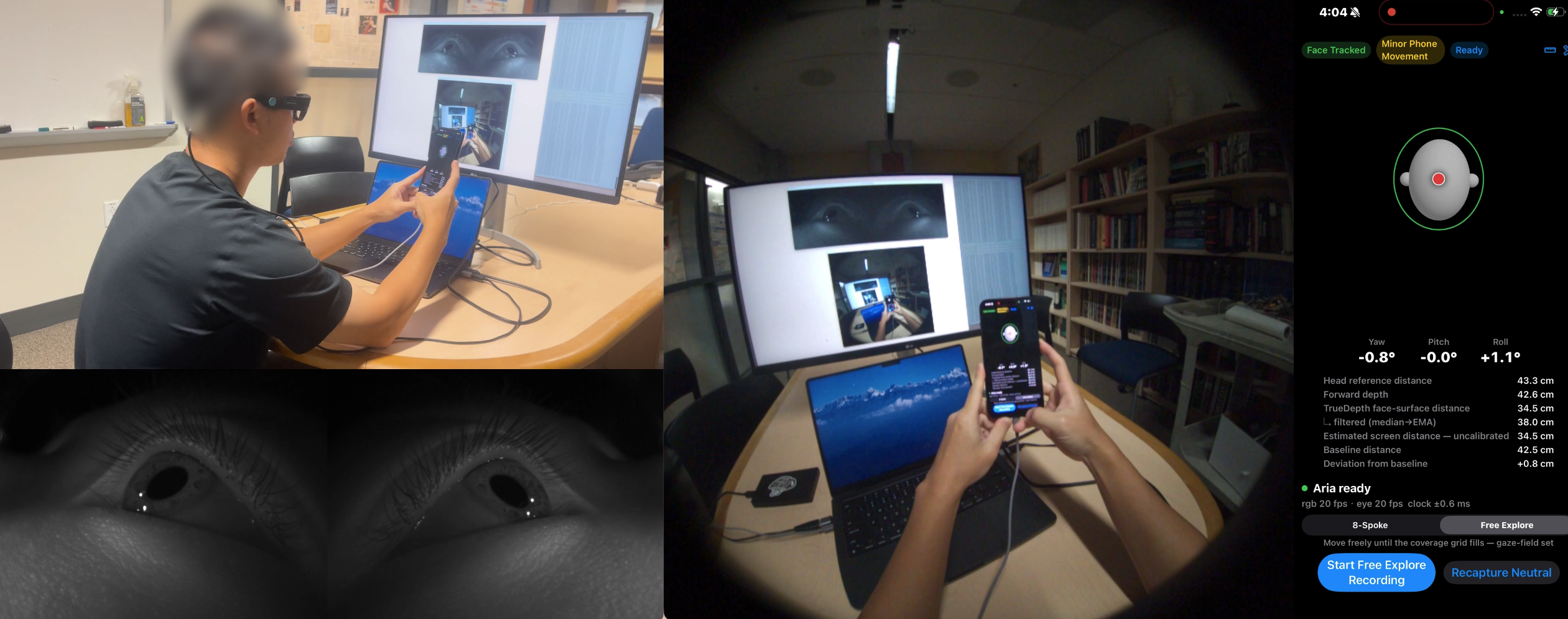}
\caption{\textbf{The GazeField app before a recording.} Frame from a demo recording of phone-guided GazeField generation. Left: third-person view (top) and the Aria eye-tracking cameras (bottom). Middle: the Aria scene (RGB) camera. Right: the GazeField phone app just before the spiral (Free Explore) recording starts, showing the face-tracking, phone-stability and Aria status, the live head pose (yaw, pitch and roll), and the face-to-phone distance with its deviation from the Stage-1 baseline.}
\label{fig:demo-frame-ready}
\Description{Four synchronized views from one recording. Top left, a photograph of a participant seated at a table, wearing Aria glasses and holding a phone in front of the face, with a monitor behind the phone. Bottom left, the two infrared eye-camera images, with both pupils clearly visible. Middle, the wide-angle Aria scene-camera view, showing the participant's hands holding the phone above a laptop and the monitor. Right, the phone screen: status chips read Face Tracked, Minor Phone Movement and Ready; a head avatar with a red fixation dot; head pose readouts of yaw -0.8, pitch 0.0 and roll +1.1 degrees; a list of distances with a baseline of 42.5 cm and a deviation of +0.8 cm; and buttons to start the Free Explore recording.}
\end{figure*}

\begin{figure*}[t]
\centering
\includegraphics[width=\dimexpr\linewidth-2pt\relax]{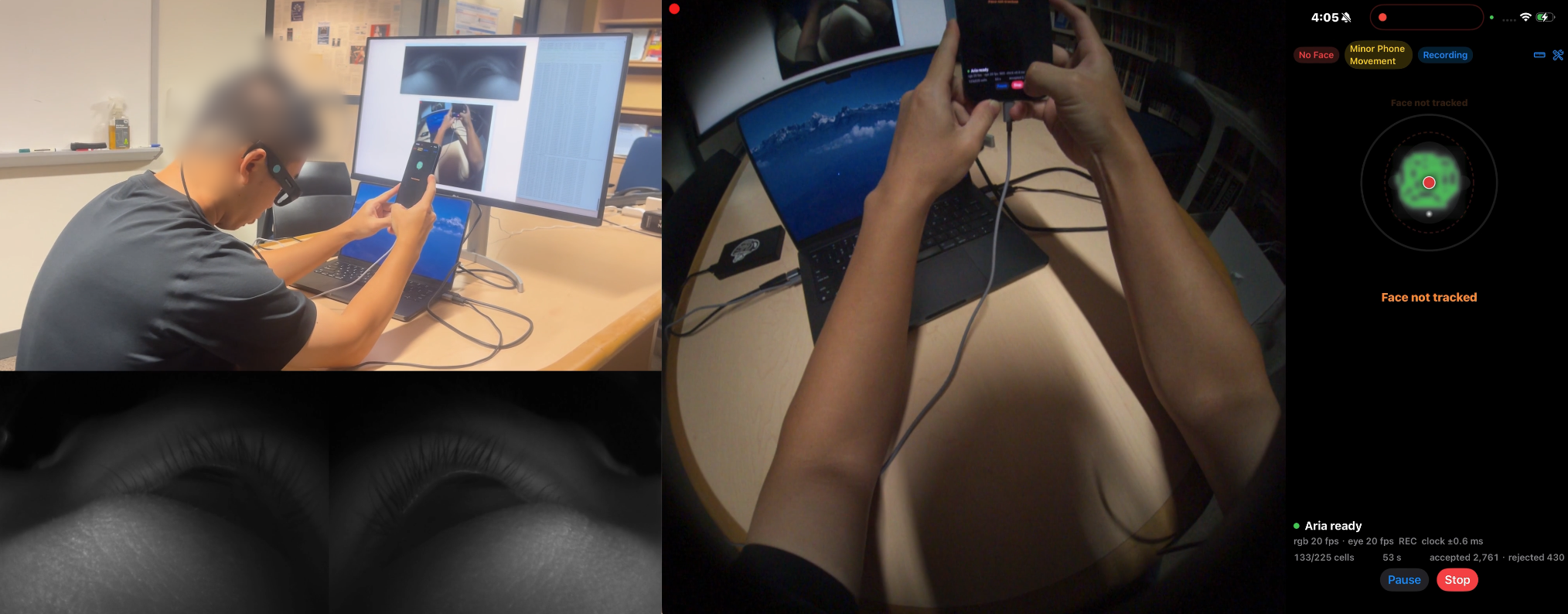}
\caption{\textbf{Rejected frames during a phone-guided scan.} Frame from a demo recording, with the same four views as Fig.~\ref{fig:demo-frame-ready}. The head is tilted down beyond the range in which TrueDepth can track the face, so the app reports ``No Face'' and ``Face not tracked'' and rejects the frame; the eye images show the eyelids covering the pupils. The counters at the bottom show 2,761 accepted and 430 rejected samples after 53\,s, with 133 of 225 required cells covered.}
\label{fig:demo-frame-rejected}
\Description{Four synchronized views from the same kind of recording as the previous figure. Top left, the participant looks steeply down at the phone. Bottom left, the infrared eye images show the eyelids covering the pupils. Middle, the scene camera looks down at the participant's hands and the table. Right, the phone screen shows the status chips No Face, Minor Phone Movement and Recording, the message Face not tracked below a partly filled green coverage disc, and counters reading 133 of 225 cells, 53 s, 2,761 accepted and 430 rejected.}
\end{figure*}

Figures~\ref{fig:demo-frame-ready} and~\ref{fig:demo-frame-rejected} show frames from our demo recordings of phone-guided GazeField generation. Each frame shows four synchronized views: a third-person view of the participant, the Aria eye-tracking cameras, the Aria scene (RGB) camera, and the screen of the GazeField phone app. Figure~\ref{fig:demo-frame-ready} shows the app just before the spiral recording starts; Figure~\ref{fig:demo-frame-rejected} shows frames being rejected online when the face leaves the range that the TrueDepth camera can track (\S\ref{sec:h2-interface}, \S\ref{sec:phone-ar-interaction}).

\subsection[Depth Test: Procedure and Statistics]{\texorpdfstring{Depth Test: Procedure and Statistics}{Depth Test: Procedure and Statistics}}
\label{app:depth-test}

To compare GazeField with other calibration methods on the same hardware,
and to test how each method generalizes beyond its calibration distance, we ran
an additional session with the same 20 participants, covered by the same ethics approval. Six methods were compared: GazeField;
a CalibMe-style calibration, our reimplementation of CalibMe's
procedure~\cite{santini2017calibme} on the Aria glasses, in which the participant
fixates an ArUco marker (ID~128 of the \texttt{DICT\_4X4\_250} dictionary) shown on a white phone screen while moving the head, the Aria scene
camera detects the marker, and a bivariate second-order polynomial maps the pupil
center to scene-image coordinates; single-point calibration; nine-point
calibration; the uncalibrated Social Eye Tracking model~\cite{projectaria_eyetracking}\footnote{\url{https://github.com/facebookresearch/projectaria_eyetracking}};
and MPS personalized gaze. All methods were calibrated at a viewing distance of
0.5\,m and tested at 0.5, 1, and 1.5\,m on a $3\times3$ grid of fixed dots (Fig.~\ref{fig:depth-test}a--g in \S\ref{sec:depth-test}), with
angular error computed as in H3 (Appendix~\ref{app:h3-analyses}). The order of methods was
randomized for each participant. Participants sat on a chair at the end of a table on which the three distances
were marked with a tape measure, and the screen was placed at each mark; calibration was done with the
screen at the 0.5\,m mark (Fig.~\ref{fig:depth-test}a--d).

Method and depth interacted (aligned rank transform repeated-measures ANOVA:
method $F(5,95)=54.91$, depth $F(2,38)=826.44$, method $\times$ depth
$F(10,190)=7.62$, all $p<.001$; Fig.~\ref{fig:depth-test}h). GazeField had the
lowest median error at every depth ($2.19^\circ$, $2.74^\circ$, and $3.79^\circ$
at 0.5, 1, and 1.5\,m). In pairwise comparisons (Wilcoxon signed-rank,
Holm-corrected over the 15 pairs at each depth), GazeField was significantly more
accurate than the CalibMe-style, single-point, and nine-point calibrations and
the uncalibrated model at all three depths. Against MPS personalized gaze the
difference was significant only at 1\,m ($2.74^\circ$ vs.\ $3.63^\circ$,
$p=.006$), not at 0.5\,m ($2.19^\circ$ vs.\ $2.53^\circ$, $p=.22$) or 1.5\,m
($3.79^\circ$ vs.\ $4.26^\circ$, $p=.096$). Error grew with distance for every
method (Friedman, all $p<.001$). GazeField's median increase from 0.5 to 1.5\,m
($+1.38^\circ$) was the smallest and was significantly smaller than that of the
single-point calibration ($+2.88^\circ$, $p=.002$) and the uncalibrated model
($+2.71^\circ$, $p=.001$), but not than that of the CalibMe-style ($+2.07^\circ$),
nine-point ($+2.06^\circ$), or MPS ($+1.77^\circ$) conditions after Holm
correction.

The smaller increase is consistent with GazeField predicting a gaze
direction for each eye, with parallax and vergence handled in the labels
(\S\ref{sec:h2-labels}), whereas a regression onto image or screen coordinates is exact
only at the distance at which it was calibrated; this mechanism was not tested
directly. The CalibMe-style condition is a reimplementation on different
hardware, so its error is not comparable with the value reported for the
original system, which used another eye tracker and error measure. Results at
1.5\,m should be read with caution: at that distance the $3\times3$ grid covers
only a small part of the scene camera's field of view, and 1.5\,m is close to the
limit of the calibration system's working range. The ranking of the methods also differs from H1, where MPS personalized gaze had lower error than GazeField (\S\ref{sec:h1-explicit}). The two tests differ in viewing distance (1\,m in H1; calibration at 0.5\,m and tests at 0.5, 1 and 1.5\,m here), target layout ($4\times5$ vs.\ $3\times3$), head stabilization (a chin rest in the H1 fixation task) and session, so their absolute errors are not directly comparable.

\subsection[H3: Angular Error, One-Point Baseline, and Individual Pairs]{\texorpdfstring{H3: Angular Error, One-Point Baseline, and Individual Pairs}{H3: Angular Error, One-Point Baseline, and Individual Pairs}}
\label{app:h3-analyses}

\paragraph{Angular error.} For each target, angular error is the angle at
the eye between the directions to the target and to the predicted gaze point on
the screen, computed with the law of cosines from the eye-to-target distance,
the eye-to-prediction distance, and their on-screen separation.

\paragraph{One-point offset baseline (\S\ref{sec:h3-recovery}).} To compare head-motion realignment
with the simplest target-based correction, we computed a one-point offset
correction offline from the same recordings. After each disturbance (steps~2, 4,
and~6), the gaze predicted at the centre target of the $3\times3$ grid was used
to estimate a constant on-screen offset, the displacement of the predicted
gaze point from the centre target. This offset was subtracted from the
predicted gaze points at the remaining eight targets, whose angular errors were
then computed in the same way; no regression is fitted and the GazeField itself
is unchanged (Table~\ref{tab:h3-onepoint}). The one-point
correction recovered little accuracy. Averaged over the three repetitions, its
error ($2.86^\circ$, $2.90^\circ$, and $2.81^\circ$ for frame adjustment, jumping
and walking, and removal and re-donning) did not differ significantly from the
uncorrected error ($3.14^\circ$, $2.71^\circ$, and $2.93^\circ$; Holm-adjusted
$p=.051$, $.14$, and $.23$). Head-motion realignment had lower error than the
one-point correction in all three tasks ($2.49^\circ$, $2.40^\circ$, and
$2.36^\circ$; Wilcoxon signed-rank, Holm-adjusted $p<.001$), for 18, 18, and 19
of the 20 participants, respectively. A one-point correction estimates the offset from a single
fixation at one location, whereas head-motion realignment uses many samples
from a continuous head-motion trajectory and needs no target or display.
\begin{table}[t]
\centering
\caption{\textbf{H3 one-point offset baseline} ($N=20$; $3\times3$ grid at
0.7\,m). Mean angular error in degrees (mean $\pm$ SD across participants,
averaged over the three repetitions). The one-point correction is evaluated on
the eight non-centre targets; the other columns are the values in
Fig.~\ref{fig:realign-protocol} over all nine targets.}
\label{tab:h3-onepoint}
\Description{Table of mean angular error in degrees, mean plus or minus standard deviation over 20 participants, for the three H3 disturbances. Columns: baseline, after disturbance, one-point corrected and head-motion realigned. Frame adjustment: 2.36, 3.14, 2.86 and 2.49. Jumping and walking: 2.27, 2.71, 2.90 and 2.40. Removal and re-donning: 2.34, 2.93, 2.81 and 2.36. Head-motion realignment has the lowest post-disturbance error in all three tasks.}
\footnotesize\setlength{\tabcolsep}{2.5pt}\begin{tabular}{@{}lcccc@{}}
\toprule
\textbf{Disturbance} & \textbf{Baseline} & \shortstack{\textbf{After}\\\textbf{disturbance}} & \shortstack{\textbf{One-point}\\\textbf{corrected}} & \shortstack{\textbf{Head-motion}\\\textbf{realigned}} \\
\midrule
Frame adjustment       & $2.36 \pm 0.38$ & $3.14 \pm 0.34$ & $2.86 \pm 0.27$ & $2.49 \pm 0.26$ \\
Jumping and walking    & $2.27 \pm 0.30$ & $2.71 \pm 0.29$ & $2.90 \pm 0.32$ & $2.40 \pm 0.23$ \\
Removal and re-donning & $2.34 \pm 0.31$ & $2.93 \pm 0.18$ & $2.81 \pm 0.28$ & $2.36 \pm 0.15$ \\
\bottomrule
\end{tabular}
\end{table}

\paragraph{Individual disturbance--realignment pairs (\S\ref{sec:h3-translation}).} To see where the translation model is not sufficient, we looked at each disturbance and the realignment that followed it individually, rather than at task averages: 180 disturbance--realignment pairs in total (20 participants $\times$ 3 tasks $\times$ 3 repetitions). After realignment, the remaining error relative to the step-1 baseline had a median of $0.1^\circ$ and was larger than $0.5^\circ$ in 13 of the 180 pairs (6 after frame adjustment, 6 after jumping and walking, and 1 after removal and re-donning; maximum $1.0^\circ$). In 19 pairs the error after realignment was not lower than before it, 8 of them ties at the $0.1^\circ$ resolution of the data. Fourteen of these 19 followed jumping and walking, where the disturbance itself was small (median increase $0.2^\circ$, against $0.6^\circ$ in the other pairs). Averaged over the three repetitions, every participant's error was lower after realignment than after the disturbance in all three tasks. The larger remaining errors may reflect parts of the glasses movement that a translation cannot capture, such as rotation or a change in eye-to-camera distance; comparing translation with similarity and affine models on the same recordings remains future work (\S\ref{sec:confirmatory}).

\end{document}